\documentclass[final,3p,times,authoryear]{elsarticle}

\usepackage{epsfig}
\usepackage{graphicx}
\usepackage{epstopdf}
\graphicspath{{./Graphic/}}
\usepackage{subcaption} %
\usepackage[figuresright]{rotating} %
\usepackage{floatrow}
\DeclareCaptionLabelFormat{continued}{#1~#2 (continued)} %
\usepackage[section]{placeins} %
\usepackage{longtable} %
\usepackage{framed} %
\usepackage{array,multirow,multicol}
\usepackage{amssymb} %
\usepackage[utf8]{inputenc}
\usepackage{dutchcal} %
\usepackage[mathscr]{eucal} %
\usepackage{amsthm} %
\usepackage{amsmath,bm} %
\usepackage{upgreek} %
\usepackage{scalerel} %
\usepackage{mathtools} %
\usepackage{tabularx} %
\usepackage{hyperref} %
\usepackage[capitalize]{cleveref} %
\usepackage{xcolor}
\usepackage{geometry}
\usepackage{makecell} %
\usepackage{color, colortbl} %
\definecolor{Gray}{gray}{0.8} %
\definecolor{TickGreen}{RGB}{44,160,44} %
\definecolor{CrossRed}{RGB}{214,39,40} %
\usepackage{enumitem}
\usepackage{outlines} %
\usepackage{soul}
\usepackage{algorithm}
\usepackage{algpseudocodex}
\algrenewcommand\algorithmicrequire{\textbf{Input:}} %
\hypersetup{
  colorlinks=true,
  linkcolor=blue
}

\makeatletter
\renewcommand\paragraph{\@startsection{paragraph}{4}{\z@}%
           {12\p@ \@plus 6\p@ \@minus 3\p@}%
           {\p@}%
           {\normalfont\normalsize\itshape}}
\makeatother
\crefname{paragraph}{Section}{Sections}

\RequirePackage[pagewise]{lineno}

\newcommand{\ten}[1]{\boldsymbol{\mathrm{#1}}}

\newcommand{\noopsort}[1]{} %

\journal{Elsevier}

\begin{document}

\begin{frontmatter}

\title{Material model discovery with FEMU-EUCLID}

\author[1]{Saeid Ghouli}
\author[1]{Antoine Benady}
\author[2]{Moritz Flaschel}
\author[1]{Laura De Lorenzis\corref{cor}}\ead{ldelorenzis@ethz.ch}
\cortext[cor]{Corresponding author}
\address[1]{Department of Mechanical and Process Engineering, ETH Zürich, 8092 Zürich, Switzerland}
\address[2]{Institute of Applied Mechanics, Egerlandstraße 5, Friedrich-Alexander-Universität Erlangen-Nürnberg, 91058 Erlangen, Germany}

\begin{abstract}\label{section_abstract}
Data from imaging play an increasingly pivotal role in material model calibration and discovery.
Approaches such as the equilibrium gap method (EGM) identify material parameters from full-field displacements and reaction forces, but are sensitive to noise because they differentiate the measured data.
EUCLID (Efficient Unsupervised Constitutive Law Identification and Discovery) extends the EGM to the discovery of sparse, interpretable models from a potentially large feature library and inherits this sensitivity.
We propose FEMU-EUCLID, which replaces the EGM with finite element model updating (FEMU): the weights and exponents of invariant-based and Ogden library features are identified by minimizing the $\ell_1$-regularized mismatch between simulated and measured displacements and reaction forces, without differentiating the data.
The non-convex minimization problem is solved by Basin-Hopping with adjoint-based gradients; after thresholding and unregularized calibration, the sparsest model within a small tolerance of the lowest cost is selected over a range of regularization parameters.
On synthetic data from seven hyperelastic models, with white Gaussian noise of standard deviation up to $1\%$ of the applied displacement, FEMU-EUCLID always selects exactly the ground-truth features and identifies the dominant parameters within $0.4\%$.
EGM-based EUCLID (EGM-EUCLID) succeeds without noise but fails for all seven models already at one hundredth of the highest noise level.
From digital image correlation data on two natural rubber specimens, FEMU-EUCLID discovers a four-parameter model.
On eight specimens, six not used for discovery, its reaction-force error is significantly lower than that of its EGM-EUCLID counterpart, at comparable displacement error.
\end{abstract}


\end{frontmatter}

\section{Introduction}\label{section_introduction}

Predictive finite element (FE) simulations of soft materials, such as rubbers and biological tissues, require constitutive models that capture their nonlinear elastic response accurately at large deformations.
Identifying a hyperelastic model involves two tasks: model selection, i.e., the choice of the functional form of the strain energy density, and parameter identification, i.e., the determination of its parameters by minimizing an objective function that measures the discrepancy between measured and predicted quantities.
Traditionally, a hyperelastic model is chosen a priori from the many available~\citep{Dal2021} by trial and error  relying on the modeler's experience, and only its parameters are calibrated.
Automated model discovery instead identifies the model form together with its parameters \citep{Flaschel2021a,Fuhg2025}.

A discovery method combines three ingredients: a modeling space, i.e., an ansatz for the strain energy density, a strategy to select a model within this space, and an objective function, which depends on the available data.
The first two are closely related, whereas the objective function can be chosen independently of them \citep{DeLorenzis2025,Abbasi2026}.
Model discovery strategies have recently addressed two categories of models~\citep{Fuhg2025}: black-box models and interpretable, symbolic expressions. 
The former strategies mostly train neural networks which are often physically constrained~\citep{Linden2023, Fuhg2025}.
Training encodes the material response in the network parameters rather than selecting a model and yields no compact expression.
Within the latter strategies, on which we focus, symbolic regression searches the space of expressions~\citep{Bomarito2021, Abdusalamov2023}, possibly restricted to valid hyperelastic laws by a formal grammar~\citep{Kissas2024}, while sparse regression \citep{Tibshirani1996} selects a few features from a large library, as in the sparse identification of nonlinear dynamics~\citep{Brunton2016}.
Following this route, EUCLID (Efficient Unsupervised Constitutive Law Identification and Discovery)~\citep{Flaschel2021a} assembles the strain energy density from features of known hyperelastic models and selects them by sparsity-promoting $\ell_p$ regularization, so that model selection and parameter identification are performed in a single minimization.
Constitutive artificial neural networks (CANNs) generalize classical hyperelastic models with physically interpretable weights \citep{Linka2023}.
Further works address non-smooth $\ell_1$-regularized minimization \citep{Flaschel2026}, pair sparse regression algorithms with model selection criteria \citep{UrreaQuintero2026}, quantify the uncertainty of discovered models \citep{Anton2026} and replace the optimization by database matching, termed Material Fingerprinting \citep{Flaschel2026a}.

The objective function depends on the type of data.
With global data, i.e., forces and displacements from statically determined tests, stresses can be inferred from the measured forces, but these tests probe simple deformation states.
Local data, i.e., full-field measurements, e.g., by digital image correlation (DIC), on heterogeneously deforming specimens, yield rich displacement data but no stresses \citep{Avril2008,Pierron2021,Ghouli2025}.
Full-field identification methods exploit local data for the calibration of a given model \citep{Avril2008}.
They can all be cast as the minimization of a norm, or semi-norm, of the difference between computed and measured displacement fields, and differ in its metric \citep{Roux2020}.
Two of them are relevant here.
Finite element model updating (FEMU) identifies constitutive parameters from full-field data by repeatedly solving the forward FE problem to minimize the mismatch between simulated and measured displacements and reaction forces \citep{Avril2008,Chen2025}.
It can calibrate any model implemented in the FE solver, including models whose parameters enter nonlinearly, at the price of many forward solves, whose gradients can be provided efficiently by adjoint methods or automatic differentiation \citep{Seidl2022}, and its objective function is non-convex even for a model linear in its parameters.
It requires a forward model of the region of interest, with Dirichlet boundary conditions set to the measured displacements, whose noise propagates into the computed fields \citep{Roux2020}.
The virtual fields method (VFM) \citep{Grediac2008} and the equilibrium gap method (EGM) \citep{Claire2004}, instead, need no forward solve.
They identify the parameters for which the stresses computed from the differentiated noisy displacements best satisfy the weak form of the linear momentum balance.
For linear elasticity and noise-free boundary data, \citet{Roux2020} showed that the metric of the EGM penalizes displacement fluctuations of wavenumber $k$ in proportion to $k^4$, whereas that of FEMU is independent of $k$.
The EGM is therefore highly sensitive to high-frequency measurement noise, while FEMU is much less sensitive, and, under certain assumptions, FEMU weighted by the inverse covariance of the measured displacements minimizes the uncertainty of the identified parameters.
The noise sensitivity of the VFM depends on the virtual fields, and becomes that of the EGM when they span the whole FE space \citep{Roux2020}.
Consistently, in a linear elastic benchmark with synthetic, DIC-like data, FEMU identified the parameters satisfactorily at two noise levels, whereas noisy strains made the VFM unreliable without denoising \citep{Romer2025}.

In principle, any modeling space and selection strategy can be combined with any objective function.
Table~\ref{tab_discovery} classifies representative works along these two axes.
In its original formulation, EUCLID generalizes the EGM to model discovery.
Its objective function enforces equilibrium locally in the interior and globally at the boundary of the domain using the weak form of the balance of linear momentum \citep{Flaschel2021a}.
Its residual is affine in the material parameters, so that the data-mismatch term is convex, but the problem is ill-conditioned and, being based on the EGM, highly sensitive to noise.
EUCLID has been extended to plasticity \citep{Flaschel2022}, viscoelasticity \citep{Marino2023}, generalized standard materials \citep{Flaschel2022a}, Bayesian uncertainty quantification \citep{Joshi2022} and heterogeneous materials \citep{Chaurasiya2026}, combined with CANNs \citep{Alheit2026}, and applied to experiments on human brain tissue (based on global data) \citep{Flaschel2023} and to natural rubber (with global and local data) \citep{Abbasi2026}.
Since to date EUCLID has been used with different objective functions, in this paper we use the acronym EGM-EUCLID to specifically refer to its original formulation, in which the objective function is that of the EGM \citep{Flaschel2021a}.
Variational system identification \citep{Wang2021} also builds on the weak form of the balance of linear momentum, but prunes candidate terms by stepwise regression with an F-test.
Neural networks have been trained without stress data with an EGM-type objective function \citep{Thakolkaran2022} or the modified constitutive relation error \citep{Benady2024}, and grammar-based symbolic regression has used both global data and an EGM-type objective function \citep{Kissas2024}, whereas CANNs \citep{Linka2023,McCulloch2024} and symbolic regression \citep{Bomarito2021,Abdusalamov2023} have mostly used stress--strain data.

\begin{table}[tb]
    \centering
    \small
    \caption{Representative combinations of modeling space and selection strategy (rows) with objective function (columns) in constitutive model discovery.
    The listed references are not comprehensive.}
    \label{tab_discovery}
    \begin{tabular}{@{}p{0.19\linewidth}p{0.20\linewidth}p{0.27\linewidth}p{0.26\linewidth}@{}}
        \hline
        & \raggedright Stress--strain data & \raggedright Local data, EGM/VFM-type objective & \raggedright Local data, FEMU objective \tabularnewline
        \hline
        \raggedright Neural networks and other flexible ans\"atze & \raggedright \citealp{Linden2023} & \raggedright \citealp{Thakolkaran2022} & \raggedright \citealp{Wiesheier2023,Ferreira2026,Regazzoni2026,Holthusen2026}; \citealp{Tan2026} \tabularnewline[2pt]
        \raggedright CANNs & \raggedright \citealp{Linka2023,McCulloch2024} & \raggedright \citealp{Alheit2026} & \raggedright \citealp{Knipper2027} \tabularnewline[2pt]
        \raggedright Symbolic regression & \raggedright \citealp{Bomarito2021,Abdusalamov2023,Kissas2024} & \raggedright \citealp{Kissas2024} & \raggedright -- \tabularnewline[2pt]
        \raggedright Selection from a library (sparse or stepwise regression) & \raggedright \citealp{Flaschel2023,Abbasi2026} & \raggedright \citealp{Flaschel2021a,Wang2021,Joshi2022,Chaurasiya2026,Narouie2026,Abbasi2026} & \raggedright this work \tabularnewline
        \hline
    \end{tabular}
\end{table}

Due to the noise sensitivity of the EGM, noise is a key obstacle for EGM-based discovery \citep{Narouie2026}.
Even with denoised displacements, EGM-EUCLID missed the correct features of three of five benchmark models at the higher of two noise levels, with a standard deviation of $0.125\,\%$ of the maximum applied displacement \citep{Flaschel2021a}, and noise biases the identified parameters \citep{Jailin2026}.
Remedies include covariance-based weighting and bias compensation \citep{Jailin2026} and the reconstruction of equilibrium-consistent displacement fields by the statistical FE method \citep{Narouie2026} or physics-informed neural networks \citep{Moon2025}.
FEMU, in turn, has calibrated Ogden models with a statistically selected number of terms \citep{Nikolov2022}, data-adaptive strain energy densities \citep{Wiesheier2023}, user-selected conventional, hybrid or neural network models \citep{Ferreira2026}, structure-preserving neural networks \citep{Regazzoni2026}, polyconvex neural networks with hyperreduced forward solves \citep{Holthusen2026} and sparse neural networks pre-trained on stress data \citep{Tan2026}.
Carrying the library-based discovery of EUCLID over to FEMU avoids differentiating the measured data, holds promise of less sensitivity to noise and admits features whose parameters enter nonlinearly, such as Ogden terms with unknown exponents, at the price of a non-convex optimization with expensive forward solves, which calls for a global search and a robust choice of the regularization parameter.
A very recent work \citep{Knipper2027} has taken a first step in this direction, sparsifying a CANN with eight invariant-based candidate terms within FEMU by $\ell_1$ regularization, applied to a one-dimensional stretch profile and the reaction force of a heterogeneous tensile test.
To the best of our knowledge, however, FEMU-based sparse regression has not been applied to full-field displacement data combined with a global search and an automated choice of the regularization parameter, and its ability to recover the correct material features from extremely noisy data has not yet been assessed.

In this paper, we propose FEMU-EUCLID, which embeds the sparse, library-based discovery strategy of EUCLID into FEMU, replacing the EGM-type objective function by that of FEMU.
The strain energy density is assembled from a library of invariant-based and Ogden features, in which the Ogden exponents are continuous design variables rather than values picked from a predefined set (as in EGM-EUCLID).
The coefficients of the library terms and the exponents are identified by minimizing the $\ell_1$-regularized mismatch between simulated and measured displacements and reaction forces, without differentiating the measured data.
The resulting non-convex cost, which is undefined wherever the forward analysis fails, is minimized by the global-local minimizer Basin-Hopping \citep{Wales1997} with adjoint-based gradients, in a two-stage strategy of $\ell_1$-regularized discovery followed by thresholding and unregularized calibration.
Instead of choosing the regularization parameter a priori, we escalate it over a sequence of values, run Basin-Hopping in parallel with many random seeds at each value and select the sparsest model within a small tolerance of the lowest cost.
We assess FEMU-EUCLID on synthetic data from seven invariant-based and Ogden models at five noise levels, comparing the discovered models with those of EGM-EUCLID from the same data.
We then apply it to DIC data of natural rubber, comparing the discovered model with that of EGM-EUCLID from the same experiments \citep{Abbasi2026}.

The paper is organized as follows: Section~\ref{section_material_constitutive_model_discovery_framework} presents the framework, Section~\ref{section_results_discussion} assesses it on synthetic and experimental data and presents the results, and Section~\ref{section_conclusions} concludes and discusses future work.
The appendices give the parameter values, the adjoint sensitivity analysis, the discovery along the escalation of the regularization parameter for the synthetic data, the details of the comparison with EGM-EUCLID, the minimum-cost confidence interval, the search budget for different library sizes and the experimental evaluation on further specimens.

\section{Material model discovery framework}\label{section_material_constitutive_model_discovery_framework}

In this section, we present FEMU-EUCLID, which discovers the strain energy density function of an isotropic hyperelastic material from full-field displacement measurements, e.g., obtained by DIC, and from resultant reaction force measurements.
As in EUCLID~\citep{Flaschel2021a}, the strain energy density function is assembled from a library of candidate features drawn from known hyperelastic models, and the unknown material parameters comprise both the pre-multiplying coefficients of these features and the parameters that enter some of them nonlinearly.
As in FEMU~\citep{Avril2008}, these parameters are sought by repeatedly solving the forward FE problem of the tested specimen, with the Dirichlet boundary conditions taken from the experiment, and by minimizing the mismatch between the simulated and the measured displacements and reaction forces over all load steps.
A sparsity-promoting $\ell_1$ regularization drives the coefficients of the least-contributing features to zero, so that a parsimonious and interpretable model is discovered, while the non-convexity of the resulting optimization problem is addressed by a global search strategy built on gradient-based local minimizations with adjoint sensitivities.
The forward problem is formulated for general loading in Section~\ref{section_forward_finite_element_problem}.
In the applications, we consider two-dimensional domains under plane-strain or plane-stress conditions (while the extension to the three-dimensional case is straightforward) and quasi-static, purely displacement-driven loading with no body forces and traction-free Neumann boundaries.
Moreover, although the framework admits several measured reaction forces, we assume, as is common in practice, that only one reaction force component is measured, namely the resultant force in the loading direction at one loaded boundary.

We start by formulating the governing equations of the problem and then describe the measured data, the choice of the cost function, and the optimization algorithm used for material model discovery.
The values adopted for the parameters introduced in this section are listed in \cref{tab_parameters} of \ref{section_app_parameter_values}.

\subsection{Hyperelastic material modeling}\label{section_hyperelastic_material_modelling}
In this section, we recall the kinematics of finite deformations and the hyperelastic constitutive relations underlying the material model discovery framework.
In particular, we introduce the parametrization of the strain energy density function through a library of candidate material features, whose parameters are the unknowns of the discovery problem.

\subsubsection{Kinematics}\label{section_kinematics_of_deformation}
Using a Lagrangian description, the deformation of a solid material is described by the deformation gradient tensor $\ten{F} = \nabla_{\ten{X}} \ten{x}$, where $\ten{x}$ and $\ten{X}$ are the current and the reference coordinates, respectively, $\nabla_{\ten{X}}$ is the gradient operator with respect to the reference coordinates, and the Jacobian $J = \det{\left(\ten{F}\right)}$ quantifies the local volume change.
Denoting the displacement field as $\ten{u} = \ten{x} - \ten{X}$, the deformation gradient can be rewritten as
\begin{equation}\label{eq_deformation_gradient}
    \ten{F} = \ten{I} + \nabla_{\ten{X}} \ten{u} \, ,
\end{equation}
\noindent
where $\ten{I}$ is the second-order identity tensor.
The right Cauchy--Green deformation tensor is defined as 
\begin{equation}\label{eq_right_cauchy_green}
    \ten{C} = \ten{F}^T \ten{F} \, ,
\end{equation}
\noindent
whose eigenvalues $\mathrm{eig}\left(\ten{C}\right)$ are the squares of the principal stretches $\lambda_i$, i.e.,
\begin{equation}\label{eq_principal_stretches}
     \lambda_i\left(\ten{C}\right) = \sqrt{{\left(\mathrm{eig}\left(\ten{C}\right)\right)}_i} \, , \qquad i=1,2,3.
\end{equation}
The classical isochoric-volumetric decomposition yields the isochoric deformation gradient $\bar{\ten{F}} = J^{-1/3} \ten{F}$ and, from it, the isochoric right Cauchy--Green deformation tensor $\bar{\ten{C}}$ and the isochoric principal stretches $\bar{\lambda}_i$:
\begin{subequations}\label{eq_isochoric_components}
\begin{gather}
    \bar{\ten{C}} = \bar{\ten{F}}^T \bar{\ten{F}} = J^{-2/3} \ten{C} \, ,\label{eq_isochoric_components_a} \\
    \bar{\lambda}_i \left(\bar{\ten{C}}\right) = \sqrt{{\left(\mathrm{eig}\left(\bar{\ten{C}}\right)\right)}_i} = J^{-1/3} \lambda_i \left(\ten{C}\right) \, , \qquad i=1,2,3. \label{eq_isochoric_components_b}
\end{gather}
\end{subequations}
The first and second principal invariants of $\bar{\ten{C}}$ are defined as
\begin{subequations}\label{eq_principal_invariants}
    \begin{gather}
        \bar{I}_1 = I_1\left(\bar{\ten{C}}\right) = \mathrm{tr}\left(\bar{\ten{C}}\right) = \sum_{i=1}^3 \bar{\lambda}_i^2 \, , \label{eq_principal_invariants_a} \\
        \bar{I}_2 = I_2\left(\bar{\ten{C}}\right) = \frac{1}{2} \left(\mathrm{tr}^2\left(\bar{\ten{C}}\right) - \mathrm{tr}\left(\bar{\ten{C}}^2\right)\right) = \sum_{i=1}^3 \sum_{j>i}^3 \bar{\lambda}_i^2 \bar{\lambda}_j^2 \, . \label{eq_principal_invariants_b}
    \end{gather}
\end{subequations}
\noindent

In the two-dimensional problems considered in this work, the in-plane displacement field determines the in-plane deformation gradient $\hat{\ten{F}}$, and the deformation gradient takes the block-diagonal form $\ten{F} = \operatorname{diag}(\hat{\ten{F}}, F_{33})$, i.e., its out-of-plane shear components $F_{13}$, $F_{23}$, $F_{31}$ and $F_{32}$ vanish, while $F_{33}$ is the out-of-plane stretch, so that $J = F_{33} \det\hat{\ten{F}}$.
How $F_{33}$ is determined depends on the two-dimensional idealization, i.e., plane strain for the compressible materials and plane stress for the incompressible material considered in this work, as detailed in \cref{section_compressible_materials,section_incompressible_materials}, respectively.
All the quantities introduced in this section are evaluated with the complete $\ten{F}$.

\subsubsection{Constitutive response}\label{section_constitutive_response}
For hyperelastic materials, the constitutive response is derived from a strain energy density function $W$.
Objectivity is ensured by expressing $W$ in terms of the right Cauchy--Green deformation tensor $\ten{C}$, which is invariant under superposed rigid-body rotations, and isotropy by its dependence on $\ten{C}$ through invariants only.
Recalling the isochoric-volumetric decomposition, $W$ can be expressed in terms of $\bar{\ten{C}}$ and $J$, and its dependence on $\bar{\ten{C}}$ equivalently through the isochoric principal stretches $\bar{\lambda}_i$ or through the invariants $\bar{I}_1$ and $\bar{I}_2$.
We thus adopt the general form
\begin{equation}\label{eq_strain_energy_density_function}
    W = W_{I}\left(\bar{I}_1, \bar{I}_2, J\right) + W_{\lambda}\left(\bar{\lambda}_1, \bar{\lambda}_2, \bar{\lambda}_3 \right) \, .
\end{equation}
\noindent

The invariant-based energy term $W_{I}$ in \cref{eq_strain_energy_density_function} can be expressed by the linear relation~\citep{Flaschel2021a}
\begin{equation}\label{eq_W_I}
    W_{I} = \ten{Q}_{I}^T \ten{\theta}_{I} \, ,
\end{equation}
\noindent
where $\ten{Q}_{I} \in \mathbb{R}^{n_{I}}$ is a library of material features
and
\begin{equation}\label{eq_theta_I}
    \ten{\theta}_{I} = \left[\theta_1, \theta_2, \ldots, \theta_{n_{I}}\right]^T \in \mathbb{R}^{n_{I}} \,
\end{equation}
is the vector of the coefficients (or weights) of the material features in $\ten{Q}_{I}$.

The second energy term $W_{\lambda}$ in \cref{eq_strain_energy_density_function} contains Ogden-type isochoric contributions and is defined as
\begin{equation}\label{eq_W_lambda}
    W_{\lambda} = \sum_{i=1}^{n_\lambda} \left(\mu_i/\alpha_i\right)  \left( \bar{\lambda}_1^{\alpha_i} + \bar{\lambda}_2^{\alpha_i} + \bar{\lambda}_3^{\alpha_i} - 3 \right) \, ,
\end{equation}
\noindent
where
\begin{equation}\label{eq_theta_lambda}
    \ten{\theta}_\lambda = \left[\mu_1/\alpha_1, \alpha_1, \ldots, \mu_{n_\lambda}/\alpha_{n_\lambda}, \alpha_{n_\lambda}\right]^T \in \mathbb{R}^{2n_\lambda} \,
\end{equation}
\noindent
is the vector of Ogden material parameters, and $n_\lambda$ is the number of Ogden features.
In this work, $n_\lambda=2$.
It is also useful to define the set of Ogden exponents as

\begin{equation}\label{eq_theta_lambda_exponent}
    \mathcal{A} = \left\{\alpha_1, \ldots, \alpha_{n_\lambda}\right\} \, .
\end{equation}
\noindent

Gathering all the material parameters together gives
\begin{equation}\label{eq_theta}
    \ten{\theta} = \left[\ten{\theta}_{I}^T, \ten{\theta}_\lambda^T\right]^T \in \mathbb{R}^{n_\theta} \, ,
\end{equation}
\noindent
with $n_\theta = n_{I} + 2n_\lambda$.
Arranged as a vector, the elements of the set $\mathcal{A}$ in \cref{eq_theta_lambda_exponent} form the sub-vector $\ten{\theta}_{\alpha} \in \mathbb{R}^{n_\alpha}$ of $\ten{\theta}$, with $n_\alpha = n_\lambda$, whereas the sub-vector of all the remaining material parameters, i.e., of $\ten{\theta}_{I}$ and of the Ogden coefficients $\mu_i/\alpha_i$, is denoted by $\ten{\theta}_{\setminus\alpha} \in \mathbb{R}^{n_\theta - n_\alpha}$.
Both sub-vectors are defined by the positions of their entries within $\ten{\theta}$, and the same subscripts apply to the normalized counterpart $\bar{\ten{\theta}}$ of $\ten{\theta}$ introduced in \cref{section_normalisation_and_weighting}.
The aim of the material model discovery problem is to find the optimal material parameters $\ten{\theta} \in \mathbb{R}^{n_\theta}$ which yield a parsimonious material model that accurately describes the material behavior under the given loading and boundary conditions, as will be described in the following sections.

It is worth examining which physical and mathematical requirements the ansatz in \cref{eq_strain_energy_density_function} fulfills.
Objectivity and material symmetry hold by construction, whereas thermodynamic consistency follows from deriving the stress from a potential.
A more demanding requirement is polyconvexity, i.e., the existence of a function $\hat{W}$, jointly convex in all of its arguments, such that $W(\ten{F}) = \hat{W}\left(\ten{F}, \mathrm{cof}\,\ten{F}, \det \ten{F}\right)$~\citep{Ball1977}.
Polyconvexity implies rank-one convexity, i.e., ellipticity of the equilibrium equations, and, combined with suitable coercivity, guarantees the existence of a minimizer of the total potential energy \citep{Ball1977,Hartmann2003,Linden2023}.
Since polyconvex functions form a convex cone, a strain energy density assembled as a linear combination of features (as in \cref{eq_W_I,eq_W_lambda}) with non-negative weights is polyconvex if all its retained features are.

In two dimensions, only the in-plane stress $\hat{\ten{P}}$, i.e., the in-plane block of the first Piola--Kirchhoff stress tensor $\ten{P}$, enters the equilibrium equations of \cref{section_forward_finite_element_problem}.
The library $\ten{Q}_{I}$, the stress and the further requirements, including the polyconvexity of the individual features, differ between compressible and incompressible materials, which we therefore discuss separately in the following.
For each, we also specify the two-dimensional idealization adopted in this work, i.e., plane strain for the compressible materials of the synthetic data study (\cref{section_synthetic_data_study}) and plane stress for the incompressible material of the experimental data study (\cref{section_experimental_data_study}).

\paragraph{Compressible materials}\label{section_compressible_materials}
For compressible materials, the library $\ten{Q}_{I}=\ten{Q}_{I}(\bar{I}_1, \bar{I}_2, J)$ in \cref{eq_W_I} contains generalized Mooney--Rivlin, Gent--Thomas, and volumetric contributions as follows
\begin{equation}\label{eq_Q_I}
\begin{split}
    \ten{Q}_{I} = \bigg[& (\bar{I}_1 - 3), \; (\bar{I}_2 - 3), \; (\bar{I}_1 - 3)(\bar{I}_2 - 3), \; {(\bar{I}_1 - 3)}^2, \; {(\bar{I}_1 - 3)}^3, \; {(\bar{I}_2 - 3)}^2, \; {(\bar{I}_2 - 3)}^3,\\
        & \ln{(\bar{I}_1/3)}, \; \ln{(\bar{I}_2/3)},
        (J^2 - 1 - 2\ln{(J)})\bigg]^T \in \mathbb{R}^{n_{I}} \, ,
\end{split}
\end{equation}\noindent
with $n_I=10$.
The first Piola--Kirchhoff stress tensor follows from $W$ as
\begin{equation}\label{eq_first_piola_kirchhoff_stress}
    \ten{P} = \frac{\partial W}{\partial \ten{F}} \, .
\end{equation}
\noindent
Under plane strain, $F_{33} = 1$ in addition to the vanishing out-of-plane shear components of $\ten{F}$ (\cref{section_kinematics_of_deformation}), i.e., $\ten{F} = \operatorname{diag}(\hat{\ten{F}}, 1)$, so that $J = \det\hat{\ten{F}}$.
The in-plane stress $\hat{\ten{P}}$ then follows from \cref{eq_first_piola_kirchhoff_stress} with this $\ten{F}$, whereas the out-of-plane stress $P_{33}$, which maintains $F_{33} = 1$, does not enter the two-dimensional problem.

Every feature in \cref{eq_Q_I,eq_W_lambda} is non-negative and vanishes, together with its gradient, at the undeformed state, so that the reference configuration is energy- and stress-free for any choice of the material parameters, while the volumetric feature, whenever its parameter is strictly positive, enforces the growth conditions $W \to \infty$ as $J \to 0^+$ and as $J \to +\infty$.
However, not all features of our library are polyconvex.
Specifically, $\bar{I}_2-3$ \citep[Lemma~2.4]{Hartmann2003}, $\ln(\bar{I}_1/3)$, $\ln(\bar{I}_2/3)$ and the Ogden features with $-3<\alpha_i<3/2$, $\alpha_i \neq 0$, lose ellipticity at sufficiently large stretches, and are thus not polyconvex.
The polyconvexity of $(\bar{I}_1-3)(\bar{I}_2-3)$ is not guaranteed either.
Here, we make the choice of retaining the non-polyconvex features.
This choice preserves the correspondence of the library with the classical models, e.g., the linear $\bar{I}_2$-dependence of the Mooney--Rivlin model and the logarithmic one of the Gent--Thomas model, which could otherwise only be represented by polyconvex substitutes such as $\bar{I}_2^{3/2}-3\sqrt{3}$ \citep[Lemma~2.2]{Hartmann2003}.
The parsimony of the discovered models then allows their ellipticity to be checked a posteriori over the range of deformations of interest.

\paragraph{Incompressible materials}\label{section_incompressible_materials}
For incompressible materials, the constraint $J \equiv 1$ holds, i.e., $J = 1$ at every material point.
The isochoric invariants and principal stretches then coincide with $I_1$, $I_2$ and $\lambda_i$, so that \cref{eq_strain_energy_density_function} reduces to $W = W_{I}\left(I_1, I_2\right) + W_{\lambda}\left(\lambda_1, \lambda_2, \lambda_3\right)$, where $W_{\lambda}$ is given by \cref{eq_W_lambda} with $\lambda_i$ in place of $\bar{\lambda}_i$.
The volumetric feature vanishes identically and is omitted, so that the library $\ten{Q}_{I}=\ten{Q}_{I}(I_1, I_2)$ in \cref{eq_W_I} contains only the generalized Mooney--Rivlin and Gent--Thomas contributions
\begin{equation}\label{eq_Q_I_incompressible}
\begin{split}
    \ten{Q}_{I} = \bigg[& (I_1 - 3), \; (I_2 - 3), \; (I_1 - 3)(I_2 - 3), \; {(I_1 - 3)}^2, \; {(I_1 - 3)}^3, \; {(I_2 - 3)}^2, \; {(I_2 - 3)}^3,\\
        & \ln{(I_1/3)}, \; \ln{(I_2/3)}\bigg]^T \in \mathbb{R}^{n_{I}} \, ,
\end{split}
\end{equation}\noindent
with $n_I=9$.
The first Piola--Kirchhoff stress tensor reads
\begin{equation}\label{eq_first_piola_kirchhoff_stress_incompressible}
    \ten{P} = \frac{\partial W}{\partial \ten{F}} - p\,\ten{F}^{-T} \, ,
\end{equation}
\noindent
where the hydrostatic pressure $p$ is a Lagrange multiplier that enforces $J \equiv 1$.
Under plane stress, the out-of-plane stretch is not prescribed kinematically, but follows directly from the constraint as $F_{33} = 1/\det\hat{\ten{F}}$.
As $F_{33}$ is already fixed by the constraint, the plane-stress condition of vanishing out-of-plane stress $P_{33} = 0$ determines the pressure.
With $(\ten{F}^{-T})_{33} = 1/F_{33}$, \cref{eq_first_piola_kirchhoff_stress_incompressible} gives $p = F_{33}\,\partial W/\partial F_{33}$.
The in-plane stress reduces to $\hat{\ten{P}} = \partial\tilde{W}/\partial\hat{\ten{F}}$, where $\tilde{W}(\hat{\ten{F}}) = W(\ten{F})\big|_{F_{33} = 1/\det\hat{\ten{F}}}$ is the strain energy density expressed in terms of the in-plane deformation gradient alone.
The incompressible plane-stress problem is thus solved as a standard displacement-based problem for $\tilde{W}$, without pressure unknowns.

Under the constraint $J \equiv 1$, every feature in \cref{eq_Q_I_incompressible,eq_W_lambda} is non-negative and vanishes at the undeformed state, so that the reference configuration is energy-free for any choice of the material parameters.
Unlike for compressible materials, however, the gradients of the features do not vanish there, e.g., $\partial(I_1-3)/\partial\ten{F} = 2\ten{F}$, which equals $2\ten{I}$ at $\ten{F} = \ten{I}$.
As $W$ is objective and isotropic, its gradient at $\ten{F} = \ten{I}$ is hydrostatic, and is absorbed by the pressure $p$ in \cref{eq_first_piola_kirchhoff_stress_incompressible}, so that the reference configuration is stress-free nonetheless.
Under plane stress, accordingly, $\hat{\ten{P}} = \partial\tilde{W}/\partial\hat{\ten{F}}$ vanishes at $\hat{\ten{F}} = \ten{I}$.
The growth conditions in $J$, which the volumetric feature provides for compressible materials, are replaced by the constraint $J \equiv 1$.
Regarding polyconvexity, $(I_1-3)^k$, $k=1,2,3$, remain polyconvex, and $I_2-3$, unlike $\bar{I}_2-3$ for compressible materials, is polyconvex, like its powers, while the Ogden features are polyconvex for the wider range $|\alpha_i| \geq 1$ \citep{Ball1977}.
The logarithmic features, in contrast, still lose ellipticity, e.g., in simple shear beyond an amount of shear of $\sqrt{3}$, and the polyconvexity of $(I_1-3)(I_2-3)$ is not guaranteed either.
As for compressible materials, the non-polyconvex features are retained, and the ellipticity of the discovered model can be checked a posteriori.

\subsection{The forward FE problem}\label{section_forward_finite_element_problem}

\begin{figure}[tb]
    \centering
    \includegraphics[width=0.3\linewidth]{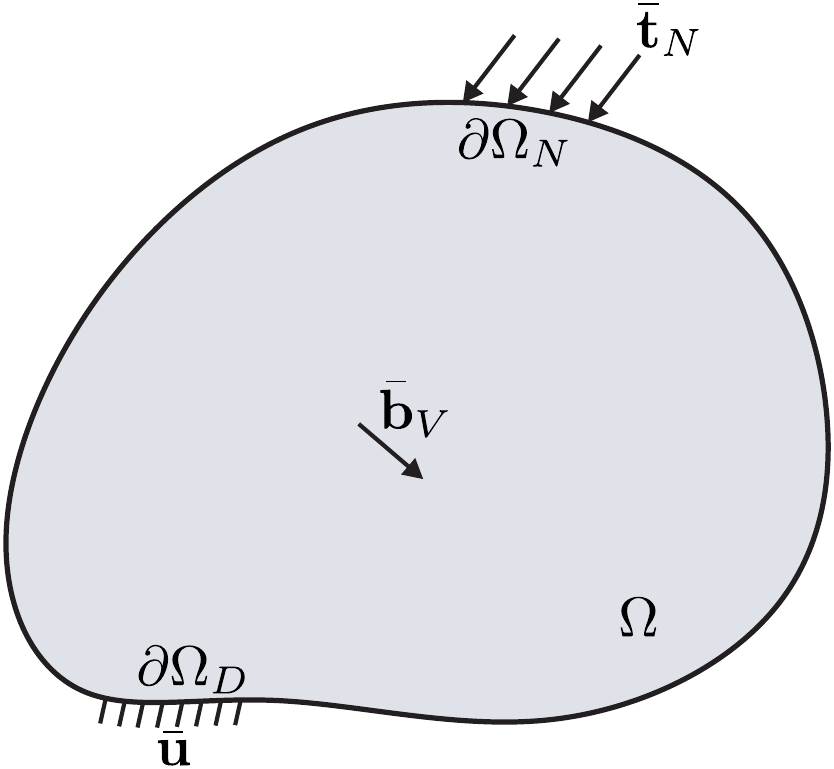}
    \caption[]{The BVP of a deformable solid whose material law is to be discovered.}\label{fig_mechanical_potato}
\end{figure}

Let us consider the boundary-value problem (BVP) of a deformable solid occupying the domain $\Omega\subset\mathbb{R}^d$ with boundary $\partial \Omega$, composed of the disjoint subsets $\partial \Omega_D$ and $\partial \Omega_N$, illustrated in \cref{fig_mechanical_potato}.
The solid is subjected to the imposed displacements $\bar{\ten{u}}$ on the Dirichlet boundary $\partial \Omega_D$, to the imposed tractions $\bar{\ten{t}}_N$ on the Neumann boundary $\partial \Omega_N$, and to body forces per unit reference volume $\bar{\ten{b}}_V$.
Although $\bar{\ten{t}}_N=\ten{0}$ and $\bar{\ten{b}}_V=\ten{0}$ in this work, the corresponding terms are kept in what follows for completeness.
The total potential energy of the deformable solid is given by
\begin{equation}\label{eq_total_potential_energy}
    \Pi = \int_\Omega W \, \mathrm{d}V - \int_\Omega \bar{\ten{b}}_V \cdot \ten{u} \, \mathrm{d}V - \int_{\partial \Omega_N} \ten{\bar{t}}_N \cdot \ten{u} \, \mathrm{d}A \, .
\end{equation}

Equilibrium configurations are stationary points of $\Pi$.
We therefore seek the displacement field $\ten{u} \in \mathcal{U} = \{\ten{u}: \Omega \rightarrow \mathbb{R}^d \, | \, \text{sufficiently regular}, \ten{u} = \bar{\ten{u}} \text{ on } \partial \Omega_D\}$ such that $\delta \Pi = 0$ for all admissible but otherwise arbitrary virtual displacements $\delta \ten{u} \in \mathcal{U}_0 = \{\delta \ten{u}: \Omega \rightarrow \mathbb{R}^d \, | \, \text{sufficiently regular}, \delta \ten{u} = \ten{0} \text{ on } \partial \Omega_D\}$, which leads to the weak form of the BVP as
\begin{equation}\label{eq_weak_form}
     \delta \Pi = \int_\Omega \ten{P}:\nabla_{\ten{X}}{ \left(\delta \ten{u}\right)} \, \mathrm{d}V - \int_\Omega \bar{\ten{b}}_V \cdot \delta \ten{u} \, \mathrm{d}V - \int_{\partial\Omega_N} \bar{\ten{t}}_N \cdot \delta \ten{u} \, \mathrm{d}A \overset{!}{=} 0 \quad \forall \, \delta \ten{u} \in \mathcal{U}_0 \, .
\end{equation}

Note that $\ten{P}$ in \cref{eq_weak_form} depends on $\ten{\theta}$ since it is obtained from the material model.
Standard FE discretization leads to the discrete counterpart of \cref{eq_weak_form} as
\begin{equation}\label{eq_weak_form_discretised}
    \delta \ten{U}^T \left[\ten{F}_\text{int}\left(\ten{U}(\ten{\theta}),\ten{\theta}\right) - \ten{F}_\text{ext} \right] \overset{!}{=} 0 \quad \forall \, \delta \ten{U} \in \mathcal{U}_0^h \, ,
\end{equation}
\noindent
where $\ten{U} \in \mathbb{R}^{\left|\mathcal{D}\right|}$ is the vector of nodal displacements (for which we explicitly denote the dependence on $\ten{\theta}$), $\ten{F}_\text{int} \in \mathbb{R}^{\left|\mathcal{D}\right|}$ is the internal force vector, and $\ten{F}_\text{ext} \in \mathbb{R}^{\left|\mathcal{D}\right|}$ is the external force vector.
The displacement field $\ten{u}$ is recovered from $\ten{U}$ by interpolation with the shape functions.
Both symbols denote the same solution, in its continuous and discrete representations.
$\mathcal{D}$ is the set of all degrees of freedom (DOFs) in the FE model, and $\left|\mathcal{D}\right|$ is the total number of DOFs.
It splits into the Dirichlet DOFs $\mathcal{D}_D \subset \mathcal{D}$, where the nodal displacements are prescribed by the Dirichlet boundary conditions, and the free DOFs $\mathcal{D}_f = \mathcal{D} \setminus \mathcal{D}_D$.
Accordingly, the admissible virtual nodal displacements belong to the set $\mathcal{U}_0^h = \{\delta \ten{U} \in \mathbb{R}^{\left|\mathcal{D}\right|} \, | \, \delta U_j = 0 \text{ for all } j \in \mathcal{D}_D\}$.
Defining the finite element residual $\ten{r} \in \mathbb{R}^{\left|\mathcal{D}\right|}$ as

\begin{equation}\label{eq_residual_discretised}
    \ten{r}\left(\ten{U}(\ten{\theta}),\ten{\theta}\right) = \ten{F}_\text{int}\left(\ten{U}(\ten{\theta}),\ten{\theta}\right) - \ten{F}_\text{ext} \, ,
\end{equation}
\noindent
and recalling that $\delta \ten{U}$ is arbitrary at the free DOFs only, the equilibrium configuration of the solid eventually corresponds to the solution of the nonlinear system of equations

\begin{equation}\label{eq_equilibrium_discretised}
    \ten{r}_f\left(\ten{U}(\ten{\theta}),\ten{\theta}\right) \overset{!}{=} \ten{0} \, ,
\end{equation}
\noindent
where $\ten{r}_f$ is the restriction of $\ten{r}$ to $\mathcal{D}_f$.
At the Dirichlet DOFs $\mathcal{D}_D$, the residual does not vanish but delivers the reaction forces.

Given $\ten{\theta}$, this forward FE problem is solved at $n_t$ time steps $t \in \{1, \dots, n_t\}$.
Here and in the following, the subscript $t$ denotes a quantity at time step $t$, e.g., $\ten{U}_t$, and is appended after a comma to quantities that already carry a subscript, e.g., $C_{u,t}$ in \cref{section_optimisation_problem}, whereby the comma does not denote differentiation.
At each time step $t$:
\begin{itemize}
    \item The nodal displacements $\ten{U}_t$ are solved for via Newton--Raphson's method with the settings in \cref{tab_parameters}.
    In case of no convergence, the load increment of the time step is halved, repeatedly if needed, up to the smallest admitted step fraction, beyond which the forward analysis is regarded as failed.
    \item The resultant scalar-valued reaction forces $R_t^s = \ten{r}_t \cdot \ten{\mathcal{I}}_\mathrm{reac}^s$ are computed.
\end{itemize}
Note that $\ten{\mathcal{I}}_\mathrm{reac}^s \in \mathbb{R}^{\left|\mathcal{D}\right|}$ is a zero vector with unit entries at the Dirichlet DOFs $\mathcal{D}_D^s \subset \mathcal{D}_D$ of boundary set $s$ in the direction of the resultant force, for $s \in \{1, \dots, n_s\}$, where $n_s$ is the number of boundary sets with known resultant reaction forces.
The resultant reaction forces are then gathered in the vector $\ten{R}_t = \left[R_t^1, \dots, R_t^{n_s}\right]^T \in \mathbb{R}^{n_s}$.

We rely on the open-source finite element library \mbox{FEniCSx} (version 0.9) and on the automatic differentiation of variational forms provided by its Unified Form Language \citep{Alnæs2014}, both for the forward FE problem and for the adjoint sensitivities of the gradient-based discovery.
The adjoint method delivers the gradient of the discretized cost function with respect to all $n_\theta$ material parameters, exact up to the convergence tolerance of the forward solves, at the price of a single additional linear solve per time step, i.e., at a cost independent of $n_\theta$.
It is therefore cheaper than the direct differentiation of the displacements, which requires $n_\theta$ linear solves per time step, and than finite-difference approximations, which require $n_\theta$ additional nonlinear FE analyses per gradient evaluation and are prone to truncation and round-off errors.
For details on the adjoint sensitivity analysis, see~\ref{section_app_adjoint_sensitivity_analysis}.

\subsection{Optimization problem}\label{section_optimisation_problem}

The material model is discovered from data measured at every time step $t$: the full-field displacements, e.g., from DIC, and the resultant reaction forces $\ten{R}_t^\mathrm{exp} \in \mathbb{R}^{n_s}$, from a load cell.
The displacements are measured at discrete points, and we assume that they are available at the nodes of the FE mesh (e.g., by adopting the DIC mesh as FE mesh), so that they are gathered in the vector $\ten{U}_t^\mathrm{exp} \in \mathbb{R}^{\left|\mathcal{D}\right|}$, the measured counterpart of $\ten{U}_t$.
Where a measured displacement field is needed, e.g., for visualization, it is recovered from $\ten{U}_t^\mathrm{exp}$ by interpolation with the shape functions.
We further denote by $\bar{u}$ the total applied displacement, i.e., the relative displacement between the loaded boundaries in the loading direction at the final time step $t = n_t$, and by $L_Y$ the length of the domain in the loading direction.
The problem setup as well as the synthetic and experimental datasets are described in \cref{section_results_discussion}.

The optimization problem for the material model discovery task is defined in terms of the design variables $\bar{\ten{\theta}}$, related to the original material parameters $\ten{\theta}$ through a normalization process explained in \cref{section_normalisation_and_weighting}, as follows:
\begin{subequations}\label{eq_cost_function}
    \begin{gather}
        \underset{\bar{\ten{\theta}}}{\mathrm{\min}}\!: C(\bar{\ten{\theta}}) = \underbrace{\dfrac{1}{n_t} \sum_{t=1}^{n_t} \Bigg(C_{u,t}\left(\ten{U}_t(\bar{\ten{\theta}})\right) + C_{R,t}\left(\ten{R}_t(\bar{\ten{\theta}})\right) \Bigg)}_{C_{uR} \, (=\overline{\mathrm{MSE}})} + \underbrace{\vphantom{\dfrac{1}{n_t} \sum_{t=1}^{n_t} \Bigg(} C_\theta(\bar{\ten{\theta}}_{\setminus\alpha})}_{\text{regularization}} \, , \label{eq_cost_function_a} \\
        \text{s.t.}: \left\{ \begin{array}{{r@{\;}l}}
        {-\bar{\theta}_\mathrm{max} \leq \bar{\theta}_i \leq \bar{\theta}_\mathrm{max},} & {\quad \text{if } \bar{\theta}_i \in \bar{\mathcal{A}}} \, , \\
        {0 \leq \bar{\theta}_i \leq \bar{\theta}_\mathrm{max},} & {\quad \text{otherwise}} \, ,
        \end{array} \right. \label{eq_cost_function_b}
    \end{gather}
\end{subequations}

\noindent
where the cost function $C$ is the sum of the normalized mean squared error ($\overline{\mathrm{MSE}}$) between the FE-predicted and the measured displacement and reaction force data, denoted by $C_{uR}$, and a regularization term $C_\theta$ which promotes sparsity in the weights of the material features.
The ingredients of the cost function in \cref{eq_cost_function_a} are defined as
\begin{subequations}\label{eq_cost_ingredients}
    \begin{align}
        C_{u,t}(\ten{U}_t) &= \frac{\lambda_u}{V \bar{u}^2}\,\Bigg(\ten{U}_t - \ten{U}_t^\mathrm{exp}\Bigg)^T \ten{M}\,\Bigg(\ten{U}_t - \ten{U}_t^\mathrm{exp}\Bigg) \,, \qquad \ten{M} = \bigcup_{e=1}^{n_e} \ten{M}_e \in \mathbb{R}^{\lvert\mathcal{D}\rvert\times\lvert\mathcal{D}\rvert}\,, \quad \ten{M}_e = \int_{\Omega_e} \ten{\Phi}^T \ten{\Phi}\, \mathrm{d}V \,,
        \label{eq_cost_ingredients_a} \\
        C_{R,t}(\ten{R}_t) &= \frac{\lambda_R}{n_s \left\|\ten{R}^\mathrm{exp}\right\|_\infty^2}\,\left\|\ten{R}_t - \ten{R}_t^\mathrm{exp}\right\|_2^2 \,, \label{eq_cost_ingredients_b} \\
        C_\theta\left(\bar{\ten{\theta}}_{\setminus\alpha}\right) &= \lambda_\theta \dfrac{1}{n_\theta - n_\alpha} {\left\|\bar{\ten{\theta}}_{\setminus\alpha}\right\|}_1 \, , \label{eq_cost_ingredients_c}
    \end{align}
\end{subequations}

\noindent
where $\ten{M}$ is the FE Gram (mass-like) matrix, with $\bigcup$ the assembly operator over the $n_e$ elements, $\Omega_e$ the domain of element $e$ and $\ten{\Phi}$ the matrix of its shape functions.
The quadratic form in \cref{eq_cost_ingredients_a} is the integral over $\Omega$ of the squared pointwise Euclidean norm of the residual of the interpolated displacement fields, $\int_\Omega \left\|\ten{u}_t - \ten{u}_t^\mathrm{exp}\right\|_2^2\,\mathrm{d}V$.
Unlike a plain sum of squared nodal residuals, it weights each node by the volume it represents and is thus independent of the mesh density.
$\ten{R}_t - \ten{R}_t^\mathrm{exp}$ in \cref{eq_cost_ingredients_b} collects the residuals of the $n_s$ resultant reaction forces.
Normalizing by the total applied displacement $\bar{u}$ and by the largest magnitude $\left\|\ten{R}^\mathrm{exp}\right\|_\infty$ of the measured reaction forces over all time steps and boundary sets, where $\ten{R}^\mathrm{exp} \in \mathbb{R}^{n_s n_t}$ stacks the vectors $\ten{R}_t^\mathrm{exp}$ of all time steps, renders $C_{u,t}$ and $C_{R,t}$ dimensionless, while normalizing by $n_s$ makes $C_{R,t}$ independent of the number of boundary sets with known resultant reaction force.
Averaging the squared displacement error over the domain volume $V = \int_\Omega \mathrm{d}V$ in \cref{eq_cost_ingredients_a} similarly makes $C_{u,t}$ independent of the domain size.
The weighting coefficients $\lambda_u$ and $\lambda_R$ in \cref{eq_cost_ingredients_a,eq_cost_ingredients_b} make the two data-mismatch contributions commensurable, such that neither of them dominates the cost undesirably.
Their definitions are given in \cref{section_normalisation_and_weighting}. 

Finally, ${\left\|\bar{\ten{\theta}}_{\setminus\alpha}\right\|}_1$ is the $\ell_1$-norm of the design variables except the Ogden exponents.
The sparsity-promoting term drives the weights of the non-contributing material features to zero and thereby yields a parsimonious material model.
The Ogden exponents are left out on purpose, as an Ogden feature is switched off by its coefficient $\mu_i/\alpha_i$ alone, which is penalized, whereas its exponent shapes the feature rather than weighing it.
Penalizing the exponent as well would merely pull it toward zero, which would hinder the discovery of the Ogden features.
The contribution of the $\ell_1$-norm is scaled by the number of penalized material parameters $n_\theta - n_\alpha$, so that $C_\theta / \lambda_\theta$ is their mean normalized magnitude, and by the regularization parameter $\lambda_\theta$, which controls the trade-off between the accuracy of the fit and the sparsity of the discovered model (see \cref{section_discovery_algorithm}).

The two data-mismatch contributions are complementary and both essential.
For the purely displacement-driven setups considered here ($\bar{\ten{b}}_V = \ten{0}$ and $\ten{\bar{t}}_N = \ten{0}$), the total potential energy in \cref{eq_total_potential_energy} is linear in $W$, so the rescaling $W \mapsto c \, W$ with $c > 0$ leaves the equilibrium displacement field $\ten{u}$ unchanged while mapping $\ten{R} \mapsto c \, \ten{R}$.
Hence $C_{u,t}$ alone identifies the weights $\ten{\theta}_{\setminus\alpha}$ only up to a common positive factor (while the Ogden exponents are unaffected by the rescaling).
It is $C_{R,t}$ that fixes this factor.
Conversely, the $n_s \ll \left|\mathcal{D}\right|$ reaction forces cannot resolve the local deformation modes that discriminate between candidate material models.
In short, $C_{u,t}$ determines the shape of $W$, whereas $C_{R,t}$ determines its magnitude.
When several datasets from different experiments are used, as in \cref{section_experimental_data}, the data-mismatch term $C_{uR}$ is averaged over the datasets, and the regularization term is added once.

The bound constraints in~\cref{eq_cost_function_b}, with $\bar{\theta}_{\max}$ given in~\cref{tab_parameters}, keep the search space compact and physically meaningful, negative values being allowed only for the Ogden exponents, whose normalized set is denoted by $\bar{\mathcal{A}}$.
Restricting all the other parameters to be non-negative has three consequences.
First, as all the features are non-negative and non-decreasing along proportional stretching paths from the reference configuration, so is the strain energy density.
Second, the discovered model is polyconvex whenever all its retained features are (\cref{section_constitutive_response}).
Third, the constraint prevents the mutual cancellation of large parameters of opposite sign, which would corrupt the sparsity-promoting action of the $\ell_1$ term in \cref{eq_cost_ingredients_c} without improving the data mismatch.
Negative Ogden exponents are admitted, as Ogden features can be polyconvex for either sign of the exponent (\cref{section_constitutive_response}), and constraining the coefficients $\mu_i/\alpha_i$ to be non-negative is equivalent, for active Ogden terms, to the classical requirement $\mu_i\alpha_i>0$ for physically plausible stress--stretch curves \citep{Hartmann2003}.
Thanks to the normalization described in \cref{section_normalisation_and_weighting}, one and the same upper bound $\bar{\theta}_{\max}$ applies to all the design variables.
The bounds are kept deliberately narrow.
They exclude the pairing of a very large Ogden coefficient with a very small Ogden exponent or vice versa, and a compact search space speeds up the convergence of the optimization in \cref{eq_cost_function_a}. 
No active parameter of the selected models lies at a bound in the studies of \cref{section_results_discussion}, so that the bounds do not restrict the discovered models.

For synthetic data, \ref{section_app_minimum_cost_confidence_interval} provides a confidence interval for the minimum of the cost in \cref{eq_cost_function_a}, against which the discovered models are assessed.

\subsection{Normalization and weighting}\label{section_normalisation_and_weighting}

The design variables $\bar{\ten{\theta}} = \ten{\theta} \oslash \ten{\theta}_{sf}$, i.e., the normalized material parameters, are obtained through the element-wise (Hadamard) division, denoted by $\oslash$, of the material parameters vector $\ten{\theta}$ by the positive scaling factors grouped in vector $\ten{\theta}_{sf}$.

To obtain physically meaningful scaling factors, we calibrate a linear elastic strain energy density function
\begin{equation}\label{eq_W_lin}
    W_\mathrm{lin} = 
    \theta_\mathrm{lin,vol} \, \mathrm{tr}^2\left(\ten{\varepsilon}\right)+
    \theta_\mathrm{lin,iso}\, \mathrm{dev}\left(\ten{\varepsilon}\right) : \mathrm{dev}\left(\ten{\varepsilon}\right) \, ,
\end{equation}

\noindent
with the infinitesimal strain tensor and its deviatoric part given by
\begin{equation}\label{eq_infinitesimal_strain}
        \ten{\varepsilon} = \dfrac{1}{2}\left(\nabla_{\ten{X}} \ten{u} + \nabla_{\ten{X}}^T \ten{u}\right) \, ,\quad  
        \mathrm{dev}\left(\ten{\varepsilon}\right) = \ten{\varepsilon} - \dfrac{1}{3}\mathrm{tr}\left(\ten{\varepsilon}\right)\ten{I} \, .
\end{equation}

Since hyperelastic materials behave almost linearly in small deformations, only the first $n_{t,\mathrm{lin}}$ time steps are considered in this calibration, i.e., those falling within the small-strain window in which the nominal stretch, i.e., one plus the applied displacement divided by $L_Y$, does not exceed a small threshold $\lambda_\mathrm{lin}$ (\cref{tab_parameters}).
The applied displacement at the end of this window is denoted by $\bar{u}_{\mathrm{lin}}$.
A simple FEMU identification problem with $\lambda_u = \lambda_R = 1$ and without the regularization term is thus solved to find $\ten{\theta}_\mathrm{lin} = \left[\theta_\mathrm{lin,iso}, \theta_\mathrm{lin,vol}\right]^T$, whose entries are readily interpreted as the shear modulus $\mu$ and half of the bulk modulus $\kappa/2$, respectively.

These linear elastic material parameters are then used to define the scaling factors of the hyperelastic material parameters as
\begin{equation}\label{eq_theta_sf}
    \ten{\theta}_{sf} = \left[\underbrace{\theta_\mathrm{lin,iso}, \; \cdots}_{\text{isochoric features}} \, , \; \underbrace{\theta_\mathrm{lin,vol}}_{\text{volumetric feature}} \, , \; \underbrace{\theta_\mathrm{lin,iso}, \; 1.0, \; \cdots}_{\text{Ogden features}}\right]^T \in \mathbb{R}^{n_\theta} \, ,
\end{equation}

\noindent
i.e., the parameters weighing the isochoric and the volumetric features of $\ten{Q}_{I}$ in \cref{eq_Q_I} are scaled by $\theta_\mathrm{lin,iso}$ and $\theta_\mathrm{lin,vol}$, respectively, whereas, for each Ogden term in \cref{eq_W_lambda}, the coefficient $\mu_i/\alpha_i$ is scaled by $\theta_\mathrm{lin,iso}$ and the exponent $\alpha_i$ is left unscaled, being already dimensionless.
The optimization problem in \cref{eq_cost_function} is thus dealt with in terms of the normalized material parameters $\bar{\ten{\theta}}$. 
This normalization makes the design variables dimensionless and, for the features that dominate the small-strain response, of order one, which improves the conditioning of the optimization problem.
It also makes the values of the regularization parameter $\lambda_\theta$ in \cref{eq_cost_ingredients_c} and of the bound $\bar{\theta}_{\max}$ in \cref{eq_cost_function_b} comparable across problems, whereas they would otherwise be problem-dependent and difficult to tune.
The weights of strongly stiffening features, which do not contribute at small strains, may however remain well below order one (\cref{section_experimental_convergence}).
In the incompressible case (\cref{section_experimental_data}), the volumetric terms are dropped from Eqs.~\eqref{eq_W_lin} and~\eqref{eq_theta_sf}, so that $\ten{\theta}_{\mathrm{lin}} = \theta_{\mathrm{lin,iso}}$.

The linear elastic solution likewise defines the weighting coefficients of the two data-mismatch contributions as
\begin{subequations}\label{eq_weights}
    \begin{align}
        \lambda_u^{-1} &= \dfrac{1}{n_{t,\mathrm{lin}}} \sum_{t=1}^{n_{t,\mathrm{lin}}} \dfrac{1}{V \bar{u}_\mathrm{lin}^2} \Bigg(\ten{U}_t(\ten{\theta}_{\mathrm{lin}}) - \ten{U}_t^\mathrm{exp}\Bigg)^T \ten{M}\,\Bigg(\ten{U}_t(\ten{\theta}_{\mathrm{lin}}) - \ten{U}_t^\mathrm{exp}\Bigg) \, , \label{eq_weights_a} \\
        \lambda_R^{-1} &= \dfrac{1}{n_{t,\mathrm{lin}}} \sum_{t=1}^{n_{t,\mathrm{lin}}} \dfrac{1}{n_s \left\|\ten{R}^\mathrm{exp}_\mathrm{lin}\right\|_\infty^2} {\left\|\ten{R}_t(\ten{\theta}_\mathrm{lin}) - \ten{R}_t^\mathrm{exp}\right\|}_2^2 \, , \label{eq_weights_b}
    \end{align}
\end{subequations}

\noindent
i.e., as the reciprocals of the data-mismatch costs in \cref{eq_cost_ingredients_a,eq_cost_ingredients_b} at the linear elastic solution, the linear elastic costs, as obtained from the above calibration, carried out with $\lambda_u = \lambda_R = 1$.
Unlike in \cref{eq_cost_ingredients_a,eq_cost_ingredients_b}, however, the residuals are normalized by the data of the small-strain window itself, i.e., by $\bar{u}_\mathrm{lin}$ and by the largest magnitude $\left\|\ten{R}^\mathrm{exp}_{\mathrm{lin}}\right\|_\infty$ of the measured reaction forces within it, where $\ten{R}^\mathrm{exp}_{\mathrm{lin}} \in \mathbb{R}^{n_s n_{t,\mathrm{lin}}}$ stacks the measured reaction forces of its $n_{t,\mathrm{lin}}$ time steps.
Employing $\lambda_u$ and $\lambda_R$ in the data-mismatch terms in \cref{eq_cost_ingredients_a,eq_cost_ingredients_b} makes the contributions of the displacement and the reaction force channels commensurable.
Otherwise, the minimization problem could silently reduce to a single-channel fit.
In case multiple datasets are used for material model discovery, $\ten{\theta}_\mathrm{lin}$ is calibrated jointly, by minimizing the mean of the data-mismatch costs of all datasets, each over its own small-strain window, whereas the weighting coefficients in \cref{eq_weights} are computed for each dataset separately, from its own linear elastic costs.

\subsection{Discovery algorithm}\label{section_discovery_algorithm}
This section presents the algorithm used to solve the optimization problem in \cref{eq_cost_function}.
We first discuss the properties of the cost function that make this problem challenging, and then describe the optimization strategy devised to address them, from the global-local search to the final model selection and the parallel implementation.

\subsubsection{Challenges in the minimization problem}\label{section_minimisation_problem_challenges}
Before describing the optimization algorithm, we point out the main challenges of the minimization problem in \cref{eq_cost_function}, as they influence the choice of the algorithm.

\begin{figure}[tb]
\centering
    \begin{subfigure}{0.4\textwidth}
        \centering
        \includegraphics[width=\linewidth]{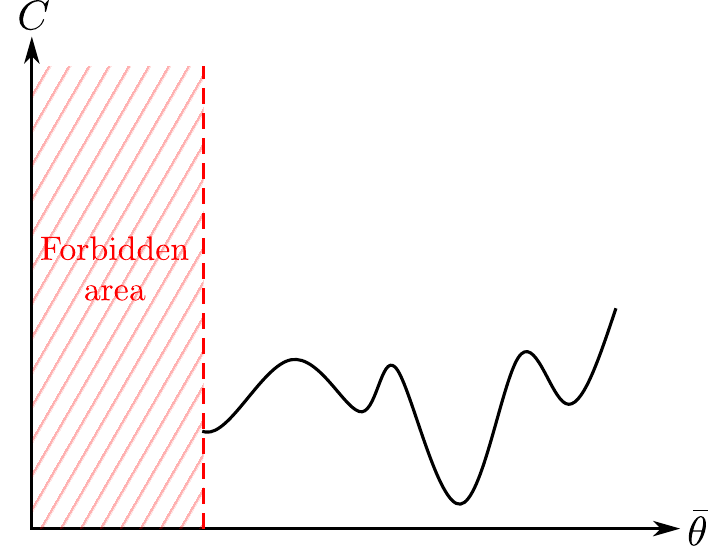}
        \caption{}\label{fig_non_convex_function_a}
    \end{subfigure} \hspace{7mm}
    \begin{subfigure}{0.4\textwidth}
        \centering
        \includegraphics[width=\linewidth]{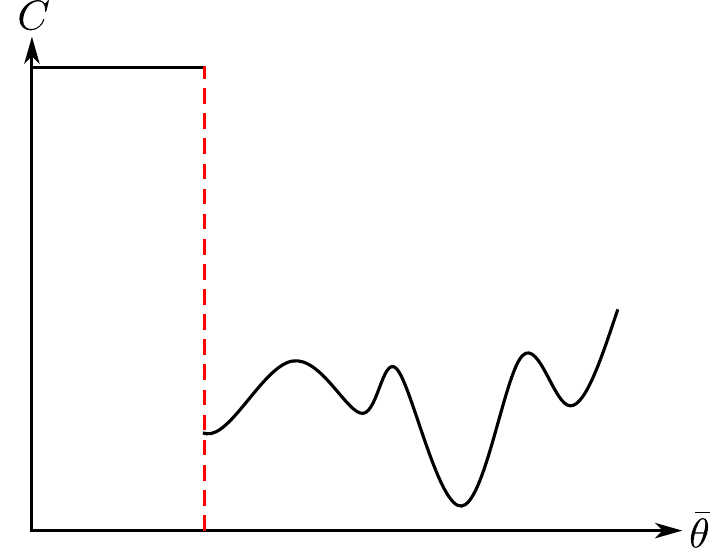}
        \caption{}\label{fig_non_convex_function_b}
    \end{subfigure}
    \caption[]{Schematic one-dimensional section of the cost landscape along a design variable $\bar{\theta}$: (a) non-convex landscape with multiple local minima and a forbidden area, in which the forward FE analysis fails and the cost is undefined; (b) the same landscape after the exception handling, which turns the forbidden area into a flat plateau of infinite cost.}
    \label{fig_non_convex_function}
\end{figure}

The first challenge is that the cost function is nonlinear and, in general, non-convex in the design variables $\bar{\ten{\theta}}$.
Nonlinearity arises from the FE-simulated displacements $\ten{U}_t$ and reaction forces $\ten{R}_t$ depending on the material parameters only implicitly, through the nonlinear equilibrium equations in \cref{eq_equilibrium_discretised}.
This dependence is nonlinear even when the material parameters enter $W$, and hence $\ten{F}_\text{int}$, linearly, as for $W_{I}$ in \cref{eq_W_I}.
The Ogden features in \cref{eq_W_lambda} add a further source of nonlinearity, since their exponents enter nonlinearly already at the level of $W$.

Besides being nonlinear, the FEMU cost is also, in general, non-convex~\citep{Chen2025}.
Since the $\ell_1$ term in \cref{eq_cost_ingredients_c} is convex, any non-convexity stems from the data-mismatch term $C_{uR}$, a nonlinear least-squares function of $\bar{\ten{\theta}}$.
Its Hessian is the sum of a positive semi-definite Gauss--Newton part, built from the first-order sensitivities (\ref{section_app_adjoint_sensitivity_analysis}), and a part that weights the second-order sensitivities in \cref{eq_app_resFE_second_order_sensitivity} by the data residuals.
The latter does not vanish even in linear elasticity, where the displacements depend nonlinearly on the parameters through the inverse of the stiffness matrix, and, as the residuals take either sign, it is indefinite in general.
It vanishes at the minimizer only for noise-free data and an exact model, and is largest far from the minimizer, where the initial guess usually lies.

Non-convexity is thus the price paid for embedding the forward FE solution into the cost.
EGM-EUCLID avoids it, as its equilibrium gap residual is affine in the material parameters, so that its data-mismatch term is convex; the price paid is that the differentiation of the measured displacements amplifies the measurement noise \citep{Roux2020}, and that convexity requires a library of features entering $W$ linearly, so that the Ogden exponents can only be drawn from a set of predefined candidate values.
FEMU trades convexity for robustness to noise and for a library that admits the Ogden exponents as continuous design variables.
Due to its non-convexity, the cost landscape can exhibit many local minima, as sketched in \cref{fig_non_convex_function_a}, in which a purely local, gradient-based optimizer is likely to get trapped depending on the initial guess.

Note that the $\ell_1$ term does not make the cost non-smooth.
As all the penalized design variables are non-negative by \cref{eq_cost_function_b}, it reduces to their sum, which is linear on the feasible set.
The sparse solutions sought by the discovery lie at the lower bounds of these variables, where the optimality conditions are governed by the bound constraints rather than by the non-differentiability of the absolute value (\ref{section_app_adjoint_sensitivity_analysis}).

The second challenge is that the forward FE analysis may break down for non-physical material models or parameter combinations, since the bound constraints in \cref{eq_cost_function_b} do not guarantee that every admissible $\bar{\ten{\theta}}$ yields a solvable forward problem.
Large weights of the non-elliptic features (\cref{section_constitutive_response}) or extreme Ogden exponents may cause loss of material stability, a singular or severely ill-conditioned tangent stiffness matrix, or element inversion with $J \leq 0$.
Under extreme regularization, all the material features may even be eliminated, which leaves a singular stiffness matrix.
In all these cases, the Newton iterations of the forward FE problem in \cref{section_forward_finite_element_problem} fail to converge, and neither the cost nor its gradient is defined.
The cost landscape therefore includes forbidden areas, as sketched by the hatched region in \cref{fig_non_convex_function_a}.
Their extent is not known a priori, as it depends on the material feature library, on the specimen geometry and on the applied loading, so that they cannot be excluded through explicit constraints.

To keep the optimization running, we handle the failure of the forward FE analysis as an exception.
The cost is set to $C = \infty$ and its gradient to zero, which turns the forbidden areas into a flat plateau of infinite cost, as sketched in \cref{fig_non_convex_function_b}.
This treatment makes the cost discontinuous at the boundaries of the forbidden areas.
Altogether, these challenges rule out the use of a purely local, gradient-based minimization and call for a global optimization strategy suited to non-convex problems with a discontinuous cost.

\subsubsection{Optimization strategy}\label{section_optimisation_strategy}
To address these challenges, our optimization strategy combines a two-stage discovery, which separates the sparsity-promoting model selection from the unbiased calibration of the retained parameters, with a global-local search at both stages that explores the non-convex cost landscape.
The regularization parameter is escalated over a sequence of values, from which the final model is selected, and the whole procedure lends itself to an efficient parallel implementation.

\paragraph{Two-stage discovery}
Our optimization strategy consists of two successive stages:

\begin{enumerate}[label=(\roman*), leftmargin=*, itemsep=2pt]
    \item \emph{Model discovery.} The $\ell_1$-regularized problem in \cref{eq_cost_function} is solved; its regularization term drives the weights of the non-contributing material features toward zero, thereby facilitating the selection of a sparse material model.
    \item \emph{Thresholding and calibration.} The material parameters that the previous stage has driven toward zero are eliminated, and the remaining ones are calibrated to the data by a subsequent, unregularized optimization, which delivers the final candidate solution.
\end{enumerate}

Both stages are carried out by Basin-Hopping~\citep{Wales1997, Wales2004}.
The thresholding operation follows \citet{Flaschel2021a}: the design variables $\bar{\theta}_i$ whose magnitude falls below the threshold $\epsilon_{\theta}$ (\cref{tab_parameters}) are set exactly to zero, labeled inactive and eliminated from the optimization, whereas, for each Ogden term in \cref{eq_W_lambda}, the whole term is eliminated as soon as either its coefficient or its exponent falls below $\epsilon_{\theta}$ in magnitude.
Only the remaining active parameters enter the subsequent optimization, which is performed without the $\ell_1$-regularization term, so that they are calibrated to the data without any bias.
Whenever its solution contains further parameters below $\epsilon_{\theta}$, the thresholding is repeated, up to $\mathrm{max\_threshold\_stages}$ times, until no parameter can be eliminated any more.
Each of these thresholding stages is solved with a reduced budget of $\lfloor\texttt{niter}/2\rfloor$ Basin-Hopping cycles, with $\lfloor\cdot\rfloor$ denoting the floor function, since only the remaining active parameters are calibrated.
Eliminating parameters may, however, leave a model for which the forward FE analysis fails, e.g., when the remaining features lead the material model to lose stability in the course of the loading (see \cref{section_minimisation_problem_challenges}).
In this case, the run is stopped and marked as invalid by assigning it an infinite cost, i.e., $C(\bar{\ten{\theta}}^*) = \infty$.

\paragraph{Global-local search strategy}\label{section_global_local_search}
Basin-Hopping~\citep{Wales1997} is a stochastic method that searches for the global minimum of a scalar function by combining a global stepping algorithm with a local minimization at each cycle.
Each of its cycles consists of a random perturbation of the design variables, a local gradient-based minimization, and the acceptance or rejection of the new point according to a Metropolis criterion on the minimized cost.
We employ the Basin-Hopping implementation of SciPy~\citep{Virtanen2020}.

The settings of the Basin-Hopping optimization, whose values are listed in \cref{tab_parameters}, are chosen as follows.
The temperature $T$ and the step size $\texttt{stepsize}$ are kept at their default values.
The former enters the Metropolis criterion, whereby a step is always accepted if it lowers the cost and is otherwise accepted with probability $\exp\left(-\Delta C/T\right)$, where $\Delta C > 0$ is the cost increase from the current to the newly found local minimum. 
The latter is the half-width of the uniform random perturbation applied to each design variable, whereby the normalization of \cref{section_normalisation_and_weighting} facilitates using a unified value for all the design variables.
SciPy adapts the step size during the run so as to approach a target acceptance rate.
We update it every $\texttt{interval}$ cycles, with $\texttt{interval} \ll \texttt{niter}$, so that it is tuned early within the $\texttt{niter}$ cycles of each run.
The stochastic stepping is driven by a pseudorandom number generator seeded with $\mathrm{rand\_seed}$, which is varied over the sufficiently large $\mathrm{num\_rand\_seeds}$ runs to ensure a rather thorough exploration of the cost landscape.

The local minimization at each cycle is carried out by the Sequential Least Squares Programming (SLSQP) method \citep{Kraft1988}, a gradient-based algorithm which solves a quadratic programming subproblem built from a quadratic model of the cost at each iteration, with a quasi-Newton approximation of the Hessian of the Lagrangian, and from a linearization of the constraints, thereby accommodating the bound constraints in \cref{eq_cost_function_b}.
We allow at most $\texttt{maxiter}$ iterations and set a precision target $\texttt{ftol}$ (\cref{tab_parameters}), the latter controlling the final accuracy with which the various optimality conditions are checked, namely the gradient of the Lagrangian, the absolute sum of the constraint violations, the computed step size and the objective function changes.
A tight tolerance, sitting slightly above the machine precision, is needed because the minimum attainable cost is itself very small, down to machine precision in the noiseless case of synthetic data (see~\ref{section_app_minimum_cost_confidence_interval}), so that the default value ($\texttt{ftol} = 10^{-6}$) would terminate the local minimization well above the noise floor of the data --- quite prematurely especially in the noiseless case.

Each iteration of the local minimization at the parameters $\ten{\theta}$ comprises, for each time step $t \in \{1,\dots,n_t\}$, a nonlinear FE analysis yielding $\ten{U}_t$ and $R_t^s$, $s \in \{1,\dots,n_s\}$, and a linear adjoint FE analysis yielding the contribution of the time step to the gradient $\partial C/\partial\bar{\ten{\theta}}$ (\ref{section_app_adjoint_sensitivity_analysis}), followed by the SLSQP update of the design variables.
Every run of the discovery stage starts from the same initial guess $\bar{\ten{\theta}}_{\mathrm{init}}$ in \cref{tab_parameters}, whose Ogden exponents are set to zero so as not to favor either sign.
In terms of $\ten{\theta} = \bar{\ten{\theta}} \odot \ten{\theta}_{sf}$, each invariant-based feature thus enters with the linear elastic modulus of its kind in \cref{eq_theta_sf} as its weight, while the Ogden features vanish identically.
As their gradients with respect to both their coefficients and their exponents vanish as well at zero exponents (\ref{section_app_adjoint_sensitivity_analysis}), the Ogden features are activated only by the random perturbations of Basin-Hopping.

Within a Basin-Hopping run, the first local minimization starts from this initial guess and every subsequent one from a random perturbation of the last accepted local minimum.
Each thresholding stage, in turn, starts from the thresholded solution of the preceding stage, restricted to its active parameters, the eliminated ones being kept at zero.
Each Basin-Hopping run performs its full number of cycles without early stopping, and returns the best accepted local minimum found over all its cycles.
The linear elastic calibration in \cref{section_normalisation_and_weighting} is solved in the same way, starting from $\ten{\theta}_\mathrm{lin,init}$, with $\texttt{niter}_\mathrm{lin}$ Basin-Hopping cycles (\cref{tab_parameters}), without upper bounds and without thresholding.

\paragraph{Regularization parameter escalation and model selection}\label{section_model_selection}
The pseudocode in \cref{alg_optimisation} summarizes how the above ingredients are combined into the overall discovery algorithm.
As the regularization parameter $\lambda_{\theta}$ governs the trade-off between the accuracy of the fit and the sparsity of the discovered model, it is not fixed a priori, but escalated over a logarithmically spaced sequence of $\mathrm{num\_escalation\_levels}$ values, starting from $\lambda_{\theta,\mathrm{init}}$ (\cref{tab_parameters}), so that the escalation traces the whole trade-off, from a weakly regularized fit to a model in which all the material parameters are driven to zero due to a strong regularization.
Thanks to the normalized cost in \cref{eq_cost_function_a}, the same escalation, from $\lambda_\theta = 10^{-10}$ to $10^{10}$, covers the whole trade-off for all the datasets of \cref{section_results_discussion}.

\begin{algorithm}[!tbp]
\caption{Optimization algorithm for FEMU-EUCLID}\label{alg_optimisation}
\begin{algorithmic}[1]
\Require $\bar{\ten{\theta}}_\mathrm{init}$, $\lambda_{\theta,\mathrm{init}}$, $\mathrm{num\_escalation\_levels}$, $\mathrm{num\_rand\_seeds}$, $\texttt{niter}$, $\mathrm{max\_threshold\_stages}$, $\eta$ \Comment{values in \cref{tab_parameters}}
\LComment{in parallel runs: $\mathrm{num\_rand\_seeds} = \mathrm{num\_processes} / (\mathrm{num\_fea\_processes\_per\_case} \times \mathrm{num\_escalation\_levels\_in\_parallel})$}
\State $\mathrm{all\_level\_candidates\_best} \gets [\ ]$
\BeginBox[draw=orange!70!black, fill=orange!8]
\For{$\lambda_{\theta} \in \lambda_{\theta,\mathrm{init}} \times 10^{**}\,\mathrm{range(num\_escalation\_levels)}$}
    \State $\mathrm{level\_candidates} \gets [\ ]$
    \BeginBox[draw=blue!60, fill=blue!6, inner xsep=3.5pt, xshift=14.5pt, label={[rotate=-90, anchor=north, font=\sffamily\bfseries\large, text=blue!40]east:Parallel}]
    \For{$\mathrm{rand\_seed} \in \mathrm{range(num\_rand\_seeds)}$}
        \State $\bar{\ten{\theta}} \gets \bar{\ten{\theta}}_\mathrm{init}$
        \State Solve the bound-constrained problem $\bar{\ten{\theta}}^* \approx \arg\min_{\bar{\ten{\theta}}}C(\bar{\ten{\theta}})$ via Basin-Hopping ($\mathrm{rand\_seed}$, $\texttt{niter}$):
        \Statex \hspace{2em} \BoxedString[draw=green!60!black, fill=green!15, thick]{\begin{tabular}{@{}l@{}}
            \textbf{I.}~$\ell_1$-regularized constitutive model discovery to find $\bar{\ten{\theta}}_\mathrm{I}^*$ \\
            \textbf{II.}~thresholding and unregularized ($\lambda_\theta = 0$) calibration up to $\mathrm{max\_threshold\_stages}$, \\
            \phantom{\textbf{II.}~}each with $\lfloor\texttt{niter}/2\rfloor$ Basin-Hopping cycles, to find $\bar{\ten{\theta}}^*$;
        \end{tabular}}
        \State $\mathrm{candidate} \gets \left\{\begin{array}{@{}l@{\ :\ }l@{\quad}l@{}}
            \text{``Theta\_bar''} & \bar{\ten{\theta}}^* \\
            \text{``cost''} & C(\bar{\ten{\theta}}^*) \\
            \text{``lambda\_Theta''} & \lambda_{\theta} \\
            \text{``num\_active\_indexes''} & {\left\|\bar{\ten{\theta}}^*\right\|}_0 \\
            \text{``norm1\_Theta\_bar''} & \frac{1}{n_\theta - n_\alpha}{\left\|\bar{\ten{\theta}}^*_{\setminus\alpha}\right\|}_1 & \text{\itshape\color{gray}$\triangleright$~for plotting only} \\
            \text{``costUR\_before\_threshold''} & C_{uR}(\bar{\ten{\theta}}_\mathrm{I}^*) & \text{\itshape\color{gray}$\triangleright$~for plotting only} \\
            \text{``norm1\_Theta\_bar\_before\_threshold''} & \frac{1}{n_\theta - n_\alpha}{\left\|(\bar{\ten{\theta}}_\mathrm{I}^*)_{\setminus\alpha}\right\|}_1 & \text{\itshape\color{gray}$\triangleright$~for plotting only}
        \end{array}\right\}$
        \State $\mathrm{level\_candidates}.\mathrm{append}(\mathrm{candidate})$
    \EndFor
    \EndBox
    \State $\mathrm{level\_candidate\_best} \gets \Call{SelectSparsest}{\mathrm{level\_candidates}}$
    \State $\mathrm{all\_level\_candidates\_best}.\mathrm{append}(\mathrm{level\_candidate\_best})$
    \If{$\mathrm{level\_candidate\_best}[\text{``num\_active\_indexes''}] = 0$ \textbf{or} $\mathrm{level\_candidate\_best}[\text{``cost''}] = \infty$}
        \State \textbf{break} \Comment{all parameters pruned, or every run invalid: stop escalating}
    \EndIf
\EndFor
\EndBox
\State $m^* \gets \Call{SelectSparsest}{\mathrm{all\_level\_candidates\_best}}$
\State $\lambda_{\theta}^* \gets m^*[\text{``lambda\_Theta''}]$
\State $\bar{\ten{\theta}}^* \gets m^*[\text{``Theta\_bar''}]$
\Statex
\Function{SelectSparsest}{$\mathcal{M}$} \Comment{used both among the runs of a level and among the levels}
    \State $\ten{c} \gets \bigl[\,m[\text{``cost''}] \mid m \in \mathcal{M}\,\bigr]$
    \State $\ten{n} \gets \bigl[\,m[\text{``num\_active\_indexes''}] \mid m \in \mathcal{M}\,\bigr]$
    \State $\mathcal{F} \gets \{\,i \mid \ten{c}[i] < \infty\,\}$ \Comment{valid candidates}
    \State $\epsilon_{c} \gets (1+\eta)\,\min_{i \in \mathcal{F}} \ten{c}[i]$
    \State $\mathcal{V} \gets \{\,i \in \mathcal{F} \mid \ten{c}[i] \le \epsilon_{c}\,\}$
    \If{$\mathcal{V} = \emptyset$} \Comment{only if no candidate is valid} \State $\mathcal{V} \gets \{\arg\min_i \ten{c}[i]\}$ \EndIf
    \State $\mathcal{S} \gets \{\,i \in \mathcal{V} \mid \ten{n}[i] = \min_{j\,\in\,\mathcal{V}} \ten{n}[j]\,\}$ \Comment{fewest active parameters}
    \State \Return $\mathcal{M}\bigl[\arg\min_{i\,\in\,\mathcal{S}}\,\ten{c}[i]\bigr]$ \Comment{ties: lowest cost}
\EndFunction
\end{algorithmic}
\end{algorithm}

At each escalation level, the two-stage strategy described above is run with $\mathrm{num\_rand\_seeds}$ different random seeds, always from the same initial guess $\bar{\ten{\theta}}_\mathrm{init}$, and the result of every run is stored as a candidate solution, together with the (data-mismatch) cost of the discovered model and its number of active material parameters, whereas its $\ell_1$ norm and the counterparts before thresholding are kept for plotting purposes only.
As the second stage (i.e., thresholding and calibration) is unregularized, the cost of a candidate coincides with its data mismatch, so that models discovered at different $\lambda_{\theta}$ are directly comparable.
Among all the random seeds tested, the best candidate of each level is selected with the criterion detailed below, so that the escalation delivers one discovered model per value of $\lambda_{\theta}$, and is stopped as soon as a level returns a model with no active material parameters left.
In the synthetic study of \cref{section_synthetic_data_study}, this never occurred.
The escalation is likewise stopped when all the runs of a level are invalid, i.e., when even its best candidate has an infinite cost.

The final solution is selected among these level-best candidates with a two-step procedure (see \mbox{\textproc{SelectSparsest}} in \cref{alg_optimisation}).
First, the candidates whose cost exceeds the lowest cost attained over all valid candidates, i.e., those with a finite cost, by at most a small fraction $\eta$ (\cref{tab_parameters}) are regarded as equally accurate.
By construction, the set of these equally accurate candidates always contains the candidate with the lowest cost.
The tolerance $\eta$, measured relative to the lowest cost, follows the spirit of the one-standard-error rule~\citep{breiman1984classification,hastie2009elements}, which favors the simplest model among those whose accuracy can hardly be distinguished from that of the best one.
Second, among these candidates, the sparsest models, i.e., those with the fewest active material parameters, are retained, and, should several of them remain, the one with the lowest cost is chosen.
Applied to the level-best candidates, this delivers the optimal regularization parameter $\lambda_{\theta}^*$ and the discovered material parameters $\bar{\ten{\theta}}^*$.
Selecting the best candidate of each level by its cost alone would systematically discard the sparser models whenever the data are noisy.
A model with additional, spurious features contains the sparser model as a special case and can use these features to fit the noise, so it can always reach a cost at least as low.
Hence, a single such run among the random seeds would suffice to hide the sparser model at that level.
The number of active material parameters is preferred over the $\ell_1$ norm as a measure of sparsity, since the latter also depends on the magnitudes of the parameters rather than only on how many of them are retained.

\paragraph{Parallelization and run times}
The algorithm lends itself to a seamless parallelization on three nested levels.
The runs over the random seeds and those over the escalation levels are mutually independent and can therefore be distributed over as many processes as are available, whereas the forward and adjoint FE analyses of each run can in turn be solved in parallel.
Accordingly, the $\mathrm{num\_processes}$ processes at hand are split over these three levels: $\mathrm{num\_fea\_processes\_per\_case}$ of them are devoted to the FE analyses of a single run, $\mathrm{num\_escalation\_levels\_in\_parallel}$ escalation levels are treated concurrently, and the remaining processes accommodate the random seeds, whence the relation reported in \cref{alg_optimisation}, i.e., $\mathrm{num\_rand\_seeds} = \mathrm{num\_processes} / \left(\mathrm{num\_fea\_processes\_per\_case} \times \mathrm{num\_escalation\_levels\_in\_parallel}\right)$.

\begin{table}[tb]
    \centering
    \caption{Wall-clock and CPU times of the complete discovery for one dataset, with $\mathrm{num\_fea\_processes\_per\_case} = 1$, on nodes of the Euler cluster of ETH Zürich with two $96$-core AMD EPYC~9654 processors.
    The synthetic data of \cref{section_synthetic_data_study} use the library of \cref{eq_Q_I,eq_W_lambda} with $n_\theta = 14$, and the experimental data of \cref{section_experimental_data_study} the library of \cref{eq_Q_I_incompressible,eq_W_lambda} with $n_\theta = 13$.
    Single run: median wall-clock time of one Basin-Hopping run over all $11{,}760$ synthetic runs ($35$ datasets, $21$ escalation levels, $16$ random seeds) and all $1{,}008$ experimental runs (three repetitions, $21$ escalation levels, $16$ random seeds).
    With all escalation levels simultaneously, the runs share fully loaded nodes and take $3$ to $6\,\%$ longer.
    Complete discovery: mean wall-clock time over the $35$ synthetic datasets or the three repetitions with the experimental data, with the range in parentheses.
    The speed-up and the CPU time ($\mathrm{num\_processes}$ times the wall-clock time) are computed from the means shown.}
    \label{tab_timing}
    \renewcommand{\arraystretch}{1.2}
    \begin{tabular}{cl*{2}{>{\centering\arraybackslash}p{4.2cm}}}
        \hline
        & & \multicolumn{2}{c}{$\mathrm{num\_escalation\_levels\_in\_parallel}$} \\
        \cline{3-4}
        $\texttt{niter}$ & & 1 & 21 \\
        \hline
        & $\mathrm{num\_processes}$ & 16 & 336 \\
        \hline
        \multicolumn{4}{c}{Synthetic data ($n_\theta = 14$)} \\
        \hline
        \multirow{4}{*}{30} & Single run (h) & 0.98 & 1.01 \\
        & Complete discovery (h) & 30.80 (21.55 to 39.93) & \textbf{2.58} (1.65 to 3.68) \\
        & Speed-up & 1.00 & 11.94 \\
        & CPU time (core-h) & 493 & 867 \\
        \hline
        \multirow{4}{*}{60} & Single run (h) & 1.99 & 2.06 \\
        & Complete discovery (h) & 60.34 (43.51 to 76.04) & \textbf{5.00} (2.94 to 7.43) \\
        & Speed-up & 1.00 & 12.07 \\
        & CPU time (core-h) & 965 & 1{,}680 \\
        \hline
        \multicolumn{4}{c}{Experimental data ($n_\theta = 13$)} \\
        \hline
        \multirow{4}{*}{30} & Single run (h) & 2.25 & 2.34 \\
        & Complete discovery (h) & 88.64 (87.67 to 90.37) & \textbf{6.87} (6.29 to 7.69) \\
        & Speed-up & 1.00 & 12.90 \\
        & CPU time (core-h) & 1{,}418 & 2{,}308 \\
        \hline
        \multirow{4}{*}{60} & Single run (h) & 4.58 & 4.84 \\
        & Complete discovery (h) & 175.56 (174.12 to 177.48) & \textbf{13.18} (13.07 to 13.27) \\
        & Speed-up & 1.00 & 13.32 \\
        & CPU time (core-h) & 2{,}809 & 4{,}428 \\
        \hline
    \end{tabular}
\end{table}

Choosing the number of random seeds in this way, all the seeds of an escalation level are explored almost within the wall-clock time of a single run, up to the load imbalance stemming from their different durations.
\Cref{tab_timing} reports the wall-clock and CPU times of the complete discovery for one dataset of the synthetic and the experimental data, with the escalation levels treated one by one ($\mathrm{num\_escalation\_levels\_in\_parallel} = 1$) or all simultaneously ($\mathrm{num\_escalation\_levels\_in\_parallel} = 21$) and the same $\mathrm{num\_rand\_seeds}$.
Treating them simultaneously shortens the complete discovery twelve- to thirteenfold for both values of $\texttt{niter}$, with which all times scale linearly.
The speed-up falls short of the ideal factor of $21$ because of the load imbalance.
One by one, the discovery lasts as long as the sum of the slowest runs of the escalation levels, simultaneously only as long as the slowest run of all, $2.4$ to $2.9$ times the median run.
In exchange, $1.58$ to $1.76$ times as much CPU time is consumed, since the processes whose runs end early remain idle.
The discovery from the experimental data takes $2.6$ to $2.9$ times as long as that from a synthetic dataset, because every evaluation of the cost involves two FE simulations, one for each specimen (TTf and UT).

\section{Results and discussion}\label{section_results_discussion}

In this section, we present the main results of our material discovery framework.
We first assess the framework on synthetic data generated from numerical simulations, for which the ground-truth material models are known, and then apply it to experimental data obtained from \mbox{DIC} measurements~\citep{Abbasi2026}.
Further results are reported in~\ref{section_app_experimental_evaluation}.

\begin{figure}[tb]
\centering
    \begin{subfigure}{0.15\textwidth}
        \centering
        \includegraphics[width=\linewidth]{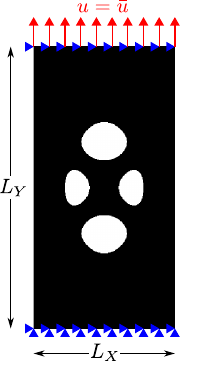} \caption{\vtop{\hbox{$L_X=100~\text{mm}$;}\hbox{$L_Y=200~\text{mm}$.}}}\label{fig_specimen_geometries_a}
    \end{subfigure} \hspace{7mm}
    \begin{subfigure}{0.35\textwidth}
        \centering
        \includegraphics[width=\linewidth]{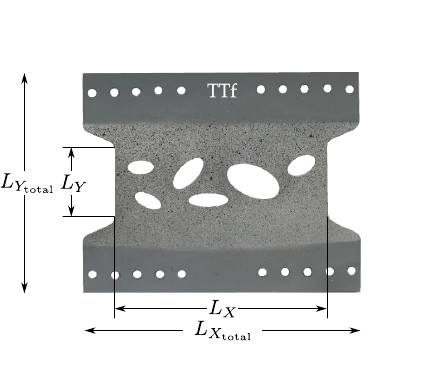} \caption{\vtop{\hbox{$L_X=160~\text{mm}$; $L_{X_\mathrm{total}}=210~\text{mm}$;}\hbox{$L_Y=50~\text{mm}$; $L_{Y_\mathrm{total}}=167.6~\text{mm}$.}}}\label{fig_specimen_geometries_b}
    \end{subfigure}
    \begin{subfigure}{0.265\textwidth}
        \centering
        \includegraphics[width=\linewidth]{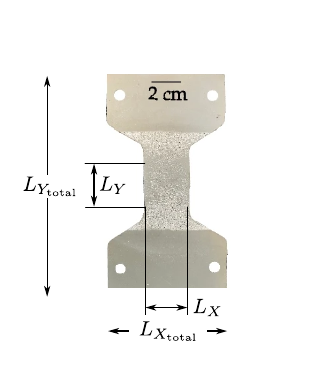} \caption{\vtop{\hbox{$L_X=25~\text{mm}$; $L_{X_\mathrm{total}}=77~\text{mm}$;}\hbox{$L_Y=25~\text{mm}$; $L_{Y_\mathrm{total}}=140~\text{mm}$.}}}\label{fig_specimen_geometries_c}
    \end{subfigure}
    \caption[]{Specimens used for model discovery: (a) optimized specimen for synthetic data generation~\citep{Ghouli2025} with Dirichlet boundary conditions resembling the uniaxial tensile test; (b) TTf specimen and (c) UT specimen both used in the experiments~\citep{Abbasi2026}.}
    \label{fig_specimen_geometries}
\end{figure}

Both studies consider uniaxial tensile loading, with the vertical reaction force measured at the top boundary only, as is common in experimental practice.
The specimens used in the two studies, namely the optimized, TTf and UT specimens, are shown in \cref{fig_specimen_geometries}.
Unless stated otherwise, the parameters take the values listed in \cref{tab_parameters} of \ref{section_app_parameter_values}.
All the FE models are discretized with the element types and element sizes given there, the experimental specimens with the meshes on which the DIC displacements are provided.
For more reliable FE analysis, the UT's original coarse mesh is refined once by edge bisection, with interpolated displacements at the midpoints.

\subsection{Synthetic data study}\label{section_synthetic_data_study}

As the ground-truth material models are known for synthetic data, this study enables a direct assessment of the discovered models, both of the features they retain and of the values of their material parameters.
We describe the generation of the synthetic data, present the models discovered for all the ground-truth models and noise levels, compare them with those obtained with EGM-EUCLID, examine the convergence of the optimization for the most demanding case, and finally evaluate how well the model discovered in this case reproduces the data.

\subsubsection{Data generation}\label{section_synthetic_data}

For the validation of the material model discovery framework, we first generate and use synthetic data.
This is achieved by simulating a uniaxial tensile test on an optimally designed specimen~\citep{Ghouli2025} shown in \cref{fig_specimen_geometries_a}.\footnote{This specimen was optimized for the identification of anisotropic linear elastic material parameters, not for isotropic hyperelasticity.}
Dirichlet boundary conditions are applied to the top edge of the domain in a displacement-controlled fashion, imposing a total uniform displacement $\bar{u}$ over $n_t$ time steps.
The lower edge of the specimen is fixed.

The forward FE analysis with the ground-truth parameters $\ten{\theta}_{\mathrm{gt}}$ yields, at every time step $t$, the noise-free nodal displacements, to which we add noise to obtain the synthetic data $\ten{U}_t^\mathrm{exp} \in \mathbb{R}^{\lvert\mathcal{D}\rvert}$, and the noise-free reaction forces $\ten{R}_t^\mathrm{exp} \in \mathbb{R}^{n_s}$.
We do not add noise to the latter, as the noise affecting the displacements is the more significant one in practice.
For each time step $t$, a raw draw $\tilde{\ten{N}}_t \sim \mathcal{N}(\ten{0}, \sigma_u^2 \ten{I})$ over all $\lvert\mathcal{D}\rvert$ displacement degrees of freedom, with $\sigma_u$ given by the noise levels $\sigma_u/\bar{u}$ in \cref{tab_parameters}, is shifted and scaled to exactly zero sample mean and standard deviation $\sigma_u$.
We write the result as $\sigma_u \ten{z}_t$, where $\ten{z}_t \in \mathbb{R}^{\lvert\mathcal{D}\rvert}$ has zero sample mean and unit sample standard deviation, i.e., $\ten{z}_t^T \ten{z}_t = \lvert\mathcal{D}\rvert$.
The noise vector $\ten{N}_t \in \mathbb{R}^{\lvert\mathcal{D}\rvert}$ added to the noise-free nodal displacements equals $\sigma_u \ten{z}_t$ at the free DOFs $\mathcal{D}_f$ and vanishes at the Dirichlet DOFs $\mathcal{D}_D$, where the displacements are prescribed.
The draws of different time steps are independent, while the same draws are reused for every noise level, so that the noise fields of different levels differ only by their scale $\sigma_u$.

Seven compressible hyperelastic models, under the plane-strain assumption, are used to generate the synthetic data: Neo-Hookean (NH), Gent--Thomas (GT), Isihara (IH), Yeoh (YE), Haines--Wilson (HW), and Ogden with one and two terms (OG1, OG2).
Their strain energy densities $W_{\mathrm{gt}}$, with dimensional parameters in units of stress (specifically MPa), are listed in \cref{tab_ground_truth_energy_densities}.
The reaction force is accordingly a force per unit thickness (N/mm).
These models serve as a benchmark for evaluating the performance of the material model discovery framework.

\begin{table}[tb]
    \centering
    \caption{Ground-truth strain energy densities $W_{\mathrm{gt}}$, in MPa, and number of material parameters ${\left\|\ten{\theta}_{\mathrm{gt}}\right\|}_0$ for the hyperelastic material models used in the synthetic data study.}
    \label{tab_ground_truth_energy_densities}
    \renewcommand{\arraystretch}{1.5}
    \begin{tabular}{clc}
        \hline
        Model & $W_{\mathrm{gt}}$ & ${\left\|\ten{\theta}_{\mathrm{gt}}\right\|}_0$ \\
        \hline
        NH & $2.5\,(\bar{I}_1 - 3) + 1.5\,(J^2 - 1 - 2\ln J)$ & 2 \\
        GT  & $2.5\,(\bar{I}_1 - 3) + 2\,\ln(\bar{I}_2/3) + 1.5\,(J^2 - 1 - 2\ln J)$ & 3 \\
        IH  & \makecell[l]{$2.5\,(\bar{I}_1 - 3) + 0.1\,(\bar{I}_2 - 3) + 0.06\,(\bar{I}_1 - 3)^2+ 1.5\,(J^2 - 1 - 2\ln J)$} & 4 \\
        YE  & \makecell[l]{$2.5\,(\bar{I}_1 - 3) + 0.06\,(\bar{I}_1 - 3)^2 + 0.06\,(\bar{I}_1 - 3)^3+ 1.5\,(J^2 - 1 - 2\ln J)$} & 4 \\
        HW  & \makecell[l]{$2.5\,(\bar{I}_1 - 3) + 0.1\,(\bar{I}_2 - 3) + 0.06\,(\bar{I}_1 - 3)(\bar{I}_2 - 3) + 0.06\,(\bar{I}_1 - 3)^3+ 1.5\,(J^2 - 1 - 2\ln J)$} & 5 \\
        OG1 & \makecell[l]{$1.5\,(\bar{\lambda}_1^{-3.3} + \bar{\lambda}_2^{-3.3} + \bar{\lambda}_3^{-3.3} - 3)+ 1.5\,(J^2 - 1 - 2\ln J)$} & 3 \\
        OG2 & \makecell[l]{$1.5\,(\bar{\lambda}_1^{-3.3} + \bar{\lambda}_2^{-3.3} + \bar{\lambda}_3^{-3.3} - 3) + 1.0 (\bar{\lambda}_1^{2.7} + \bar{\lambda}_2^{2.7} + \bar{\lambda}_3^{2.7} - 3)+ 1.5\,(J^2 - 1 - 2\ln J)$} & 5 \\
        \hline
    \end{tabular}
\end{table}

\subsubsection{Discovered models}\label{section_synthetic_discovered_models}

\cref{tab_synthetic_discovered_models} lists, for each ground-truth model and noise level, the strain energy density discovered by FEMU-EUCLID next to the one discovered by EGM-EUCLID from the same data (\cref{section_synthetic_egm_euclid}).
In all the $35$ cases, i.e., for the seven ground-truth models at the five noise levels, the model selected by FEMU-EUCLID contains exactly the ground-truth features, without any spurious or missing feature.
For noiseless data, the discovered parameters agree with those of \cref{tab_ground_truth_energy_densities} to within a relative error of $2 \times 10^{-10}$.
With noise, the error grows with $\sigma_u$, but it remains within $0.4\%$ for the dominant weights, i.e., those of $(\bar{I}_1 - 3)$, $\ln(\bar{I}_2/3)$ and the volumetric feature, and for the Ogden parameters, while it reaches $4\%$ for the smallest weights at $\sigma_u/\bar{u} = 1\%$, e.g., for the weight $0.1$ of $(\bar{I}_2 - 3)$ in HW.

These models are selected along the escalation of $\lambda_\theta$, over which \cref{fig_synthetic_discovered_models} of \ref{section_app_synthetic_escalation} shows the data mismatch and the $\ell_1$ norm of the feature weights for every case.
Four regimes can be distinguished there.
With noise, weak regularization retains spurious features that fit part of the noise, intermediate values of $\lambda_\theta$ yield the ground-truth features at the noise floor, and strong regularization prunes true features as well, until the model discovery stage breaks down.
The selection criterion of \cref{alg_optimisation} picks the ground-truth model as the sparsest one within the cost tolerance, whereas the lowest cost alone would favor the noise-fitting models of weak regularization.
With increasing noise, the range of $\lambda_\theta$ in which the ground-truth features are found narrows, e.g., for HW from five decades at $\sigma_u/\bar{u} = 0.001\%$ to a single level at $\sigma_u/\bar{u} \geq 0.01\%$.
\ref{section_app_synthetic_escalation} details these trends, the exceptions to them and the effect of the noise level on the data mismatch.

\begin{sidewaystable}
    \centering
    \caption{Strain energy densities, in MPa, discovered from the synthetic data by FEMU-EUCLID and EGM-EUCLID for the ground-truth models NH, GT, IH and YE, whose $W_\mathrm{gt}$ of \cref{tab_ground_truth_energy_densities} heads each block, at the noise levels $\sigma_u/\bar{u}$.
    The features read $\mathrm{K}_1 = \bar{I}_1 - 3$, $\mathrm{K}_2 = \bar{I}_2 - 3$, $\mathrm{L}_1 = \ln(\bar{I}_1/3)$, $\mathrm{L}_2 = \ln(\bar{I}_2/3)$, $\mathrm{vol} = J^2 - 1 - 2\ln J$ and $\mathrm{O}(\alpha) = \bar{\lambda}_1^{\alpha} + \bar{\lambda}_2^{\alpha} + \bar{\lambda}_3^{\alpha} - 3$.
    For the models that EGM-EUCLID discovers with Ogden features, the invariant-based equivalent of \cref{section_app_egm_euclid_equivalent} is given with its relative stress difference $\delta$, where ``exact'' stands for $\delta < 10^{-10}\,\%$.
    The last column of each method states whether it discovers the ground-truth features directly (\textcolor{TickGreen}{$\checkmark$}), through the invariant-based equivalent (\textcolor{TickGreen}{($\checkmark$)}) or not (\textcolor{CrossRed}{$\times$}).}
    \label{tab_synthetic_discovered_models}
    \small
    \renewcommand{\arraystretch}{1.1}
    \begin{tabularx}{\textheight}{c>{\hsize=1.073\hsize\raggedright\arraybackslash}X>{\centering\arraybackslash}p{1em}>{\hsize=1.146\hsize\raggedright\arraybackslash}X>{\hsize=0.781\hsize\raggedright\arraybackslash}X>{\centering\arraybackslash}p{1.5em}}
        \hline
        & & & \multicolumn{3}{l}{EGM-EUCLID} \\
        \cline{4-6}
        $\sigma_u/\bar{u}$ (\%) & FEMU-EUCLID & & Discovered model & \multicolumn{2}{>{\hsize=\dimexpr0.781\hsize+2\tabcolsep+1.5em\relax\raggedright\arraybackslash}X}{Invariant-based equivalent} \\
        \hline
        \rowcolor{Gray!50}\multicolumn{6}{l}{\textit{NH}: $W_\mathrm{gt} = 2.5\,\mathrm{K}_1 + 1.5\,\mathrm{vol}$} \\
        $0$ & $2.5000\,\mathrm{K}_1 + 1.5000\,\mathrm{vol}$ & \textcolor{TickGreen}{$\checkmark$} & $2.5000\,\mathrm{K}_1 + 1.5000\,\mathrm{vol}$ & -- & \textcolor{TickGreen}{$\checkmark$} \\
        $0.001$ & $2.5000\,\mathrm{K}_1 + 1.5000\,\mathrm{vol}$ & \textcolor{TickGreen}{$\checkmark$} & $2.4995\,\mathrm{O}(2) + 1.5001\,\mathrm{vol}$ & $2.4995\,\mathrm{K}_1 + 1.5001\,\mathrm{vol}$ \mbox{($\delta$: exact)} & \textcolor{TickGreen}{($\checkmark$)} \\
        $0.01$ & $2.5000\,\mathrm{K}_1 + 1.5000\,\mathrm{vol}$ & \textcolor{TickGreen}{$\checkmark$} & $1.9561\,\mathrm{L}_1 + 1.4260\,\mathrm{O}(2.3) + 1.4783\,\mathrm{vol}$ & $2.1680\,\mathrm{K}_1 + 0.0159\,\mathrm{K}_1^2 + 1.1644\,\mathrm{L}_1 + 1.4911\,\mathrm{vol}$ \mbox{($\delta$: $0.45\,\%$)} & \textcolor{CrossRed}{$\times$} \\
        $0.1$ & $2.5001\,\mathrm{K}_1 + 1.4998\,\mathrm{vol}$ & \textcolor{TickGreen}{$\checkmark$} & $10.0249\,\mathrm{L}_1 + 1.1725\,\mathrm{vol}$ & -- & \textcolor{CrossRed}{$\times$} \\
        $1$ & $2.5000\,\mathrm{K}_1 + 1.5000\,\mathrm{vol}$ & \textcolor{TickGreen}{$\checkmark$} & $0$ & -- & \textcolor{CrossRed}{$\times$} \\
        \rowcolor{Gray!50}\multicolumn{6}{l}{\textit{GT}: $W_\mathrm{gt} = 2.5\,\mathrm{K}_1 + 2\,\mathrm{L}_2 + 1.5\,\mathrm{vol}$} \\
        $0$ & $2.5000\,\mathrm{K}_1 + 2.0000\,\mathrm{L}_2 + 1.5000\,\mathrm{vol}$ & \textcolor{TickGreen}{$\checkmark$} & $2.5000\,\mathrm{K}_1 + 2.0000\,\mathrm{L}_2 + 1.5000\,\mathrm{vol}$ & -- & \textcolor{TickGreen}{$\checkmark$} \\
        $0.001$ & $2.5000\,\mathrm{K}_1 + 2.0000\,\mathrm{L}_2 + 1.5000\,\mathrm{vol}$ & \textcolor{TickGreen}{$\checkmark$} & $0.1391\,\mathrm{L}_1 + 1.9464\,\mathrm{L}_2 + 2.2080\,\mathrm{O}(2) + 0.2385\,\mathrm{O}(2.1) + 1.4979\,\mathrm{vol}$ & $2.4841\,\mathrm{K}_1 + {6.0 \times 10^{-4}}\,\mathrm{K}_1^2 + 0.1200\,\mathrm{L}_1 + 1.9247\,\mathrm{L}_2 + 1.4980\,\mathrm{vol}$ \mbox{($\delta$: $0.0039\,\%$)} & \textcolor{CrossRed}{$\times$} \\
        $0.01$ & $2.5000\,\mathrm{K}_1 + 2.0001\,\mathrm{L}_2 + 1.5000\,\mathrm{vol}$ & \textcolor{TickGreen}{$\checkmark$} & $4.9191\,\mathrm{L}_1 + 0.9719\,\mathrm{O}(2.5) + 1.4259\,\mathrm{vol}$ & $1.9130\,\mathrm{K}_1 + 0.0244\,\mathrm{K}_1^2 + 3.8154\,\mathrm{L}_1 + 1.4394\,\mathrm{vol}$ \mbox{($\delta$: $0.50\,\%$)} & \textcolor{CrossRed}{$\times$} \\
        $0.1$ & $2.5001\,\mathrm{K}_1 + 2.0006\,\mathrm{L}_2 + 1.4997\,\mathrm{vol}$ & \textcolor{TickGreen}{$\checkmark$} & $11.5972\,\mathrm{L}_1 + 1.1563\,\mathrm{vol}$ & -- & \textcolor{CrossRed}{$\times$} \\
        $1$ & $2.5002\,\mathrm{K}_1 + 2.0010\,\mathrm{L}_2 + 1.4994\,\mathrm{vol}$ & \textcolor{TickGreen}{$\checkmark$} & $0$ & -- & \textcolor{CrossRed}{$\times$} \\
        \rowcolor{Gray!50}\multicolumn{6}{l}{\textit{IH}: $W_\mathrm{gt} = 2.5\,\mathrm{K}_1 + 0.1\,\mathrm{K}_2 + 0.06\,\mathrm{K}_1^2 + 1.5\,\mathrm{vol}$} \\
        $0$ & $2.5000\,\mathrm{K}_1 + 0.1000\,\mathrm{K}_2 + 0.0600\,\mathrm{K}_1^2 + 1.5000\,\mathrm{vol}$ & \textcolor{TickGreen}{$\checkmark$} & $0.2200\,\mathrm{O}(-2) + 2.1400\,\mathrm{O}(2) + 0.0600\,\mathrm{O}(4) + 1.5000\,\mathrm{vol}$ & $2.5000\,\mathrm{K}_1 + 0.1000\,\mathrm{K}_2 + 0.0600\,\mathrm{K}_1^2 + 1.5000\,\mathrm{vol}$ \mbox{($\delta$: exact)} & \textcolor{TickGreen}{($\checkmark$)} \\
        $0.001$ & $2.5000\,\mathrm{K}_1 + 0.1000\,\mathrm{K}_2 + 0.0600\,\mathrm{K}_1^2 + 1.5000\,\mathrm{vol}$ & \textcolor{TickGreen}{$\checkmark$} & $0.0022\,\mathrm{K}_1^3 + 0.2050\,\mathrm{O}(-2.3) + 0.7067\,\mathrm{O}(2.2) + 1.0189\,\mathrm{O}(2.4) + 1.5019\,\mathrm{vol}$ & $2.4599\,\mathrm{K}_1 + 0.1496\,\mathrm{K}_2 + 0.0599\,\mathrm{K}_1^2 + 1.5020\,\mathrm{vol}$ \mbox{($\delta$: $0.17\,\%$)} & \textcolor{TickGreen}{($\checkmark$)} \\
        $0.01$ & $2.4998\,\mathrm{K}_1 + 0.1003\,\mathrm{K}_2 + 0.0600\,\mathrm{K}_1^2 + 1.5000\,\mathrm{vol}$ & \textcolor{TickGreen}{$\checkmark$} & $3.0368\,\mathrm{L}_1 + 0.7607\,\mathrm{O}(2.9) + 1.4549\,\mathrm{vol}$ & $2.6058\,\mathrm{K}_1 + 0.0497\,\mathrm{K}_1^2 + 1.4850\,\mathrm{vol}$ \mbox{($\delta$: $1.3\,\%$)} & \textcolor{CrossRed}{$\times$} \\
        $0.1$ & $2.4997\,\mathrm{K}_1 + 0.1006\,\mathrm{K}_2 + 0.0600\,\mathrm{K}_1^2 + 1.4997\,\mathrm{vol}$ & \textcolor{TickGreen}{$\checkmark$} & $9.9281\,\mathrm{L}_1 + 0.0366\,\mathrm{O}(3.5) + 1.2151\,\mathrm{vol}$ & $0.1672\,\mathrm{K}_1 + 0.0141\,\mathrm{K}_1^2 + 9.7808\,\mathrm{L}_1 + 1.2187\,\mathrm{vol}$ \mbox{($\delta$: $0.14\,\%$)} & \textcolor{CrossRed}{$\times$} \\
        $1$ & $2.4997\,\mathrm{K}_1 + 0.1028\,\mathrm{K}_2 + 0.0602\,\mathrm{K}_1^2 + 1.4969\,\mathrm{vol}$ & \textcolor{TickGreen}{$\checkmark$} & $0$ & -- & \textcolor{CrossRed}{$\times$} \\
        \rowcolor{Gray!50}\multicolumn{6}{l}{\textit{YE}: $W_\mathrm{gt} = 2.5\,\mathrm{K}_1 + 0.06\,\mathrm{K}_1^2 + 0.06\,\mathrm{K}_1^3 + 1.5\,\mathrm{vol}$} \\
        $0$ & $2.5000\,\mathrm{K}_1 + 0.0600\,\mathrm{K}_1^2 + 0.0600\,\mathrm{K}_1^3 + 1.5000\,\mathrm{vol}$ & \textcolor{TickGreen}{$\checkmark$} & $2.5000\,\mathrm{K}_1 + 0.0600\,\mathrm{K}_1^2 + 0.0600\,\mathrm{K}_1^3 + 1.5000\,\mathrm{vol}$ & -- & \textcolor{TickGreen}{$\checkmark$} \\
        $0.001$ & $2.5000\,\mathrm{K}_1 + 0.0600\,\mathrm{K}_1^2 + 0.0600\,\mathrm{K}_1^3 + 1.5000\,\mathrm{vol}$ & \textcolor{TickGreen}{$\checkmark$} & $0.0784\,\mathrm{K}_1\mathrm{K}_2 + 0.0577\,\mathrm{K}_1^2 + 4.8466\,\mathrm{L}_1 + 0.1155\,\mathrm{O}(-2.3) + 0.2859\,\mathrm{O}(3) + 0.0014\,\mathrm{O}(7.2) + 0.0054\,\mathrm{O}(7.3) + 1.4918\,\mathrm{vol}$ & $2.5061\,\mathrm{K}_1 + 0.0580\,\mathrm{K}_1^2 + 0.0601\,\mathrm{K}_1^3 + 1.5001\,\mathrm{vol}$ \mbox{($\delta$: $0.29\,\%$)} & \textcolor{TickGreen}{($\checkmark$)} \\
        $0.01$ & $2.5001\,\mathrm{K}_1 + 0.0600\,\mathrm{K}_1^2 + 0.0600\,\mathrm{K}_1^3 + 1.5000\,\mathrm{vol}$ & \textcolor{TickGreen}{$\checkmark$} & $0.8818\,\mathrm{O}(2.4) + 0.7705\,\mathrm{O}(2.5) + {3.6 \times 10^{-4}}\,\mathrm{O}(10) + 1.4533\,\mathrm{vol}$ & $2.6265\,\mathrm{K}_1 + 0.0633\,\mathrm{K}_1^3 + 1.4783\,\mathrm{vol}$ \mbox{($\delta$: $1.6\,\%$)} & \textcolor{CrossRed}{$\times$} \\
        $0.1$ & $2.5003\,\mathrm{K}_1 + 0.0599\,\mathrm{K}_1^2 + 0.0600\,\mathrm{K}_1^3 + 1.4996\,\mathrm{vol}$ & \textcolor{TickGreen}{$\checkmark$} & $1.1659\,\mathrm{O}(2.8) + 1.4254\,\mathrm{vol}$ & $2.3960\,\mathrm{K}_1 + 0.1545\,\mathrm{K}_1^2 + 1.4550\,\mathrm{vol}$ \mbox{($\delta$: $1.3\,\%$)} & \textcolor{CrossRed}{$\times$} \\
        $1$ & $2.5011\,\mathrm{K}_1 + 0.0599\,\mathrm{K}_1^2 + 0.0601\,\mathrm{K}_1^3 + 1.4984\,\mathrm{vol}$ & \textcolor{TickGreen}{$\checkmark$} & $0$ & -- & \textcolor{CrossRed}{$\times$} \\
        \hline
    \end{tabularx}
\end{sidewaystable}

\begin{sidewaystable}
    \ContinuedFloat
    \captionsetup{labelformat=continued}
    \centering
    \caption{Strain energy densities, in MPa, discovered from the synthetic data by FEMU-EUCLID and EGM-EUCLID for the ground-truth models HW, OG1 and OG2, with the columns as described in the first part of the table.
    For OG1 and OG2, whose ground truths contain Ogden features, no invariant-based equivalent is considered.}
    \label{tab_synthetic_discovered_models_continued}
    \small
    \renewcommand{\arraystretch}{1.1}
    \begin{tabularx}{\textheight}{c>{\hsize=1.073\hsize\raggedright\arraybackslash}X>{\centering\arraybackslash}p{1em}>{\hsize=1.146\hsize\raggedright\arraybackslash}X>{\hsize=0.781\hsize\raggedright\arraybackslash}X>{\centering\arraybackslash}p{1.5em}}
        \hline
        & & & \multicolumn{3}{l}{EGM-EUCLID} \\
        \cline{4-6}
        $\sigma_u/\bar{u}$ (\%) & FEMU-EUCLID & & Discovered model & \multicolumn{2}{>{\hsize=\dimexpr0.781\hsize+2\tabcolsep+1.5em\relax\raggedright\arraybackslash}X}{Invariant-based equivalent} \\
        \hline
        \rowcolor{Gray!50}\multicolumn{6}{l}{\textit{HW}: $W_\mathrm{gt} = 2.5\,\mathrm{K}_1 + 0.1\,\mathrm{K}_2 + 0.06\,\mathrm{K}_1\mathrm{K}_2 + 0.06\,\mathrm{K}_1^3 + 1.5\,\mathrm{vol}$} \\
        $0$ & $2.5000\,\mathrm{K}_1 + 0.1000\,\mathrm{K}_2 + 0.0600\,\mathrm{K}_1\mathrm{K}_2 + 0.0600\,\mathrm{K}_1^3 + 1.5000\,\mathrm{vol}$ & \textcolor{TickGreen}{$\checkmark$} & $2.5000\,\mathrm{K}_1 + 0.0600\,\mathrm{K}_1\mathrm{K}_2 + 0.0600\,\mathrm{K}_1^3 + 0.1000\,\mathrm{O}(-2) + 1.5000\,\mathrm{vol}$ & $2.5000\,\mathrm{K}_1 + 0.1000\,\mathrm{K}_2 + 0.0600\,\mathrm{K}_1\mathrm{K}_2 + 0.0600\,\mathrm{K}_1^3 + 1.5000\,\mathrm{vol}$ \mbox{($\delta$: exact)} & \textcolor{TickGreen}{($\checkmark$)} \\
        $0.001$ & $2.5000\,\mathrm{K}_1 + 0.1000\,\mathrm{K}_2 + 0.0600\,\mathrm{K}_1\mathrm{K}_2 + 0.0600\,\mathrm{K}_1^3 + 1.5000\,\mathrm{vol}$ & \textcolor{TickGreen}{$\checkmark$} & $0.1382\,\mathrm{K}_1\mathrm{K}_2 + 4.9065\,\mathrm{L}_1 + 0.0559\,\mathrm{O}(-2.3) + 0.1399\,\mathrm{O}(-2.2) + 0.2808\,\mathrm{O}(3) + 0.0019\,\mathrm{O}(7.2) + 0.0049\,\mathrm{O}(7.3) + 1.4918\,\mathrm{vol}$ & $2.5902\,\mathrm{K}_1 + 0.0520\,\mathrm{K}_1\mathrm{K}_2 + 0.0597\,\mathrm{K}_1^3 + 1.4922\,\mathrm{vol}$ \mbox{($\delta$: $0.075\,\%$)} & \textcolor{CrossRed}{$\times$} \\
        $0.01$ & $2.5003\,\mathrm{K}_1 + 0.0997\,\mathrm{K}_2 + 0.0599\,\mathrm{K}_1\mathrm{K}_2 + 0.0600\,\mathrm{K}_1^3 + 1.4999\,\mathrm{vol}$ & \textcolor{TickGreen}{$\checkmark$} & $6.1126\,\mathrm{L}_1 + 0.0106\,\mathrm{O}(4.9) + 0.0837\,\mathrm{O}(5) + {1.2 \times 10^{-4}}\,\mathrm{O}(10) + 1.4381\,\mathrm{vol}$ & $2.6826\,\mathrm{K}_1 + 0.0608\,\mathrm{K}_1^3 + 1.4780\,\mathrm{vol}$ \mbox{($\delta$: $1.5\,\%$)} & \textcolor{CrossRed}{$\times$} \\
        $0.1$ & $2.5010\,\mathrm{K}_1 + 0.0993\,\mathrm{K}_2 + 0.0598\,\mathrm{K}_1\mathrm{K}_2 + 0.0600\,\mathrm{K}_1^3 + 1.4996\,\mathrm{vol}$ & \textcolor{TickGreen}{$\checkmark$} & $1.4485\,\mathrm{O}(2.6) + 1.4047\,\mathrm{vol}$ & $2.5419\,\mathrm{K}_1 + 0.1140\,\mathrm{K}_1^2 + 1.4275\,\mathrm{vol}$ \mbox{($\delta$: $1.0\,\%$)} & \textcolor{CrossRed}{$\times$} \\
        $1$ & $2.4986\,\mathrm{K}_1 + 0.1039\,\mathrm{K}_2 + 0.0605\,\mathrm{K}_1\mathrm{K}_2 + 0.0602\,\mathrm{K}_1^3 + 1.4971\,\mathrm{vol}$ & \textcolor{TickGreen}{$\checkmark$} & $0$ & -- & \textcolor{CrossRed}{$\times$} \\
        \rowcolor{Gray!50}\multicolumn{6}{l}{\textit{OG1}: $W_\mathrm{gt} = 1.5\,\mathrm{O}(-3.3) + 1.5\,\mathrm{vol}$} \\
        $0$ & $1.5000\,\mathrm{O}(-3.3000) + 1.5000\,\mathrm{vol}$ & \textcolor{TickGreen}{$\checkmark$} & $1.5000\,\mathrm{O}(-3.3) + 1.5000\,\mathrm{vol}$ & -- & \textcolor{TickGreen}{$\checkmark$} \\
        $0.001$ & $1.5000\,\mathrm{O}(-3.3000) + 1.5000\,\mathrm{vol}$ & \textcolor{TickGreen}{$\checkmark$} & $1.4996\,\mathrm{O}(-3.3) + 1.5002\,\mathrm{vol}$ & -- & \textcolor{TickGreen}{$\checkmark$} \\
        $0.01$ & $1.5000\,\mathrm{O}(-3.3000) + 1.5000\,\mathrm{vol}$ & \textcolor{TickGreen}{$\checkmark$} & $0.0172\,\mathrm{K}_1^2 + 9.8830\,\mathrm{L}_2 + 0.2677\,\mathrm{O}(3.6) + 1.2774\,\mathrm{vol}$ & -- & \textcolor{CrossRed}{$\times$} \\
        $0.1$ & $1.5000\,\mathrm{O}(-3.3002) + 1.4996\,\mathrm{vol}$ & \textcolor{TickGreen}{$\checkmark$} & $12.8346\,\mathrm{L}_1 + 0.9277\,\mathrm{vol}$ & -- & \textcolor{CrossRed}{$\times$} \\
        $1$ & $1.4998\,\mathrm{O}(-3.3015) + 1.4977\,\mathrm{vol}$ & \textcolor{TickGreen}{$\checkmark$} & $0$ & -- & \textcolor{CrossRed}{$\times$} \\
        \rowcolor{Gray!50}\multicolumn{6}{l}{\textit{OG2}: $W_\mathrm{gt} = 1.5\,\mathrm{O}(-3.3) + 1.0\,\mathrm{O}(2.7) + 1.5\,\mathrm{vol}$} \\
        $0$ & $1.5000\,\mathrm{O}(-3.3000) + 1.0000\,\mathrm{O}(2.7000) + 1.5000\,\mathrm{vol}$ & \textcolor{TickGreen}{$\checkmark$} & $1.5000\,\mathrm{O}(-3.3) + 1.0000\,\mathrm{O}(2.7) + 1.5000\,\mathrm{vol}$ & -- & \textcolor{TickGreen}{$\checkmark$} \\
        $0.001$ & $1.5002\,\mathrm{O}(-3.2998) + 0.9999\,\mathrm{O}(2.7001) + 1.5000\,\mathrm{vol}$ & \textcolor{TickGreen}{$\checkmark$} & $1.4993\,\mathrm{O}(-3.3) + 1.0003\,\mathrm{O}(2.7) + 1.5002\,\mathrm{vol}$ & -- & \textcolor{TickGreen}{$\checkmark$} \\
        $0.01$ & $1.5018\,\mathrm{O}(-3.2985) + 0.9987\,\mathrm{O}(2.7011) + 1.4999\,\mathrm{vol}$ & \textcolor{TickGreen}{$\checkmark$} & $4.8165\,\mathrm{L}_1 + 7.7163\,\mathrm{L}_2 + 0.2489\,\mathrm{O}(3.6) + 0.2184\,\mathrm{O}(3.7) + 1.3857\,\mathrm{vol}$ & -- & \textcolor{CrossRed}{$\times$} \\
        $0.1$ & $1.5060\,\mathrm{O}(-3.2946) + 0.9964\,\mathrm{O}(2.7035) + 1.4993\,\mathrm{vol}$ & \textcolor{TickGreen}{$\checkmark$} & $15.7001\,\mathrm{L}_1 + 0.1714\,\mathrm{O}(3.6) + 1.2106\,\mathrm{vol}$ & -- & \textcolor{CrossRed}{$\times$} \\
        $1$ & $1.5010\,\mathrm{O}(-3.3017) + 1.0007\,\mathrm{O}(2.7007) + 1.4949\,\mathrm{vol}$ & \textcolor{TickGreen}{$\checkmark$} & $0$ & -- & \textcolor{CrossRed}{$\times$} \\
        \hline
    \end{tabularx}
\end{sidewaystable}

\subsubsection{Comparison with EGM-EUCLID}\label{section_synthetic_egm_euclid}

To quantify the benefit of the FEMU objective under noise, we also apply EGM-EUCLID to the same $35$ datasets.
EGM-EUCLID seeks the parameters for which the stress of the model, evaluated at the strains obtained by differentiating the noisy displacements, best satisfies the weak form of the balance of linear momentum (\cref{section_introduction}).
As this stress is linear in the material parameters, model discovery becomes sparse linear regression.
The library combines the ten invariant-based features of \cref{eq_Q_I} with Ogden features of fixed exponents from a set of candidate values.
We use the implementation of \citet{Abbasi2026code} with a few changes, e.g., to the library and the selection rule.
\cref{section_app_egm_euclid_implementation} details the formulation and these changes, and \cref{tab_parameters_egm} lists the settings we employed.

A model of EGM-EUCLID counts as correct when it contains exactly the ground-truth features, as for FEMU-EUCLID.
For the invariant-based ground truths, a model with Ogden features also counts as discovered when its invariant-based equivalent contains exactly the ground-truth features, since some Ogden features equal invariant-based ones and others approximate them within the range of deformations of the specimen
(\cref{section_app_egm_euclid_equivalent}).

As \cref{tab_synthetic_discovered_models} shows, EGM-EUCLID discovers all seven models without noise and five of them at $\sigma_u/\bar{u} = 0.001\%$, but none from $\sigma_u/\bar{u} = 0.01\%$ on.
FEMU-EUCLID, in contrast, discovers all the $35$ models (\cref{section_synthetic_discovered_models}) even for the highest noise level of $1\%$.
Up to $\sigma_u/\bar{u} = 0.1\%$, most missed models rely on wrong features that carry much of the stress, above all $\ln(\bar{I}_1/3)$ (\cref{section_app_egm_euclid_missed}).
At $\sigma_u/\bar{u} = 1\%$, all the parameters vanish.
This sensitivity to noise stems from the differentiation of the noisy displacements into strains, which amplifies the noise in the equilibrium gap (\cref{section_introduction}), whereas the FEMU objective compares the displacements directly.

\subsubsection{Convergence of the optimization}\label{section_synthetic_convergence}

\begin{figure}[tb]
    \centering
    \includegraphics[trim=0 0 54.2 0, clip, width=0.65\textwidth]{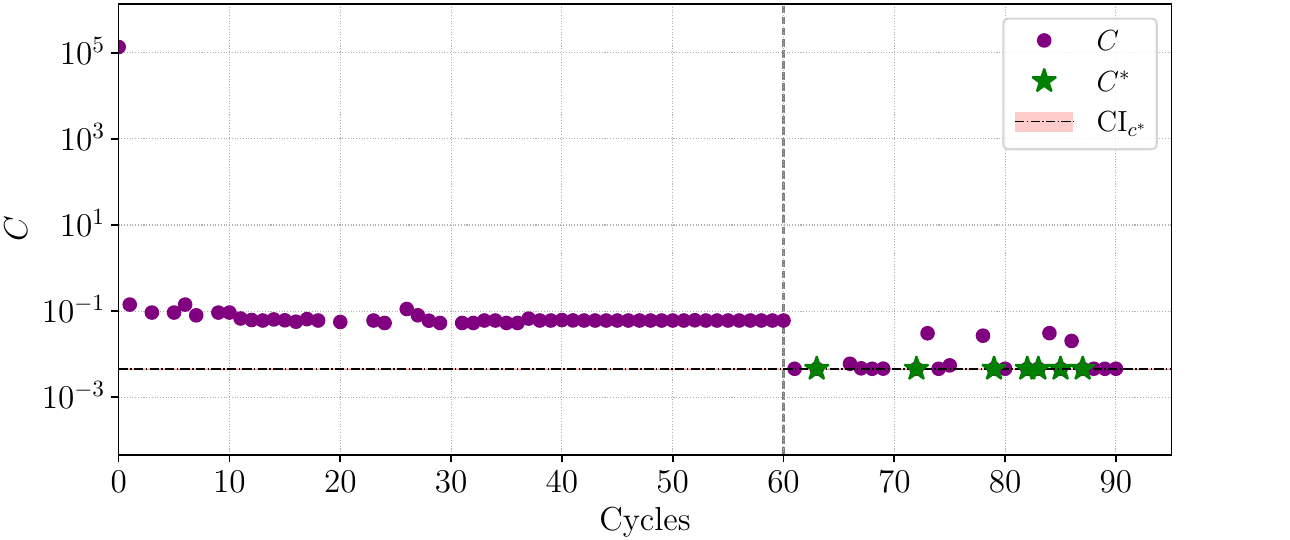}
    \caption[]{Cost evolution versus Basin-Hopping cycles of the selected run for synthetic OG2 data at $\sigma_u/\bar{u} = 1\%$ (seed $1$, $\lambda_\theta = 1$, $\texttt{niter} = 60$).
    The plot shows the cost $C$ of the initial guess at cycle $0$ and of the local minimum of every Basin-Hopping cycle of the discovery stage (cycles $1$ to $60$) and of the thresholding stage (from cycle $61$, dashed line).
    Gaps mark failed forward analyses with infinite cost.
    The green stars mark the cycles of the thresholding stage that reach the best minimum ($C^*$), i.e., the ground-truth model.
    The dash-dotted line and the shaded band (so thin to be hardly visible in this case) mark the expectation and the confidence interval of the minimum cost, $\mathrm{CI}_{c^*}$ in \cref{eq_app_confidence_interval}.}
    \label{fig_synthetic_cost_evolution_og2}
\end{figure}

We examine the optimization in detail for OG2 at $\sigma_u/\bar{u} = 1\%$, the most demanding case, which combines two Ogden terms with exponents of opposite sign with the highest noise level.
\cref{fig_synthetic_cost_evolution_og2} traces the optimization of the model selected in this case, i.e., of seed $1$ at $\lambda_\theta^* = 1$, through the $\texttt{niter} = 60$ Basin-Hopping cycles of the discovery stage and the $\lfloor\texttt{niter}/2\rfloor = 30$ cycles of its single thresholding stage (\cref{section_optimisation_strategy}), the latter separated by the dashed vertical line.
Each marker is the local minimum reached at one cycle, behind which SLSQP has run for at most \texttt{maxiter} iterations.
From the initial guess of \cref{alg_optimisation}, with $C = 1.4 \times 10^{5}$, the first local minimization already lowers $C$ by six orders of magnitude, and the discovery stage then levels off at $C \approx 6 \times 10^{-2}$, a value dominated by the regularization term $C_\theta$ at this $\lambda_\theta$.
Once the thresholding has eliminated the inactive parameters, the unregularized calibration brings $C$ down to $4.5463 \times 10^{-3}$, within the confidence interval $\mathrm{CI}_{c^*} = [4.492, 4.579] \times 10^{-3}$ of the minimum cost $C^*$ (\ref{section_app_minimum_cost_confidence_interval}), and reaches this minimum repeatedly.
The dash-dotted line and the shaded band mark the expectation and the confidence interval of $C^*$.
The gaps mark the $16$ of the $90$ cycles whose forward analysis failed, i.e., which entered the forbidden area of the cost landscape (\cref{section_minimisation_problem_challenges}).

\begin{figure}[!tpb]
    \centering
    \includegraphics[trim=1 2.5 2.5 18.5, clip, width=\textwidth]{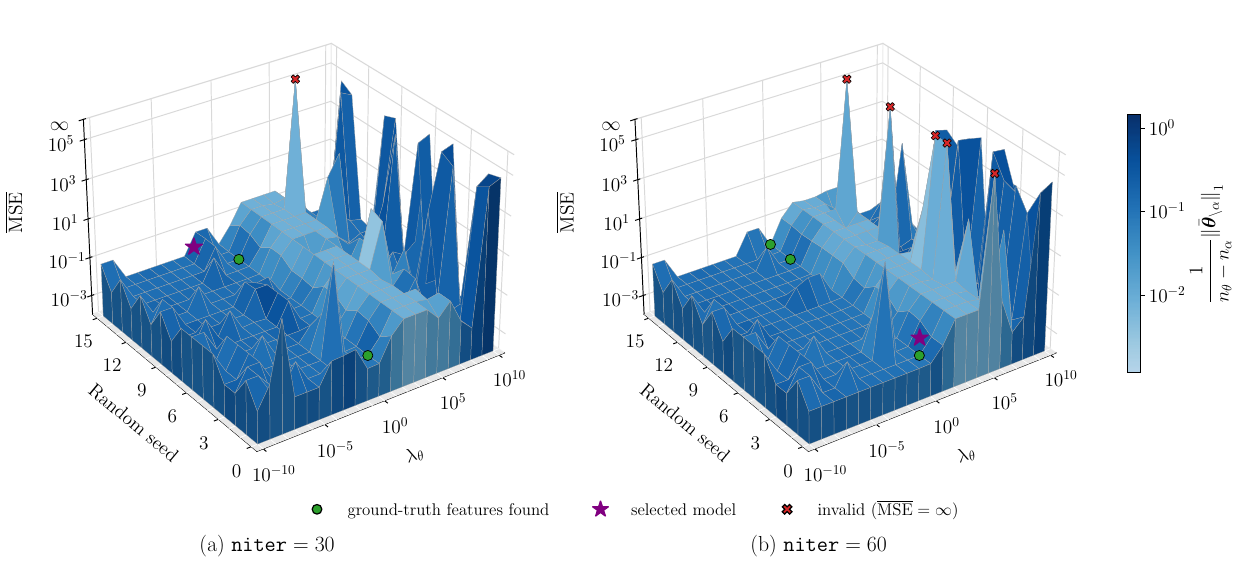}
    \caption[]{Data-mismatch cost $\overline{\mathrm{MSE}}$ after thresholding of every run over the escalation levels $\lambda_\theta$ and the random seeds for synthetic OG2 data at $\sigma_u/\bar{u} = 1\%$, with (a) $\texttt{niter} = 30$ and (b) $\texttt{niter} = 60$ Basin-Hopping cycles, colored on a common scale by the normalized $\ell_1$ norm after thresholding.
    Green circles mark the runs that find the ground-truth features, the star the selected model and the crosses the invalid discoveries.}
    \label{fig_synthetic_landscape_og2}
\end{figure}

All the results shown so far were obtained with $\texttt{niter} = 60$ Basin-Hopping cycles.
With $\texttt{niter} = 30$, the ground-truth features are selected in $34$ of the $35$ cases, OG2 at $\sigma_u/\bar{u} = 1\%$ being the only exception.
The intermediate values $\texttt{niter} = 40$ and $50$ still miss OG2 at this noise level, so that we adopt $\texttt{niter} = 60$ throughout.
The smallest sufficient value depends on the dataset and on the random seeds (\ref{section_app_library_scaling}).
\cref{fig_synthetic_landscape_og2} shows what happens for OG2 at $\sigma_u/\bar{u} = 1\%$, by comparing the cost after thresholding of every run, i.e., of each random seed at each escalation level, for $\texttt{niter} = 30$ and $60$.
With $\texttt{niter} = 30$ (\cref{fig_synthetic_landscape_og2}a), two seeds find the ground-truth features at $\lambda_\theta = 1$, but the selected model is a surrogate made of invariant-based features only, $W = 0.7288\,(\bar{I}_1 - 3) + 5.1742\,(\bar{I}_2 - 3) + 0.1752\,(\bar{I}_1 - 3)(\bar{I}_2 - 3) + 0.6130\,(\bar{I}_2 - 3)^2 + 1.5047\,(J^2 - 1 - 2\ln J)$, which $25$ runs reach at $10^{-4} \leq \lambda_\theta \leq 10^{-1}$.
Like the ground-truth model, this discovered model has five active parameters, the coefficient and the exponent of each Ogden term counting separately, and its cost $C = 4.5468 \times 10^{-3}$ is slightly lower than the one ($C = 4.5497 \times 10^{-3}$) of the best correct-discovery run.
Both costs lie within the confidence interval of the minimum cost and within the tolerance $\eta$ from each other, so that the tie in the number of active parameters is broken by the cost, in favor of the surrogate.
With $\texttt{niter} = 60$ (\cref{fig_synthetic_landscape_og2}b), the same run, i.e., seed $1$ at $\lambda_\theta = 1$, converges further, to $C = 4.5463 \times 10^{-3}$, below the unchanged cost of the surrogate, and the true model is selected, a third seed finding it as well, although $40$ runs now reach the surrogate.
More cycles also smoothen the landscape.
At $\lambda_\theta \leq 10^2$, the number of runs whose cost exceeds the best one of their level by more than a factor of $10$ drops from $41$ to $29$ out of $208$, whereas the invalid runs, all at $\lambda_\theta = 10^5$, rise from $1$ to $5$.
Four of these five runs are valid with $\texttt{niter} = 30$, and the additional cycles lower their regularized first-stage cost further.
The improved first-stage solutions keep only Ogden terms with tiny coefficients and exponents close to their upper bound, for which the forward analysis of the thresholded model fails.
At this noise level, the data thus hardly discriminate between the true model and its surrogate, which both fit them to within the noise, and the selection hinges on a well-converged calibration, as provided here by $\texttt{niter} = 60$.
How $\texttt{niter}$ and $\mathrm{num\_rand\_seeds}$ depend on the number of material parameters is studied in \ref{section_app_library_scaling}.

\subsubsection{Evaluation of the discovered models}\label{section_synthetic_evaluation}

\begin{figure}[tb]
    \centering
    \includegraphics[trim=6.6 27.5 10.2 24.9, clip, width=\textwidth]{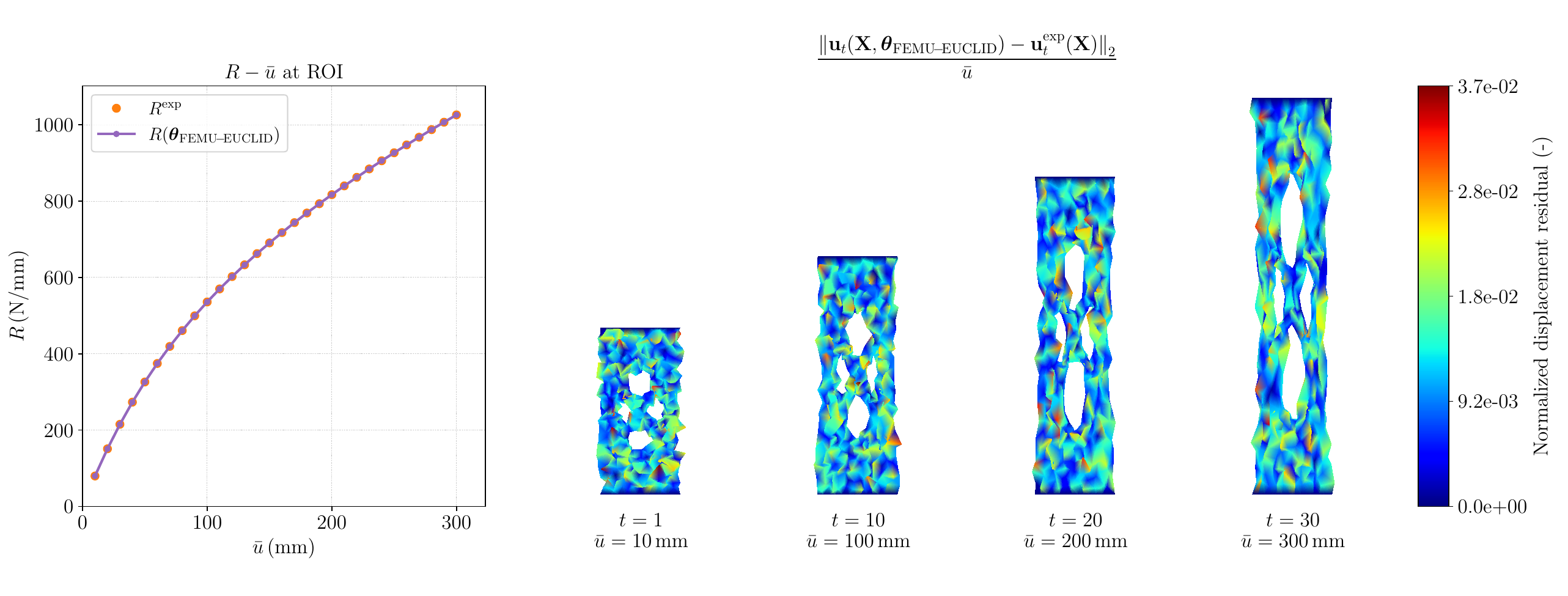}
    \caption[]{Evaluation of the model discovered for synthetic OG2 data at $\sigma_u/\bar{u} = 1\%$ (seed $1$, $\lambda_\theta = 1$, $\texttt{niter} = 60$).
    Left: reaction force $R$ against the applied displacement $\bar{u}$, as in the synthetic data ($R^\mathrm{exp}$) and as predicted with the discovered parameters $\ten{\theta}_\text{FEMU--EUCLID}$.
    Right: normalized displacement residual ${\left\|\ten{u}_t(\ten{X},\ten{\theta}) - \ten{u}_t^\mathrm{exp}(\ten{X})\right\|}_2/\bar{u}$ of the discovered model on the deformed configuration at $t = 1$, $10$, $20$ and $30$.}
    \label{fig_synthetic_evaluation_og2}
\end{figure}

\cref{fig_synthetic_evaluation_og2} shows how well the discovered OG2 model of \cref{section_synthetic_convergence} reproduces the two data channels.
The discovered strain energy density, $W = 1.4949\,(J^2 - 1 - 2\ln J) + 1.5010\,(\bar{\lambda}_1^{-3.3017} + \bar{\lambda}_2^{-3.3017} + \bar{\lambda}_3^{-3.3017} - 3) + 1.0007\,(\bar{\lambda}_1^{2.7007} + \bar{\lambda}_2^{2.7007} + \bar{\lambda}_3^{2.7007} - 3)$, deviates from the ground truth by at most $0.34\%$, in the volumetric weight.
Its reaction force coincides with the synthetic one over the whole loading history.
The displacement residual
of the discovered model is spatially unstructured and remains at the noise level at every time step, the root mean square of the noise per node being $\sqrt{2}\,\sigma_u/\bar{u} \approx 1.4 \times 10^{-2}$.
It follows from the two displacement components of each free node, each perturbed with the standard deviation $\sigma_u$ (\cref{section_synthetic_data}), whose combined root mean square is $\sqrt{\sigma_u^2 + \sigma_u^2} = \sqrt{2}\,\sigma_u$, normalized by $\bar{u}$ like the plotted residual.
Since the displacement residual of a model that reproduces the noise-free data is the added noise itself (see~\ref{section_app_minimum_cost_confidence_interval}), the discovered model leaves no visible systematic misfit in either data channel.

\subsection{Experimental data study}\label{section_experimental_data_study}

Unlike in the synthetic data study, no ground-truth material model is available for the experimental data, so that the discovered model is assessed by how well it reproduces the measurements from the same material but in a different loading scenario.
We describe the experimental setup and data, present the model discovered from the joint data of two specimens and the convergence of its optimization, and compare its predictions with the measured displacements and reaction forces, and with those of the model that \citet{Abbasi2026} discovered from the same experiments, for the two chosen specimens and for six further specimens of the same material.

\subsubsection{Experimental setup and data}\label{section_experimental_data}

To verify the applicability of the material model discovery framework to real-world scenarios, we use experimental data obtained from uniaxial tensile tests on two different specimens: a complex-shaped TTf specimen and a simple UT specimen, as shown in \cref{fig_specimen_geometries_b} and \cref{fig_specimen_geometries_c}, respectively.
The experimental setup and data acquisition process are described in detail in~\cite{Abbasi2026}.
The joint use of the experimental data from TTf and UT specimens provides a comprehensive dataset for model discovery.
The TTf specimen exhibits a complex deformation state due to its geometry, while the UT specimen encompasses a broader stretch range, which is beneficial for capturing the material behavior under different loading conditions and extents~\citep{Abbasi2026}.
The displacements are measured by DIC on the meshes adopted for the FE analyses (\cref{section_optimisation_problem}) and gathered in $\ten{U}_t^\mathrm{exp}$, while the reaction forces $\ten{R}_t^\mathrm{exp}$ are measured by the load cell of the testing machine.
The material used in the experiments was a natural rubber (NR-40, Brevita SIA, Latvia) and the specimens were cut out from 2.5 mm thick rubber sheets.

In line with~\cite{Abbasi2026}, the material is assumed to be incompressible, hence the library $\ten{Q}_{I}$ of \cref{eq_Q_I_incompressible} is used, and the plane-stress problem is solved as described in \cref{section_incompressible_materials}.
Only the region of interest (ROI) from both specimens with dimensions $(L_X,L_Y)$ is modeled in the counterpart FE analyses.
The measured displacements at the top and bottom edges of the ROI are prescribed as Dirichlet boundary conditions in the FE simulations, while the left and right edges are free.
The total average applied extension is obtained as $\bar{u} = \bar{u}_Y^\mathrm{top} - \bar{u}_Y^\mathrm{bot}$, i.e., the difference between the average vertical displacements of the nodes on the upper and the lower edges of the ROI at the final time step $t = n_t$.
Note that the FE analyses use the pointwise applied displacements, whereas $\bar{u}$ is only used for normalizing the displacement residuals in \cref{eq_cost_ingredients_a,eq_evaluation_metrics_a} and for plotting representative force-displacement curves.
Averaging over the edge nodes makes it independent of the choice of a node and less sensitive to the DIC noise.
For each specimen, the $n_t$ time steps are selected at uniform intervals from the $600$ available pairs of DIC images and reaction force measurements.

\subsubsection{Discovered model}\label{section_experimental_discovered_model}

\begin{figure}[tb]
    \centering
    \includegraphics[trim=13.5 18 17 5.5, clip, width=0.6\textwidth]{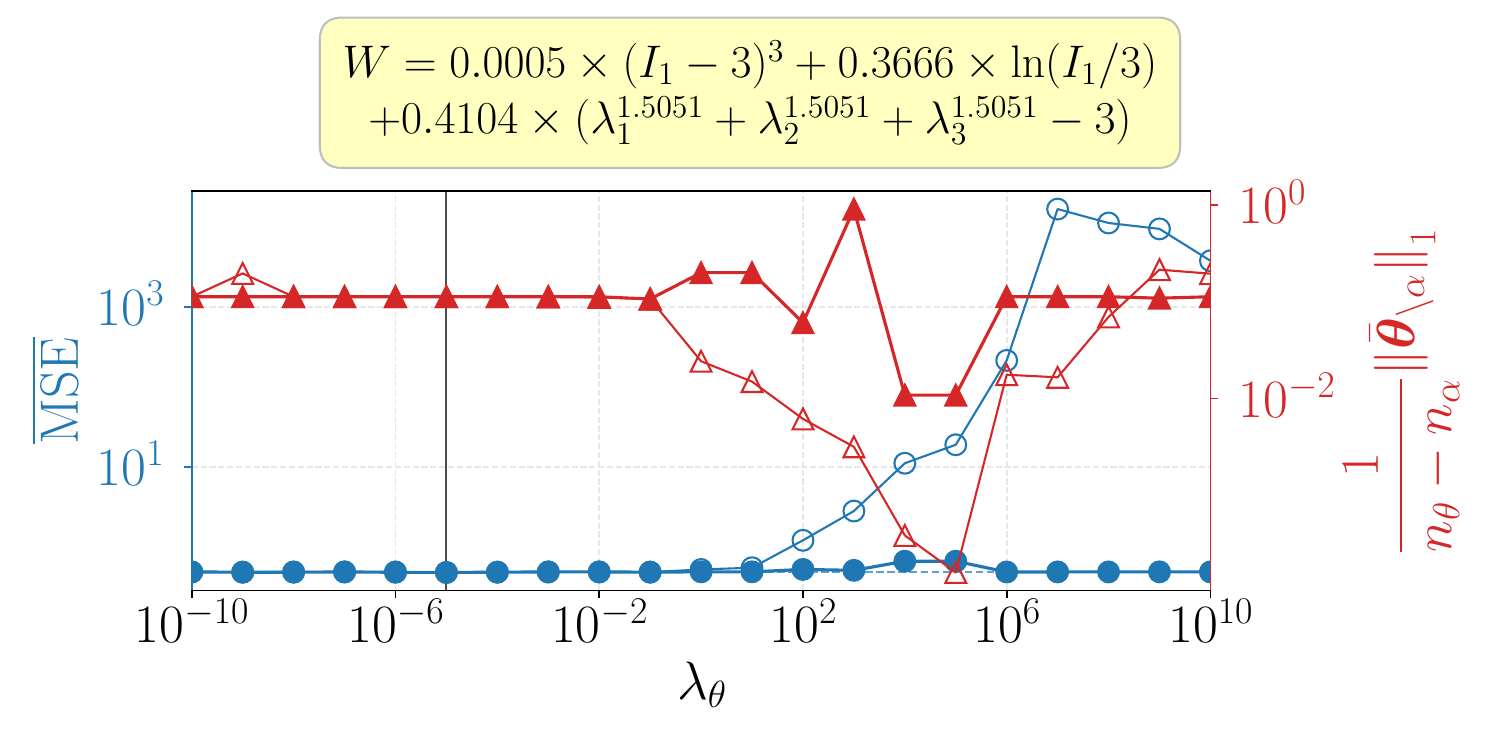}
    \caption[]{Material model discovered from the joint experimental TTf and UT data.
    Over the escalation levels of the regularization parameter $\lambda_\theta$, the panel shows the data mismatch $\overline{\mathrm{MSE}} = C_{uR}$ in \cref{eq_cost_function_a} (blue, left axis) and the normalized $\ell_1$ norm of the feature weights $\frac{1}{n_\theta - n_\alpha}{\left\|\bar{\ten{\theta}}_{\setminus\alpha}\right\|}_1$ (red, right axis), before (open markers) and after (filled markers) thresholding.
    The dashed line marks the cost tolerance $\epsilon_{c}$ and the vertical line the selected regularization parameter $\lambda_\theta^*$ of \cref{alg_optimisation}, while the box above the panel reports the strain energy density discovered at $\lambda_\theta^*$.}
    \label{fig_experimental_discovered_model}
\end{figure}

\cref{fig_experimental_discovered_model} shows the results of the discovery from the joint TTf and UT data over the escalation levels of $\lambda_\theta$, with the settings of \cref{tab_parameters}, as for the synthetic data.
At the selected regularization parameter $\lambda_\theta^* = 10^{-5}$, FEMU-EUCLID discovers the strain energy density, in MPa,
\begin{equation}\label{eq_W_experimental_femu_euclid}
    W_\text{FEMU--EUCLID} = 0.0005\,(I_1 - 3)^3 + 0.3666\,\ln(I_1/3) + 0.4104\,(\lambda_1^{1.5051} + \lambda_2^{1.5051} + \lambda_3^{1.5051} - 3) \, ,
\end{equation}
\noindent
with four active parameters, the coefficient and the exponent of the Ogden term counting separately, and a cost of $C = 0.4758$.

Along the escalation of $\lambda_\theta$, the regimes of the synthetic study (\ref{section_app_synthetic_escalation}) recur.
As for noiseless synthetic data, regimes (i) and (ii) merge, although the experimental data are not noise-free.
Even at the smallest $\lambda_\theta$, the first stage retains hardly any feature that the thresholding removes, as the $\overline{\mathrm{MSE}}$ and the $\ell_1$ norm before and after thresholding nearly coincide up to $\lambda_\theta = 10^{-1}$, except for the $\ell_1$ norm at $\lambda_\theta = 10^{-9}$, raised by an Ogden term with zero exponent, which contributes no energy.
At all these levels, the features of \cref{eq_W_experimental_femu_euclid} are found, with the same parameters to within $1\%$ up to $\lambda_\theta = 10^{-2}$ and with the Ogden exponent rising to $1.66$ at $\lambda_\theta = 10^{-1}$.
(iii)~For $\lambda_\theta = 1$ and $10$, the $\ell_1$ term prunes $\ln(I_1/3)$, which an Ogden term with the smaller exponent $\alpha \approx 1.03$ compensates at a $2\%$ higher cost.
Up to $\lambda_\theta = 10^4$ and $10^5$, further features are exchanged or pruned, until a single Ogden term with $\alpha \approx -4.8$ remains, whose cost forms the bump of the $\overline{\mathrm{MSE}}$ after thresholding, as in the synthetic study.
(iv)~For $\lambda_\theta \geq 10^6$, the first stage breaks down, with an $\overline{\mathrm{MSE}}$ before thresholding between $2 \times 10^2$ and $2 \times 10^4$, and the second stage recovers the features of \cref{eq_W_experimental_femu_euclid} at four of these five levels.
Overall, these features are found at $14$ levels across the whole range of $\lambda_\theta$.

Two differences from the synthetic study stand out.
First, the $\overline{\mathrm{MSE}}$ after thresholding levels off at about $0.48$, two orders of magnitude above the noise floor of the synthetic data at $\sigma_u/\bar{u} = 1\%$.
The misfit is thus dominated by systematic deviations rather than by random noise, i.e., by the model error of the library under the assumptions of incompressibility and plane stress, by possible spatial inhomogeneities or loading rate dependency in the material, and by measurement errors.
Second, the data discriminate only weakly between candidate models.
The bump of regime (iii) lies only $38\%$ above the floor, whereas it exceeds the noise floor by more than an order of magnitude in the synthetic study.
Moreover, several models with three or four parameters reach costs within $2\%$ of the selected one.
Besides the three-parameter model of regime (iii), they include the invariant-based model $0.1129\,(I_1 - 3) + 5.01 \times 10^{-4}\,(I_1 - 3)^3 + 0.0131\,(I_2 - 3)^2 + 0.7095\,\ln(I_1/3)$, with $C = 0.4841$, which $18$ of the $336$ runs reach.
All these models contain $(I_1 - 3)^3$ with nearly the same weight, between $4.9$ and $5.6 \times 10^{-4}$, so that the stiffening at large stretches is identified robustly.
The response at small and moderate stretches, instead, is captured interchangeably by $\ln(I_1/3)$, $(I_1 - 3)$ and Ogden terms with small exponents, much as $\ln(\bar{I}_2/3)$ and $(\bar{I}_2 - 3)$ compete for GT in the synthetic data study.
Only the run at $\lambda_\theta = 10^{-5}$ lies within the cost tolerance $\epsilon_{c}$ set by $\eta$, so that the selection reduces to the lowest cost.
As the same features are found at all the levels $\lambda_\theta \leq 10^{-1}$, with level-best costs between $0.4758$ and $0.4832$, $\lambda_\theta^* = 10^{-5}$ is merely the level whose run reached the lowest one.
The selection is insensitive to the tolerance $\eta$ up to $1.8 \times 10^{-2}$, the relative excess cost of the cheapest model with fewer parameters.
Up to $\eta = 6.8 \times 10^{-2}$, the three-parameter model $0.1518\,(I_1 - 3) + 5.04 \times 10^{-4}\,(I_1 - 3)^3 + 0.5991\,\ln(I_1/3)$ with $C = 0.4843$, found in regime (iv) and marginally cheaper than that of regime (iii), would be selected instead.
When the data discriminate weakly between candidate models, the tolerance decides how much accuracy is traded for parsimony.

For comparison, the strain energy density that \citet{Abbasi2026} discovered from the same TTf and UT experiments with EGM-EUCLID~\citep{Flaschel2021a} reads, in MPa,
\begin{equation}\label{eq_W_experimental_egm_euclid}
    W_\text{EGM--EUCLID} = 1.9458\,(\lambda_1^{0.8} + \lambda_2^{0.8} + \lambda_3^{0.8} - 3) + 0.0003\,(\lambda_1^{6.4} + \lambda_2^{6.4} + \lambda_3^{6.4} - 3) \, ,
\end{equation}
\noindent
whose Ogden exponents stem from a predefined set of candidate values (\cref{section_minimisation_problem_challenges}).
Both models combine features that carry the stiffness at small and moderate stretches, i.e., $\ln(I_1/3)$ and the Ogden term with $\alpha = 1.5051$ in \cref{eq_W_experimental_femu_euclid} and the Ogden term with $\alpha = 0.8$ in \cref{eq_W_experimental_egm_euclid}, with a feature of small weight that stiffens the response at large stretches, i.e., $(I_1 - 3)^3$ and the Ogden term with $\alpha = 6.4$, respectively.

\subsubsection{Convergence of the optimization}\label{section_experimental_convergence}

\begin{figure}[tb]
    \centering
    \includegraphics[trim=0 0 45.7 0, clip, width=0.65\textwidth]{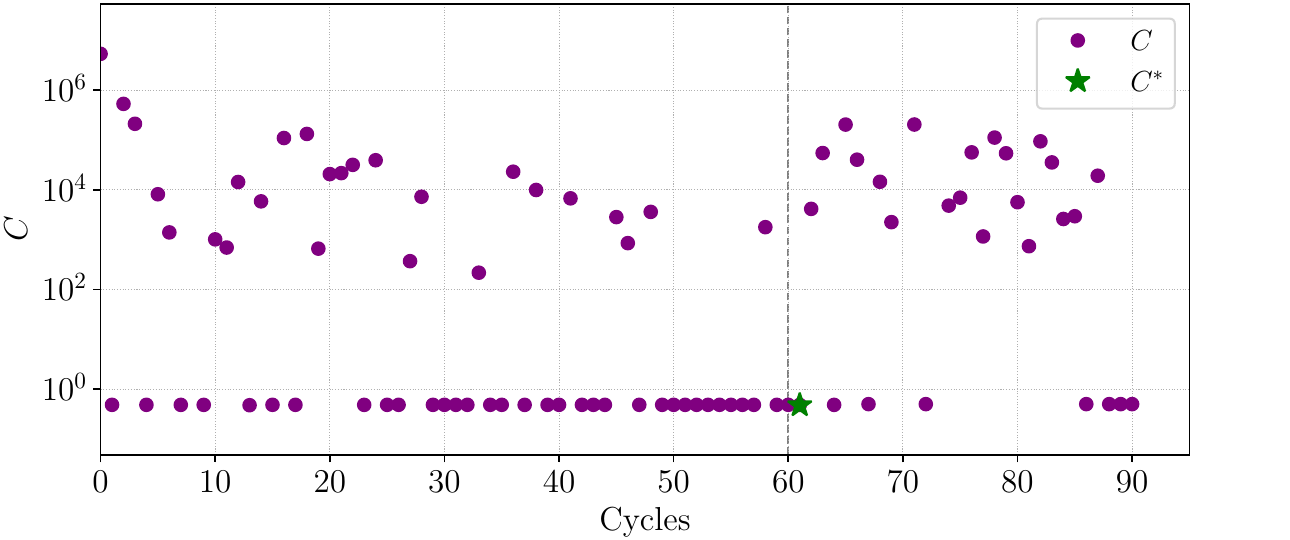}
    \caption[]{Cost evolution versus Basin-Hopping cycles of the selected run for the joint experimental TTf and UT data (seed $6$, $\lambda_\theta = 10^{-5}$, $\texttt{niter} = 60$).
    The plot shows the cost $C$ of the initial guess at cycle $0$ and of the local minimum of every Basin-Hopping cycle of the discovery stage (cycles $1$ to $60$) and of the thresholding stage (from cycle $61$, dashed line).
    Gaps mark failed forward analyses with infinite cost.
    The green star ($C^*$) marks the best minimum of the last stage, here its starting point, i.e., the best minimum of the discovery stage after thresholding.}
    \label{fig_experimental_cost_evolution}
\end{figure}

\cref{fig_experimental_cost_evolution} traces the optimization of the selected run, i.e., seed $6$ at $\lambda_\theta^* = 10^{-5}$.
From the initial guess, with $C = 5.3 \times 10^{6}$, almost entirely due to the reaction forces, the first local minimization lowers $C$ by seven orders of magnitude, to $0.48$, as for the OG2 case of \cref{section_synthetic_convergence}.
Unlike for OG2, however, $45$ of the $90$ cycles end in local minima far above this level, between $2 \times 10^2$ and $5 \times 10^5$.
In $41$ of them, the weight of $(I_1 - 3)^3$ or $(I_2 - 3)^3$ remains between $7 \times 10^{-3}$ and $0.22~\text{MPa}$, i.e., more than ten times that of $(I_1 - 3)^3$ in \cref{eq_W_experimental_femu_euclid}, and the other four retain an Ogden exponent close to $-8$.
This is because the default step-taking routine of the SciPy implementation of Basin-Hopping, which we use, perturbs all the normalized parameters with one common step size, adapted to the acceptance rate accumulated since the start of the run (\cref{section_global_local_search}), which cannot suit parameters of very different magnitudes at once.
The normalization by $\theta_\mathrm{lin,iso} = 0.63~\text{MPa}$ brings the weights of the features that carry the stiffness at small strains to order one, but not that of the strongly stiffening $(I_1 - 3)^3$, which lies three orders of magnitude below $\theta_\mathrm{lin,iso}$ in \cref{eq_W_experimental_femu_euclid}.
Perturbations of the common size thus make the model far too stiff, and the subsequent local minimizations do not recover from it.
Of the $34$ discovery-stage cycles that end near the floor, $28$ reach the invariant-based model of \cref{section_experimental_discovered_model} ($C = 0.4841$) and five the features of \cref{eq_W_experimental_femu_euclid} with slightly different weights ($C = 0.4833$).
Only cycle $13$ reaches the lowest minimum, $C = 0.4758$.
The thresholding stage starts from this minimum, and none of its cycles improves on it, so that the star marks its starting point, at cycle $61$, which is basically the thresholded solution of cycle $13$.
No confidence interval of the minimum cost is drawn, as that of~\ref{section_app_minimum_cost_confidence_interval} rests on the noise model of the synthetic data.
Only $3$ of the $90$ cycles fail, against $16$ for OG2.

\begin{figure}[tb]
    \centering
    \includegraphics[trim=1 2.5 2.5 18.5, clip, width=\textwidth]{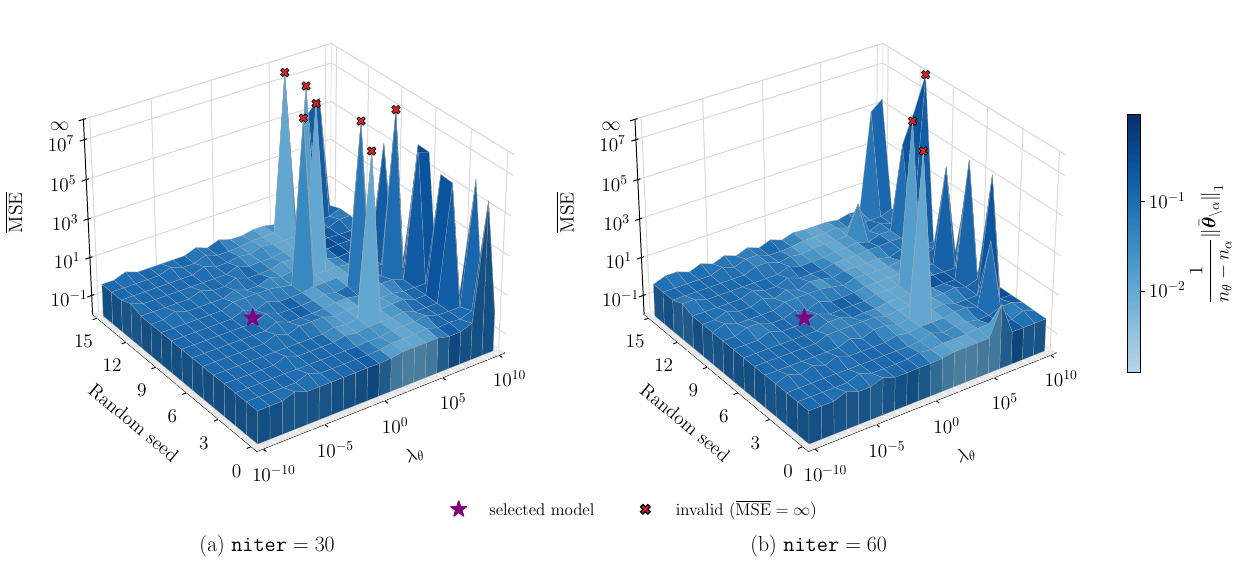}
    \caption[]{Data-mismatch cost $\overline{\mathrm{MSE}}$ after thresholding of every run over the escalation levels $\lambda_\theta$ and the random seeds for the joint experimental TTf and UT data, with (a) $\texttt{niter} = 30$ and (b) $\texttt{niter} = 60$ Basin-Hopping cycles, colored on a common scale by the normalized $\ell_1$ norm after thresholding.
    The star marks the selected model and the crosses the invalid discoveries.}
    \label{fig_experimental_landscape}
\end{figure}

\cref{fig_experimental_landscape} compares the cost after thresholding of every run for $\texttt{niter} = 30$ and $60$, as \cref{fig_synthetic_landscape_og2} does for OG2.
Since every run draws its random perturbations from its own seed, the first $30$ cycles of the discovery stage coincide in the two settings for all the $336$ runs.
The selected run reaches its lowest minimum at cycle $13$, so that both settings select the same model at the same level and seed, with the same cost.
Unlike for OG2, the landscape is already smooth with $\texttt{niter} = 30$.
At $\lambda_\theta \leq 10^2$, no run exceeds the best cost of its level by more than a factor of $1.8$ in either setting, whereas $41$ and $29$ runs exceed it by more than a factor of $10$ for OG2.
The additional cycles lower the final cost of $72$ runs but raise it for $68$ others, $64$ of which reach a lower regularized cost in the first stage, which does not guarantee a lower cost after thresholding.
Of the seven invalid runs with $\texttt{niter} = 30$, five become valid, while one other run turns invalid with $\texttt{niter} = 60$.
The spikes at the largest $\lambda_\theta$, exceeding the best cost of their level by factors of up to $5 \times 10^6$, stem from runs of regime (iv) whose second stage does not recover from the breakdown of the first.
Thus, unlike for the OG2 case at $\sigma_u/\bar{u} = 1\%$, the experimental discovery does not hinge on the number of cycles, and $\texttt{niter} = 30$ would have sufficed.

\subsubsection{Evaluation of the discovered model}\label{section_experimental_evaluation}

\begin{figure}[tb]
    \centering
    \begin{subfigure}{\textwidth}
        \centering
        \includegraphics[trim=12.5 27.5 10.5 25, clip, width=\textwidth]{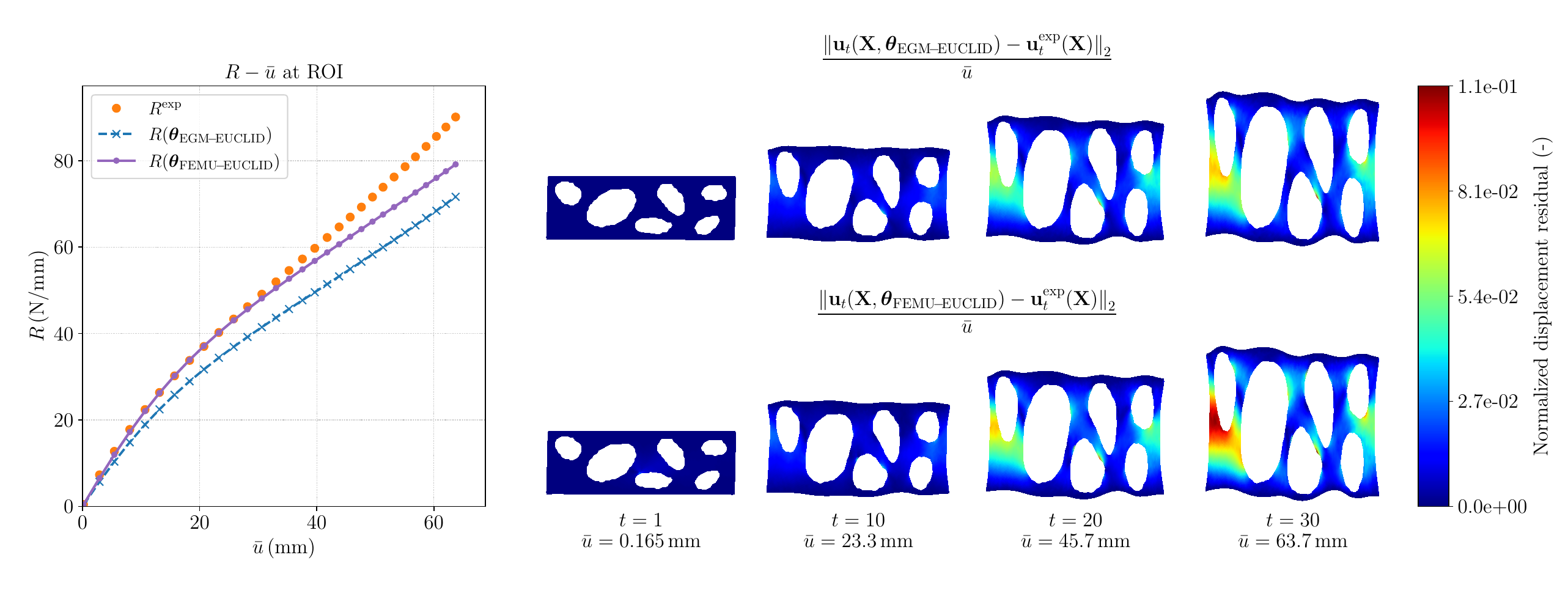}
        \caption{TTf}\label{fig_experimental_evaluation_a}
    \end{subfigure}
    \begin{subfigure}{\textwidth}
        \centering
        \includegraphics[trim=12.5 27.5 10.5 25, clip, width=\textwidth]{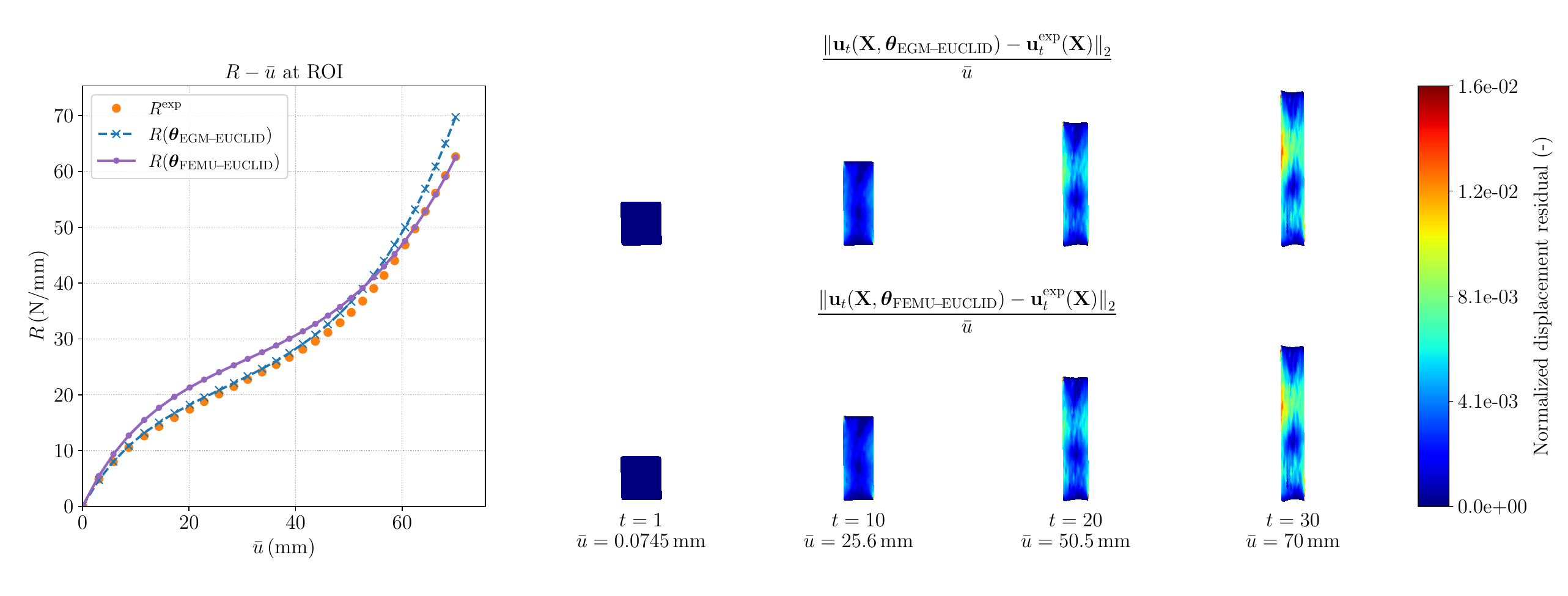}
        \caption{UT}\label{fig_experimental_evaluation_b}
    \end{subfigure}
    \caption[]{Evaluation of the model discovered from the joint experimental TTf and UT data on the two specimens used for discovery, (a) TTf and (b) UT, in comparison with the model discovered by EGM-EUCLID~\citep{Abbasi2026}.
    Left: reaction force $R$ against the applied displacement $\bar{u}$, as measured ($R^\mathrm{exp}$) and as predicted with the parameters discovered by EGM-EUCLID, $\ten{\theta}_\text{EGM--EUCLID}$ in \cref{eq_W_experimental_egm_euclid}, and by FEMU-EUCLID, $\ten{\theta}_\text{FEMU--EUCLID}$ in \cref{eq_W_experimental_femu_euclid}.
    Right: normalized displacement residual ${\left\|\ten{u}_t(\ten{X},\ten{\theta}) - \ten{u}_t^\mathrm{exp}(\ten{X})\right\|}_2/\bar{u}$ on the deformed configuration at $t = 1$, $10$, $20$ and $30$, for EGM-EUCLID (top) and FEMU-EUCLID (bottom), on a color scale shared by the two models.}
    \label{fig_experimental_evaluation}
\end{figure}

\cref{fig_experimental_evaluation} shows how well the discovered model reproduces the two data channels of the specimens used for its discovery.
Unlike the global force--displacement curves of~\citet{Abbasi2026}, which plot the load-cell force against the displacement of the testing machine, the left panels refer to the ROI only, showing the reaction force per unit thickness $R$ against the applied extension $\bar{u}$ at the ROI.
For TTf (\cref{fig_experimental_evaluation_a}), the reaction force of FEMU-EUCLID follows the measured one closely over the first half of the loading history and falls below it thereafter, by $12\%$ at full load, whereas that of EGM-EUCLID lies $15$ to $21\%$ below it throughout.
For UT (\cref{fig_experimental_evaluation_b}), in turn, FEMU-EUCLID overestimates the reaction force by up to $24\%$ at small and intermediate stretches, the deviation vanishing toward full load, whereas EGM-EUCLID overestimates it by $2$ to $11\%$, mostly at full load.
The displacement residuals of both models grow with the load and concentrate at the free edges and around the holes.
For TTf, they reach about $10\%$ of $\bar{u}$ along the left edge at $t = 30$, somewhat more for FEMU-EUCLID than for EGM-EUCLID, while for UT they remain below $1.6\%$ of $\bar{u}$.
Unlike the residual of the model discovered from synthetic data in \cref{fig_synthetic_evaluation_og2}, which is spatially unstructured and at the noise level, these residuals are spatially structured and grow with the load, i.e., they stem from systematic deviations, in line with the high cost floor in \cref{fig_experimental_discovered_model}.

To assess the discovered model beyond the data used for its discovery, we also evaluate both models on the six further specimens of the same material tested by \citet{Abbasi2026}.
These are a pure shear (PS) specimen, three rectangular specimens with one, two and three circular holes (TTa, TTb, TTc), and two wide specimens with three elliptical holes each (TTd, TTe).
To compare the two models on all eight specimens, we define the time-averaged displacement and reaction force errors
\begin{subequations}\label{eq_evaluation_metrics}
    \begin{align}
        \mathcal{E}_u &= \dfrac{1}{n_t} \sum_{t=1}^{n_t} \dfrac{1}{V \bar{u}} \int_\Omega \left\|\ten{u}_t(\ten{X},\ten{\theta}) - \ten{u}_t^\mathrm{exp}(\ten{X})\right\|_2 \, \mathrm{d}V \, , \label{eq_evaluation_metrics_a} \\
        \mathcal{E}_R &= \dfrac{1}{n_t} \sum_{t=1}^{n_t} \dfrac{1}{\sqrt{n_s} \left\|\ten{R}^\mathrm{exp}\right\|_\infty} \left\|\ten{R}_t(\ten{\theta}) - \ten{R}_t^\mathrm{exp}\right\|_2 \, , \label{eq_evaluation_metrics_b}
    \end{align}
\end{subequations}
\noindent
where $\ten{u}_t$ and $\ten{u}_t^\mathrm{exp}$ are the FE interpolants of $\ten{U}_t$ and $\ten{U}_t^\mathrm{exp}$ (\cref{section_forward_finite_element_problem}), i.e., the counterparts of \cref{eq_cost_ingredients_a,eq_cost_ingredients_b} without squares and without the weighting coefficients.
They express the mean displacement residual as a fraction of the total applied displacement $\bar{u}$ and the reaction force residual as a fraction of the largest measured reaction force.
\cref{tab_experimental_evaluation} lists both errors for all the specimens, while the evaluation of the six further specimens, in the format of \cref{fig_experimental_evaluation}, is shown in~\ref{section_app_experimental_evaluation}.

\begin{table}[tb]
    \centering
    \caption{Time-averaged displacement and reaction force errors, $\mathcal{E}_u$ and $\mathcal{E}_R$ in \cref{eq_evaluation_metrics}, of the models discovered from the joint TTf and UT data by FEMU-EUCLID (FEMU), \cref{eq_W_experimental_femu_euclid}, and by EGM-EUCLID (EGM), \cref{eq_W_experimental_egm_euclid} for the two specimens used for discovery, the six further specimens of the same material and the mean over all eight specimens.}
    \label{tab_experimental_evaluation}
    \renewcommand{\arraystretch}{1.2}
    \begin{tabular}{lcccccc}
        \hline
        & \multicolumn{3}{c}{$\mathcal{E}_u \times 10^{3}$} & \multicolumn{3}{c}{$\mathcal{E}_R \times 10^{2}$} \\
        Specimen & FEMU & EGM & EGM/FEMU & FEMU & EGM & EGM/FEMU \\
        \hline
        TTf  & 13.03 & 11.43 & 0.88 &  3.89 & 10.45 & 2.69 \\
        UT   &  2.82 &  2.89 & 1.03 &  3.58 &  2.85 & 0.80 \\
        \hline
        PS   & 19.45 & 25.74 & 1.32 &  3.53 &  4.76 & 1.35 \\
        TTa  &  5.51 &  3.80 & 0.69 &  2.00 &  5.83 & 2.92 \\
        TTb  &  5.22 &  4.40 & 0.84 &  3.71 &  5.19 & 1.40 \\
        TTc  &  6.95 &  5.68 & 0.82 &  2.13 &  6.17 & 2.89 \\
        TTd  &  7.75 &  7.48 & 0.97 &  6.08 &  2.50 & 0.41 \\
        TTe  &  7.60 &  5.98 & 0.79 &  5.85 & 11.09 & 1.90 \\
        \hline
        Mean &  8.54 &  8.43 & 0.99 &  3.85 &  6.11 & 1.59 \\
        \hline
    \end{tabular}
\end{table}

FEMU-EUCLID predicts the reaction forces more accurately for six of the eight specimens, with $\mathcal{E}_R$ lower by a factor of up to $2.9$, for TTa and TTc, and its mean over all eight specimens lower by a factor of $1.6$, whereas EGM-EUCLID is more accurate for UT and TTd.
For the displacements, the two models are on a par on average, their mean values of $\mathcal{E}_u$ differing by $1.3\%$, but EGM-EUCLID is more accurate for TTf and for TTa to TTe, by $3$ to $31\%$, and FEMU-EUCLID marginally for UT and by $24\%$ for PS.
The difference arises mainly at the last load steps, in the most strongly stretched ligaments next to the holes, where the residual of FEMU-EUCLID exceeds that of EGM-EUCLID, e.g., for TTa, TTb, TTc and TTe in \cref{fig_app_experimental_evaluation}.
For PS, the residuals of both models are largest at the lateral edges of the ROI, which are free in the FE model, whereas in the experiment they lie inside the wider specimen~\citep{Abbasi2026}.

These trends reflect how the two methods weigh the two data channels.
The difference between the two models shows in the UT forces of \cref{fig_experimental_evaluation_b}, which represent their uniaxial responses, as the UT specimen deforms almost homogeneously.
The force of $W_\text{FEMU--EUCLID}$ exceeds that of $W_\text{EGM--EUCLID}$ by up to $18\%$ at small and intermediate displacements, equals it at $\bar{u} \approx 53~\text{mm}$ and falls $10\%$ below it at full load, as the stiffening of $W_\text{EGM--EUCLID}$ sets in more strongly at large stretches.
$W_\text{EGM--EUCLID}$, which reproduces the UT force to within $11\%$, thus underestimates the forces of all the other specimens, by $2$ to $23\%$.
$W_\text{FEMU--EUCLID}$, stiffer at moderate stretches, reproduces those of TTa to TTc to within $9\%$, at the price of overestimating the UT force at small and intermediate stretches.
Neither model thus matches the forces of UT and of the other specimens at once, and FEMU-EUCLID balances these misfits, together with those of the displacements, through the weights $\lambda_u$ and $\lambda_R$ of the two data channels (\cref{eq_weights}) and the averaging of the cost over the two datasets (\cref{section_optimisation_problem}).
EGM-EUCLID, instead, fits the stresses of the measured strain fields to equilibrium, the measured reaction forces entering only through the balance of the boundary forces of each load step, with a fixed weight against the equilibrium residuals of the internal nodes~\citep{Abbasi2026}.
Its model reproduces the measured displacement fields slightly more closely, and its stronger stiffening at large stretches, relative to its stiffness at moderate ones, is consistent with its smaller residuals in the most strongly stretched ligaments.
The robustness of FEMU-EUCLID to noise hardly shows in $\mathcal{E}_u$, since the residuals of both models stem mainly from systematic deviations rather than from noise, and since the noise level of the experimental data is low~\citep{Abbasi2026}.

\section{Conclusions and outlook}\label{section_conclusions}
We proposed FEMU-EUCLID, a framework for the automated discovery of hyperelastic material models that combines the library-based, sparsity-promoting discovery of EUCLID with FEMU.
The strain energy density is assembled from a library of invariant-based and Ogden features, whose weights and exponents are identified by minimizing the mismatch between the simulated and the measured displacements and reaction forces, without differentiating the measured displacements.
The resulting non-convex cost is minimized by the global-local optimizer Basin-Hopping with gradient-based local minimizations, powered by adjoint gradients, and failed forward FE analyses are handled as infinite costs.
The normalization of the design variables and the weighting of the two data channels by a linear elastic fit make the cost, and hence the range of the sparsity regularization parameter $\lambda_\theta$, problem-independent.
A two-stage strategy, i.e., an $\ell_1$-regularized discovery followed by thresholding and an unregularized calibration, delivers sparse models with unbiased parameters.
Escalating $\lambda_\theta$ over many random seeds, run in parallel, and selecting the sparsest model within a small tolerance of the lowest cost avoids choosing $\lambda_\theta$ a priori and discards the spurious features that fit the noise.
The main findings can be summarized as follows.

\begin{itemize}

    \item On synthetic data generated with seven invariant-based and Ogden models, at the five noise levels of \cref{tab_parameters}, FEMU-EUCLID selects exactly the ground-truth features in all $35$ cases.
    Even at the highest noise level, with a standard deviation of 1\% of the applied displacement, the dominant weights and the Ogden parameters are identified to within 0.4\% of the ground truth.
    On the same datasets, EGM-EUCLID discovers all seven models without noise and five of them at $\sigma_u/\bar{u} = 0.001\%$, but none at the three higher noise levels.
    This confirms the expected robustness of the FEMU objective to noise.

    \item From the joint DIC data of two natural rubber specimens, FEMU-EUCLID discovers a model with four active parameters, which combines $\ln(I_1/3)$, an Ogden term and the stiffening feature $(I_1 - 3)^3$.
    Its misfit is dominated by systematic deviations rather than by noise, so that several candidate models fit the data almost equally well, all of them sharing $(I_1 - 3)^3$ with nearly the same weight.

    \item On eight specimens of the same material, six of which not used for the discovery, the average reaction force error of the discovered model is lower for FEMU-EUCLID ($3.85\%$) than for EGM-EUCLID ($6.11\%$), whereas the displacement errors are very similar.
\end{itemize}

Taken together, these results show that the FEMU objective brings to library-based model discovery the expected robustness to noise.
The computational cost is the main price to pay.
Hyperreduction of the forward and adjoint FE analyses, recently proposed for FEMU-based discovery \citep{Holthusen2026}, could be used to reduce it.
Alternatively, the reconditioned EGM, whose noise sensitivity in linear elasticity has been shown to be comparable to that of FEMU while its cost function remains quadratic \citep{Roux2020,Haustrate2024}, could make library-based discovery robust to noise at a lower computational cost.
A feature-wise normalization of the design variables could bring the weights of strongly stiffening features to the same order as the others and thereby ease their search by Basin-Hopping.
Finally, the extension to three-dimensional problems, with full-field data from digital volume correlation (notoriously affected by significantly higher noise than DIC, see \citealp{Rethore2011,Kosin2026}), is straightforward in principle and will be addressed next.

\section*{Acknowledgment}
SG and LDL acknowledge funding from the Swiss National Science Foundation through grant no.~200021\_204316 ``Unsupervised data-driven discovery of material laws.''
They also thank Dr.~Karl Kalina and Dr.~Arefeh Abbasi for fruitful discussions.

\section*{Declaration of competing interest}
The authors declare that they have no known competing financial interests or personal relationships that could have appeared to influence the work reported in this paper.

\section*{Code availability}
The code will be made publicly available upon publication of this work.

\clearpage %
\appendix
\section{\texorpdfstring{Parameter values}{Parameter values}}\label{section_app_parameter_values}

\setcounter{figure}{0} \renewcommand{\thefigure}{\Alph{section}.\arabic{figure}}
\setcounter{table}{0} \renewcommand{\thetable}{\Alph{section}.\arabic{table}}
\setcounter{subsection}{0} \renewcommand{\thesubsection}{\Alph{section}.\arabic{subsection}}

\cref{tab_parameters} lists the values of the parameters of the FEMU-EUCLID discovery framework of \cref{section_material_constitutive_model_discovery_framework} and of the two studies of \cref{section_results_discussion}.
They apply to all the results unless stated otherwise, as for the comparisons of the numbers of Basin-Hopping cycles in \cref{section_synthetic_convergence,section_experimental_convergence}.
\cref{tab_parameters_egm} lists the settings of EGM-EUCLID in the comparison of \cref{section_synthetic_egm_euclid}.

\begin{table}[!htbp]
    \centering
    \caption{Parameters of the FEMU-EUCLID discovery framework and of the two sets of studies.}
    \label{tab_parameters}
    \small
    \begin{tabularx}{\textwidth}{>{\raggedright\arraybackslash}Xl>{\raggedright\arraybackslash}p{0.21\textwidth}}
        \hline
        Description & Symbol & Value \\
        \hline
        \rowcolor{Gray!50}\multicolumn{3}{l}{\textit{Data and loading}} \\
        Number of time (load) steps & $n_t$ & $30$ \\
        Number of measured resultant reaction forces & $n_s$ & $1$ \\
        Total applied displacement, synthetic data & $\bar{u}$ & $300~\text{mm}$ \\
        Displacement noise levels, synthetic data & $\sigma_u/\bar{u}$ & $\{0, 0.001, 0.01, 0.1, 1\}\,\%$ \\
        \rowcolor{Gray!50}\multicolumn{3}{l}{\textit{Finite element discretization and solution}} \\
        Spatial dimension & $d$ & $2$ \\
        Element type & -- & linear triangles \\
        Element size, synthetic data (maximum) & -- & $8~\text{mm}$ \\
        Element size, TTf and UT data (mean shortest edge) & -- & $1.50$, $0.738~\text{mm}$ \\
        Element size, PS and TTa to TTe data (mean shortest edge) & -- & $0.519$, $1.05$, $1.05$, $1.04$, $1.53$, $1.50~\text{mm}$ \\
        Newton--Raphson residual tolerance (absolute and relative) & -- & $10^{-8}$ \\
        Maximum number of Newton--Raphson iterations & -- & $20$ \\
        Smallest load increment, as a fraction of the time step & -- & $1/8$ \\
        \rowcolor{Gray!50}\multicolumn{3}{l}{\textit{Normalization and weighting}} \\
        Nominal stretch limit of the small-strain window & $\lambda_\mathrm{lin}$ & $1.12$ \\
        Initial guess of the linear elastic calibration & $\ten{\theta}_\mathrm{lin,init}$ & $\left[1, 1\right]^T$ (TTf and UT: $1$) \\
        Basin-Hopping cycles of the linear elastic calibration & $\texttt{niter}_\mathrm{lin}$ & $10$ (seed $0$) \\
        \rowcolor{Gray!50}\multicolumn{3}{l}{\textit{Material feature library and design variables}} \\
        Number of invariant-based features in \cref{eq_Q_I,eq_Q_I_incompressible} & $n_{I}$ & $10$ (TTf and UT: $9$) \\
        Number of Ogden features and of their exponents & $n_\lambda$, $n_\alpha$ & $2$ \\
        Number of material parameters, $n_{I} + 2n_\lambda$ & $n_\theta$ & $14$ (TTf and UT: $13$) \\
        Bound of the design variables in \cref{eq_cost_function_b} & $\bar{\theta}_\mathrm{max}$ & $10$ \\
        Initial guess of the discovery stage & $\bar{\ten{\theta}}_\mathrm{init}$ & $1$ (Ogden exponents: $0$) \\
        \rowcolor{Gray!50}\multicolumn{3}{l}{\textit{Basin-Hopping: General settings}} \\
        Cycles per run of the discovery stage ($\lfloor\texttt{niter}/2\rfloor$ per thresholding stage) & $\texttt{niter}$ & $60$ \\
        Temperature of the Metropolis criterion & $T$ & $1.0$ \\
        Initial half-width of the random perturbation & $\texttt{stepsize}$ & $0.5$ \\
        Cycles between step-size updates & $\texttt{interval}$ & $2$ \\
        \rowcolor{Gray!50}\multicolumn{3}{l}{\textit{Basin-Hopping: SLSQP as local minimizer}} \\
        Maximum number of iterations per local minimization & $\texttt{maxiter}$ & $200$ \\
        Precision target & $\texttt{ftol}$ & $3 \times 10^{-16}$ \\
        \rowcolor{Gray!50}\multicolumn{3}{l}{\textit{Thresholding}} \\
        Threshold below which design variables are eliminated & $\epsilon_\theta$ & $10^{-4}$ \\
        Maximum number of thresholding stages & $\mathrm{max\_threshold\_stages}$ & $10$ \\
        \rowcolor{Gray!50}\multicolumn{3}{l}{\textit{Escalation and selection}} \\
        First escalation level (then one level per decade) & $\lambda_{\theta,\mathrm{init}}$ & $10^{-10}$ \\
        Number of escalation levels & $\mathrm{num\_escalation\_levels}$ & $21$ \\
        Random seeds per escalation level (NumPy PCG64) & $\mathrm{num\_rand\_seeds}$ & $16$ (seeds $0$ to $15$) \\
        Relative cost tolerance of the model selection & $\eta$ & $10^{-3}$ \\
        \rowcolor{Gray!50}\multicolumn{3}{l}{\textit{Confidence interval (\ref{section_app_minimum_cost_confidence_interval})}} \\
        Coverage factor of $\mathrm{CI}_{c^*}$ (confidence level of about $95.4\,\%$) & $k$ & $2$ \\
        Round-off bound of $C^*$ in \cref{eq_app_cost_statistics_a} & $\epsilon_m$ & $3 \times 10^{-16}$ \\
        \hline
    \end{tabularx}
\end{table}

\begin{table}[!htbp]
    \centering
    \caption{Settings of EGM-EUCLID in the comparison of \cref{section_synthetic_egm_euclid}.}
    \label{tab_parameters_egm}
    \small
    \begin{tabularx}{\textwidth}{>{\raggedright\arraybackslash}Xl>{\raggedright\arraybackslash}p{0.32\textwidth}}
        \hline
        Description & Symbol & Value \\
        \hline
        Candidate Ogden exponents & $\mathcal{A}_\mathrm{EGM}$ & $\{-10, -9.9, \dots, 9.9, 10\} \setminus \{0\}$ ($200$ values) \\
        Regularization parameters, with $\lambda_{p,\max} = 2\max_j \left(\ten{A}^T\ten{b}\right)_j$ & $\lambda_p$ & $\{0, 10^{-10}, 10^{-9.75}, \dots, 10^{-0.25}, 1\}\,\lambda_{p,\max}$ \\
        Balance factor of the reaction forces & $\lambda_r$ & $20$ \\
        Convergence tolerance of coordinate descent~\citep{Pedregosa2011} & -- & $10^{-12}$ \\
        Maximum number of coordinate-descent iterations & -- & $10^{6}$ \\
        Tolerance of the selection rule & $\eta_\mathrm{EGM}$ & $0.1$ \\
        Threshold after the refit & $\theta_\mathrm{th}$ & $10^{-4}$ \\
        Tolerance factor of the invariant-based equivalent & $f_\mathrm{eq}$ & $2$ \\
        Lower bound of the smallest stress difference & $\delta_{\min}$ & $10^{-12}$ \\
        \hline
    \end{tabularx}
\end{table}

\section{\texorpdfstring{Adjoint sensitivity analysis}{Adjoint sensitivity analysis}}\label{section_app_adjoint_sensitivity_analysis}

\setcounter{figure}{0} \renewcommand{\thefigure}{\Alph{section}.\arabic{figure}}
\setcounter{table}{0} \renewcommand{\thetable}{\Alph{section}.\arabic{table}}
\setcounter{subsection}{0} \renewcommand{\thesubsection}{\Alph{section}.\arabic{subsection}}

As introduced in Section~\ref{section_material_constitutive_model_discovery_framework}, the gradient-based material discovery framework relies on the efficient computation of the gradient of the cost function with respect to the normalized material parameters $\bar{\ten{\theta}}$.
This is achieved by an adjoint sensitivity analysis, implemented with the automatic differentiation of the Unified Form Language (UFL) \citep{Alnæs2014}, which we briefly introduce here.

Recall the definition of the cost $C$ in \cref{eq_cost_function_a}.
The cost function can be differentiated with respect to unknown normalized material parameters $\bar{\ten{\theta}} \in \mathbb{R}^{n_\theta}$ as
\begin{equation}\label{eq_app_cost_gradient}
    \dfrac{\mathrm{d} C}{\mathrm{d} \bar{\ten{\theta}}} = \dfrac{1}{n_t} \sum_{t=1}^{n_t} \left( \dfrac{\partial C_{u,t}}{\partial \ten{U}_t} \dfrac{\mathrm{d} \ten{U}_t}{\mathrm{d} \ten{\theta}} + \dfrac{\partial C_{R,t}}{\partial \ten{R}_t} \dfrac{\mathrm{d} \ten{R}_t}{\mathrm{d} \ten{\theta}} \right) \odot \ten{\theta}_{sf}^T + \dfrac{\partial C_\theta}{\partial \bar{\ten{\theta}}} \, ,
\end{equation}
\noindent
where $\odot$ denotes the element-wise (Hadamard) product of two vectors, i.e., the counterpart of the element-wise division $\oslash$ of \cref{section_normalisation_and_weighting}, and its appearance here follows from applying the chain rule to $\ten{\theta} = \bar{\ten{\theta}} \odot \ten{\theta}_{sf}$.
The dependency of the cost function on the unknowns $\bar{\ten{\theta}}$ is twofold: (1) the indirect dependency through the displacements $\ten{U}_t$ and the reaction forces $\ten{R}_t$ within the first term, and (2) the direct dependency through the $\ell_1$-norm of $\bar{\ten{\theta}}_{\setminus\alpha}$ within the second term.

Let us first consider the derivative of $C_\theta$.
The $\ell_1$-norm is not differentiable wherever a penalized design variable vanishes, and the optimization does reach such points, namely the lower bound of these non-negative design variables, where the sparse solutions lie.
The derivative of $C_\theta$ is thus implemented as
\begin{equation}\label{eq_app_l1_derivative}
    \dfrac{\partial C_\theta}{\partial \bar{\theta}_i} = \dfrac{\lambda_\theta}{n_\theta - n_\alpha} \begin{cases} 0 \, , & \text{if } \bar{\theta}_i \in \bar{\mathcal{A}} \, , \\ 1 \, , & \text{otherwise} \, , \end{cases}
\end{equation}

\noindent
As the penalized design variables are non-negative, $\left|\bar{\theta}_i\right| = \bar{\theta}_i$ on the feasible set, so that $C_\theta$ is linear in them and \cref{eq_app_l1_derivative} holds up to and including the lower bound.
At the lower bound $\bar{\theta}_i = 0$, the first-order Karush--Kuhn--Tucker (KKT) optimality condition then requires that increasing $\bar{\theta}_i$ does not decrease the cost, i.e., $\partial C_{uR} / \partial \bar{\theta}_i + \lambda_\theta / \left(n_\theta - n_\alpha\right) \geq 0$.
Hence, a penalized material parameter remains zero unless increasing it reduces the data mismatch faster than it increases the $\ell_1$ term.
The Ogden exponents, which may change sign, are left out of $C_\theta$, as discussed in \cref{section_optimisation_problem}, so that its derivative with respect to them vanishes.
Moreover, since the isochoric principal stretches multiply to one, the Ogden features and their derivatives with respect to the exponents vanish at zero exponents for any deformation, so that the cost gradient with respect to the exponents vanishes at the initial guess, and the exponents are moved away from zero by the random perturbations of Basin-Hopping.

The first gradient term in \cref{eq_app_cost_gradient}, in turn, requires the computation of $\frac{\mathrm{d} \ten{U}_t}{\mathrm{d} \ten{\theta}}$ and $\frac{\mathrm{d} \ten{R}_t}{\mathrm{d} \ten{\theta}}$.
The adjoint sensitivity analysis is employed to efficiently compute these sensitivities as explained below.

To find $\frac{\mathrm{d} \ten{U}_t}{\mathrm{d} \ten{\theta}} \in \mathbb{R}^{\lvert\mathcal{D}\rvert \times n_\theta}$, let us differentiate the equilibrium condition in \cref{eq_equilibrium_discretised} at time step $t$ with respect to the unknown material parameters $\ten{\theta}$:
\begin{subequations}\label{eq_app_resFE_sensitivity}
    \begin{gather}
        \ten{r}_{f,t}\left(\ten{U}_t(\ten{\theta}),\ten{\theta}\right) \overset{!}{=} \ten{0} \, , \label{eq_app_resFE_sensitivity_a} \\
        \dfrac{\mathrm{d} \ten{r}_{f,t}}{\mathrm{d} \ten{\theta}} = \dfrac{\partial \ten{r}_{f,t}}{\partial \ten{U}_t} \dfrac{\mathrm{d} \ten{U}_t}{\mathrm{d} \ten{\theta}} + \dfrac{\partial \ten{r}_{f,t}}{\partial \ten{\theta}} \overset{!}{=}  \ten{0} \, , \label{eq_app_resFE_sensitivity_b} \\
        \dfrac{\mathrm{d} \ten{U}_t}{\mathrm{d} \ten{\theta}} = -\ten{K}_t^{-1} \ten{I}_f \dfrac{\partial \ten{r}_t}{\partial \ten{\theta}} \, , \label{eq_app_resFE_sensitivity_c}
    \end{gather}
\end{subequations}
\noindent
where $\ten{r}_{f,t}$ is the restriction of the residual $\ten{r}_t$ to the free DOFs $\mathcal{D}_f$.
Since the displacements at the Dirichlet DOFs $\mathcal{D}_D$ are prescribed independently of $\ten{\theta}$, $\mathrm{d}\ten{U}_t/\mathrm{d}\ten{\theta}$ vanishes there, and only the block of the symmetric tangent stiffness matrix $\partial \ten{r}_t / \partial \ten{U}_t \in \mathbb{R}^{\lvert\mathcal{D}\rvert \times \lvert\mathcal{D}\rvert}$ at the converged Newton--Raphson iteration associated with $\mathcal{D}_f$ enters \cref{eq_app_resFE_sensitivity_b}.
This yields \cref{eq_app_resFE_sensitivity_c}, in which $\ten{K}_t \in \mathbb{R}^{\lvert\mathcal{D}\rvert \times \lvert\mathcal{D}\rvert}$ is the tangent stiffness matrix with the Dirichlet boundary conditions applied, i.e., $\partial \ten{r}_t / \partial \ten{U}_t$ with the rows and columns pertaining to $\mathcal{D}_D$ replaced by those of the identity matrix, which renders it invertible, and $\ten{I}_f \in \mathbb{R}^{\lvert\mathcal{D}\rvert \times \lvert\mathcal{D}\rvert}$ is the diagonal matrix with unit entries at $\mathcal{D}_f$ and zero entries at $\mathcal{D}_D$, which restricts the right-hand side to the free DOFs.
Elsewhere, $\ten{r}_t$ and its derivatives refer to the full residual, whose entries at $\mathcal{D}_D$ deliver the reaction forces.
Computing $\frac{\mathrm{d} \ten{U}_t}{\mathrm{d} \ten{\theta}}$ based on \cref{eq_app_resFE_sensitivity_c} is computationally expensive because it involves solving $n_\theta$ systems of linear equations.
To mitigate this, we resort to the adjoint method.
For this, let us consider the whole expression $\frac{\partial C_{u,t}}{\partial \ten{U}_t} \frac{\mathrm{d} \ten{U}_t}{\mathrm{d} \ten{\theta}} \in \mathbb{R}^{1 \times n_\theta}$ from \cref{eq_app_cost_gradient}:
\begin{equation}\label{eq_app_cost_U_adjoint}
    \dfrac{\partial C_{u,t}}{\partial \ten{U}_t} \dfrac{\mathrm{d} \ten{U}_t}{\mathrm{d} \ten{\theta}} = \underbrace{-\dfrac{\partial C_{u,t}}{\partial \ten{U}_t} \ten{K}_t^{-1} \ten{I}_f}_{\ten{\gamma}_{u,t}^T} \dfrac{\partial \ten{r}_t}{\partial \ten{\theta}} \, ,
\end{equation}
\noindent
where $\ten{\gamma}_{u,t} \in \mathbb{R}^{\lvert\mathcal{D}\rvert}$ is the displacement adjoint vector found from the adjoint of the state equation
\begin{equation}\label{eq_app_adjoint_U}
    \ten{K}_t \ten{\gamma}_{u,t} = -\ten{I}_f \left(\dfrac{\partial C_{u,t}}{\partial \ten{U}_t}\right)^T \, .
\end{equation}
This follows from transposing the underbraced term in \cref{eq_app_cost_U_adjoint}, i.e., $\ten{\gamma}_{u,t} = -\ten{I}_f \ten{K}_t^{-T} \left(\partial C_{u,t} / \partial \ten{U}_t\right)^T$, and multiplying by $\ten{K}_t$, where we note that $\ten{K}_t$ is symmetric and, owing to its identity rows and columns at $\mathcal{D}_D$, commutes with $\ten{I}_f$.
Owing to $\ten{I}_f$, $\ten{\gamma}_{u,t}$ vanishes at $\mathcal{D}_D$, i.e., the adjoint problem is subject to homogeneous Dirichlet boundary conditions.
Finding $\ten{\gamma}_{u,t}$ requires a single additional linear solve with $\ten{K}_t$, instead of the $n_\theta$ solves of \cref{eq_app_resFE_sensitivity_c}.

We now derive the term $\frac{\partial C_{R,t}}{\partial \ten{R}_t} \frac{\mathrm{d} \ten{R}_t}{\mathrm{d} \ten{\theta}} \in \mathbb{R}^{1 \times n_\theta}$ from \cref{eq_app_cost_gradient},
\begin{equation}\label{eq_app_cost_R_gradient}
    \dfrac{\partial C_{R,t}}{\partial \ten{R}_t} \dfrac{\mathrm{d} \ten{R}_t}{\mathrm{d} \ten{\theta}} = \dfrac{\partial C_{R,t}}{\partial \ten{R}_t} \left[\dfrac{\partial \ten{R}_t}{\partial \ten{U}_t}\dfrac{\mathrm{d} \ten{U}_t}{\mathrm{d} \ten{\theta}} + \dfrac{\partial \ten{R}_t}{\partial \ten{\theta}} \right] = \dfrac{\partial C_{R,t}}{\partial \ten{R}_t} \dfrac{\partial \ten{R}_t}{\partial \ten{U}_t}\dfrac{\mathrm{d} \ten{U}_t}{\mathrm{d} \ten{\theta}} + \dfrac{\partial C_{R,t}}{\partial \ten{R}_t} \dfrac{\partial \ten{R}_t}{\partial \ten{\theta}} \, .
\end{equation}

We may again employ \cref{eq_app_resFE_sensitivity_c} to find the term $\frac{\partial C_{R,t}}{\partial \ten{R}_t} \frac{\partial \ten{R}_t}{\partial \ten{U}_t}\frac{\mathrm{d} \ten{U}_t}{\mathrm{d} \ten{\theta}} \in \mathbb{R}^{1 \times n_\theta}$ as
\begin{equation}\label{eq_app_cost_R_adjoint}
    \dfrac{\partial C_{R,t}}{\partial \ten{R}_t} \dfrac{\partial \ten{R}_t}{\partial \ten{U}_t}\dfrac{\mathrm{d} \ten{U}_t}{\mathrm{d} \ten{\theta}} = \underbrace{-\dfrac{\partial C_{R,t}}{\partial \ten{R}_t} \dfrac{\partial \ten{R}_t}{\partial \ten{U}_t} \ten{K}_t^{-1} \ten{I}_f}_{\ten{\gamma}_{R,t}^T} \dfrac{\partial \ten{r}_t}{\partial \ten{\theta}} \, ,
\end{equation}
\noindent
where $\ten{\gamma}_{R,t} \in \mathbb{R}^{\lvert\mathcal{D}\rvert}$ is obtained from the adjoint equation
\begin{equation}\label{eq_app_adjoint_R}
    \ten{K}_t \ten{\gamma}_{R,t} = -\ten{I}_f \left(\dfrac{\partial C_{R,t}}{\partial \ten{R}_t} \dfrac{\partial \ten{R}_t}{\partial \ten{U}_t}\right)^T \, .
\end{equation}

With the derivations above, one can rewrite \cref{eq_app_cost_gradient} as:
\begin{equation}\label{eq_app_cost_gradient_combined}
    \dfrac{\mathrm{d} C}{\mathrm{d} \bar{\ten{\theta}}} = \dfrac{1}{n_t} \sum_{t=1}^{n_t} \left(\underbrace{\left( \ten{\gamma}_{u,t}^T + {\ten{\gamma}_{R,t}^T} \right)}_{\ten{\gamma}_{uR,t}^T} \dfrac{\partial \ten{r}_t}{\partial \ten{\theta}} + \dfrac{\partial C_{R,t}}{\partial \ten{R}_t} \dfrac{\partial \ten{R}_t}{\partial \ten{\theta}}\right) \odot \ten{\theta}_{sf}^T + \dfrac{\partial C_\theta}{\partial \bar{\ten{\theta}}} \, ,
\end{equation}
\noindent
where $\ten{\gamma}_{uR,t} \in \mathbb{R}^{\lvert\mathcal{D}\rvert}$, the only adjoint vector required, likewise vanishes at $\mathcal{D}_D$ and follows from the sum of \cref{eq_app_adjoint_U,eq_app_adjoint_R}:
\begin{subequations}\label{eq_app_adjoint_UR}
    \begin{align}
        \ten{K}_t \ten{\gamma}_{uR,t} &= -\ten{I}_f \left(\dfrac{\partial C_{u,t}}{\partial \ten{U}_t} + \dfrac{\partial C_{R,t}}{\partial \ten{R}_t} \dfrac{\partial \ten{R}_t}{\partial \ten{U}_t}\right)^T \label{eq_app_adjoint_UR_a} \\
        &=-\ten{I}_f \left(\dfrac{\partial C_{u,t}}{\partial \ten{U}_t} + \dfrac{\partial C_{R,t}}{\partial \ten{r}_t} \dfrac{\partial \ten{r}_t}{\partial \ten{U}_t}\right)^T \, . \label{eq_app_adjoint_UR_b}
    \end{align}
\end{subequations}

For computational efficiency, we employ $\frac{\partial \ten{R}_t}{\partial \ten{r}_t} \in \mathbb{R}^{n_s \times \lvert\mathcal{D}\rvert}$ as an intermediate step while deriving $\frac{\partial \ten{R}_t}{\partial \ten{\theta}}$ and $\frac{\partial \ten{R}_t}{\partial \ten{U}_t}$, since $\frac{\partial \ten{r}_t}{\partial \ten{\theta}}$ and $\frac{\partial \ten{r}_t}{\partial \ten{U}_t}$ are required anyway for the gradient computation.
Noting that $\frac{\partial C_{R,t}}{\partial \ten{r}_t} = \frac{\partial C_{R,t}}{\partial \ten{R}_t} \frac{\partial \ten{R}_t}{\partial \ten{r}_t}$, the sensitivities are finally computed as
\begin{equation}\label{eq_app_sensitivity}
    \dfrac{\mathrm{d} C}{\mathrm{d} \bar{\ten{\theta}}} = \dfrac{1}{n_t} \sum_{t=1}^{n_t} \left(\left(\ten{\gamma}_{uR,t}^T + \dfrac{\partial C_{R,t}}{\partial \ten{r}_t} \right) \dfrac{\partial \ten{r}_t}{\partial \ten{\theta}} \right) \odot \ten{\theta}_{sf}^T + \dfrac{\partial C_\theta}{\partial \bar{\ten{\theta}}}  \, .
\end{equation}

SLSQP relies on the first-order sensitivities above and approximates the Hessian in a quasi-Newton manner.
For the discussion of the convexity of the cost in \cref{section_minimisation_problem_challenges}, however, it is instructive to derive also the second-order sensitivities of the displacements and reaction forces, which enter the Hessian of the data-mismatch term $C_{uR}$.
The $j$-th column of \cref{eq_app_resFE_sensitivity_b}, i.e., $\frac{\partial \ten{r}_{f,t}}{\partial \ten{U}_t} \frac{\mathrm{d} \ten{U}_t}{\mathrm{d} \theta_j} + \frac{\partial \ten{r}_{f,t}}{\partial \theta_j} = \ten{0}$, holds for any $\ten{\theta}$.
Differentiating it with respect to $\theta_i$ and solving for the second-order sensitivities gives, for $i, j \in \{1, \dots, n_\theta\}$,
\begin{equation}\label{eq_app_resFE_second_order_sensitivity}
    \dfrac{\mathrm{d}^2 \ten{U}_t}{\mathrm{d} \theta_i \, \mathrm{d} \theta_j} = -\ten{K}_t^{-1} \ten{I}_f \left[ \dfrac{\partial^2 \ten{r}_t}{\partial \ten{U}_t^2} \left[\dfrac{\mathrm{d} \ten{U}_t}{\mathrm{d} \theta_i}, \dfrac{\mathrm{d} \ten{U}_t}{\mathrm{d} \theta_j}\right] + \dfrac{\partial^2 \ten{r}_t}{\partial \ten{U}_t \, \partial \theta_i} \dfrac{\mathrm{d} \ten{U}_t}{\mathrm{d} \theta_j} + \dfrac{\partial^2 \ten{r}_t}{\partial \ten{U}_t \, \partial \theta_j} \dfrac{\mathrm{d} \ten{U}_t}{\mathrm{d} \theta_i} + \dfrac{\partial^2 \ten{r}_t}{\partial \theta_i \, \partial \theta_j} \right] \, ,
\end{equation}

\noindent
where $\frac{\partial^2 \ten{r}_t}{\partial \ten{U}_t^2} \in \mathbb{R}^{\lvert\mathcal{D}\rvert \times \lvert\mathcal{D}\rvert \times \lvert\mathcal{D}\rvert}$ is the third-order tensor of second derivatives of the residual, and $\left[\cdot, \cdot\right]$ denotes its contraction with the two first-order sensitivity vectors over its last two indices.
Since $\ten{\theta} = \bar{\ten{\theta}} \odot \ten{\theta}_{sf}$ is linear in $\bar{\ten{\theta}}$, the corresponding sensitivities with respect to the design variables follow as $\mathrm{d}^2 \ten{U}_t / \mathrm{d}\bar{\theta}_i \, \mathrm{d}\bar{\theta}_j = \theta_{sf,i} \, \theta_{sf,j} \, \mathrm{d}^2 \ten{U}_t / \mathrm{d}\theta_i \, \mathrm{d}\theta_j$.
The second-order sensitivities of the reaction forces follow from applying the chain rule twice to $\ten{R}_t$ and inserting \cref{eq_app_resFE_sensitivity_c,eq_app_resFE_second_order_sensitivity}.

\section{\texorpdfstring{Discovery along the escalation of the regularization parameter}{Discovery along the escalation of the regularization parameter}}\label{section_app_synthetic_escalation}

\setcounter{figure}{0} \renewcommand{\thefigure}{\Alph{section}.\arabic{figure}}
\setcounter{table}{0} \renewcommand{\thetable}{\Alph{section}.\arabic{table}}
\setcounter{subsection}{0} \renewcommand{\thesubsection}{\Alph{section}.\arabic{subsection}}

For the synthetic data of \cref{section_synthetic_data_study}, \cref{fig_synthetic_discovered_models} shows, for each ground-truth model and noise level, the data mismatch and the $\ell_1$ norm of the feature weights over the escalation levels of $\lambda_\theta$, together with the selected regularization parameter $\lambda_\theta^*$ and the strain energy density discovered there, which \cref{tab_synthetic_discovered_models} lists as well.
Beyond the selected models, the panels reveal how the discovery evolves along the escalation of $\lambda_\theta$, with trends common to all the models.
The $\overline{\mathrm{MSE}}$ before thresholding grows with $\lambda_\theta$, reflecting the shrinkage of the feature weights by the $\ell_1$ term.
For noiseless data, it grows by about two decades per decade of $\lambda_\theta$ wherever the first stage reaches the vicinity of the ground truth, as the shift of the weights is proportional to $\lambda_\theta$.
The $\overline{\mathrm{MSE}}$, being the sum of squared residuals, is quadratic in this shift.
With noise, the same growth adds to the noise floor and stands out from it only once it exceeds it, from about $\lambda_\theta \approx 10^{-1}$ at $\sigma_u/\bar{u} = 0.001\%$ and from $\lambda_\theta \approx 1$ to $10$ at the higher noise levels.
The $\overline{\mathrm{MSE}}$ after thresholding, instead, stays at the noise floor of the data as long as the thresholding retains the right features.
Likewise, the $\ell_1$ norm after thresholding takes the same value wherever the same features are found, as they are calibrated to the same parameters.

Four regimes can be distinguished along $\lambda_\theta$.
(i)~For weak regularization, the $\ell_1$ term hardly affects the first stage.
Noiseless data are then fitted by the ground-truth features alone, as the weights of all the other features vanish up to round-off and fall below the threshold $\epsilon_\theta$.
With noise, instead, spurious features are retained, which fit part of the noise and lower the cost marginally, so that no green circles appear at the smallest values of $\lambda_\theta$.
(ii)~At intermediate $\lambda_\theta$, the $\ell_1$ term prunes the spurious features but not the ground-truth ones, which are thus found at the noise floor.
For noiseless data, regimes (i) and (ii) merge, as the ground-truth features are found from the smallest $\lambda_\theta$ on, and $\lambda_\theta^*$ lies in one of these two regimes in most cases.
(iii)~For roughly $10^2 \lesssim \lambda_\theta \lesssim 10^6$, the regularization prunes true features as well.
The weakest ones go first and are partly compensated by other features at a slightly higher cost, until a single Ogden term with an exponent $\lvert\alpha\rvert \approx 5$ to $8$ remains, all the other features, the volumetric one included, being pruned.
Under plane strain, the isochoric features alone resist in-plane area changes, so that the forward problem remains solvable.
In terms of the $\ell_1$ norm, this Ogden term is the cheapest way to retain stiffness, since its exponent is not penalized.
The data mismatch of this single-term model forms the plateau, or bump, of the $\overline{\mathrm{MSE}}$ after thresholding seen in all the panels, and the ground-truth features are never found in this range.
(iv) For the largest values $\lambda_\theta \gtrsim 10^6$, the first stage breaks down.
The overwhelming sparsity-promoting term pushes the feature weights toward zero, where the data mismatch is high or, once the tangent stiffness matrix becomes singular and the forward analysis fails, the cost is infinite (\cref{section_minimisation_problem_challenges}), so that the local minimizations stall far from the minimizer of the regularized cost, with an $\overline{\mathrm{MSE}}$ before thresholding of $10^2$ to $10^4$ and an $\ell_1$ norm that increases again.
Few parameters then fall below $\epsilon_\theta$, and the second stage amounts to an unregularized calibration with repeated thresholding.
In most panels, this brings the cost back to the noise floor and yields the ground-truth features for noiseless and weakly noisy data, but increasingly spurious features as the noise grows.
As no level returns an empty model, the escalation runs through all the levels in every case.

The selection criterion of \cref{alg_optimisation} copes with all four regimes.
The candidates within the cost tolerance $\epsilon_c = (1+\eta)\min C$ of \cref{alg_optimisation} include the ground-truth model, which is the sparsest among them, whereas the lowest cost alone would favor the noise-fitting models of regime (i).
When the same features are found at several levels, the tie is broken by the lowest cost.
The selected $\lambda_\theta^*$ may then fall in regime (iv), e.g., for GT at $\sigma_u/\bar{u} = 0.001\%$ and $0.01\%$ and for OG1 at $\sigma_u/\bar{u} = 0\%$ and $1\%$, although the same model is also found at moderate $\lambda_\theta$.

Three exceptions stand out.
First, for GT at $\sigma_u/\bar{u} = 0.1\%$, the ground-truth features are found only in regime (iv), at $\lambda_\theta = 10^7$ and $10^8$, whereas at moderate $\lambda_\theta$ the feature $(\bar{I}_2 - 3)$ is retained alongside $\ln(\bar{I}_2/3)$.
Expanding the logarithm about the undeformed state, where $\bar{I}_2 = 3$, gives $\ln(\bar{I}_2/3) = (\bar{I}_2 - 3)/3 + \mathcal{O}\left((\bar{I}_2 - 3)^2\right)$, so that the two features differ only at second order, which the noise blurs, and the correct model is singled out by the repeated thresholding of the second stage rather than by the $\ell_1$ term.
At $\sigma_u/\bar{u} = 1\%$, the ground-truth features of GT are found at a single level, $\lambda_\theta = 10^{-3}$.
Second, for noiseless OG2 data, none of the runs finds the ground-truth model at most levels with $\lambda_\theta < 1$.
The best of them is a surrogate made of $(\bar{I}_1 - 3)$, $(\bar{I}_1 - 3)(\bar{I}_2 - 3)$, $(\bar{I}_2 - 3)^2$, the volumetric feature and a single Ogden term with $\alpha \approx -3.0$, whose cost of $1.2 \times 10^{-5}$ lies far above the noise floor of $4 \times 10^{-21}$.
The ground-truth model emerges mainly for $1 \leq \lambda_\theta \leq 10^2$, where the $\ell_1$ term prunes the invariant-based features that compete with the second Ogden term, and with noise it is found only in this range.
Third, for noisy data, the $\overline{\mathrm{MSE}}$ before thresholding shows isolated peaks at small $\lambda_\theta$, up to $10^5$, e.g., for IH, YE and HW at $\sigma_u/\bar{u} = 1\%$ and for GT at $\sigma_u/\bar{u} = 0.1\%$.
They stem from level-best runs whose first stage did not manage to find a better solution than the initial guess or stopped in a poor local minimum.
This has not affected the outcome, since the second stage still reaches the noise floor and the selection relies on the cost after thresholding.
For noiseless data, finally, the noise floor is set by round-off, so that the $\overline{\mathrm{MSE}}$ after thresholding of models with the same features scatters between about $10^{-26}$ and $10^{-19}$, well below the round-off bound $\epsilon_m$ of \ref{section_app_minimum_cost_confidence_interval}.

The noise affects the discovery in three ways.
First, the range of $\lambda_\theta$ in which the ground-truth features are found narrows with increasing noise, as the data discriminate less clearly between the true features and their spurious competitors, e.g., for HW from five decades at $\sigma_u/\bar{u} = 0.001\%$ to a single level at $\sigma_u/\bar{u} \geq 0.01\%$.
Second, the noise floor grows nearly in proportion to $\sigma_u^2$ up to $\sigma_u/\bar{u} = 0.01\%$ and then saturates at about $4.5 \times 10^{-3}$ for all the models.
Third, the plateau of regime (iii) decreases with the noise level, lying between $10$ and $29$ at $\sigma_u/\bar{u} \leq 0.01\%$ and between $0.08$ and $1$ at $1\%$.
The last two effects stem from the weight $\lambda_u$ in \cref{eq_weights_a}, which is computed from the same noisy data over the small-strain window, here the first $n_{t,\mathrm{lin}} = 2$ of the $n_t$ time steps, with $\bar{u}_\mathrm{lin} = 20~\text{mm}$.
Once the noise exceeds the model error of the linear elastic fit, beyond $\sigma_u/\bar{u} \approx 0.03\%$, $\lambda_u$ decreases in proportion to $\sigma_u^{-2}$, e.g., for HW from $5.6 \times 10^{4}$ without noise to $47$ at $1\%$.
The noise floor then tends to $(\bar{u}_\mathrm{lin}/\bar{u})^2 \approx 4.4 \times 10^{-3}$, because $\lambda_u^{-1}$ is essentially the noise normalized by $\bar{u}_\mathrm{lin}^2$, whereas the cost normalizes the same noise by $\bar{u}^2$.
The plateau decreases with $\lambda_u$ as well, but less so at $1\%$.
There, the misfit of the noise-free reaction forces prevails, and its weight $\lambda_R$ does not depend on the noise.

\begin{sidewaysfigure}
    \centering
    \includegraphics[page=1, trim=35 13 29 17, clip, width=\textheight, height=0.86\textwidth, keepaspectratio]{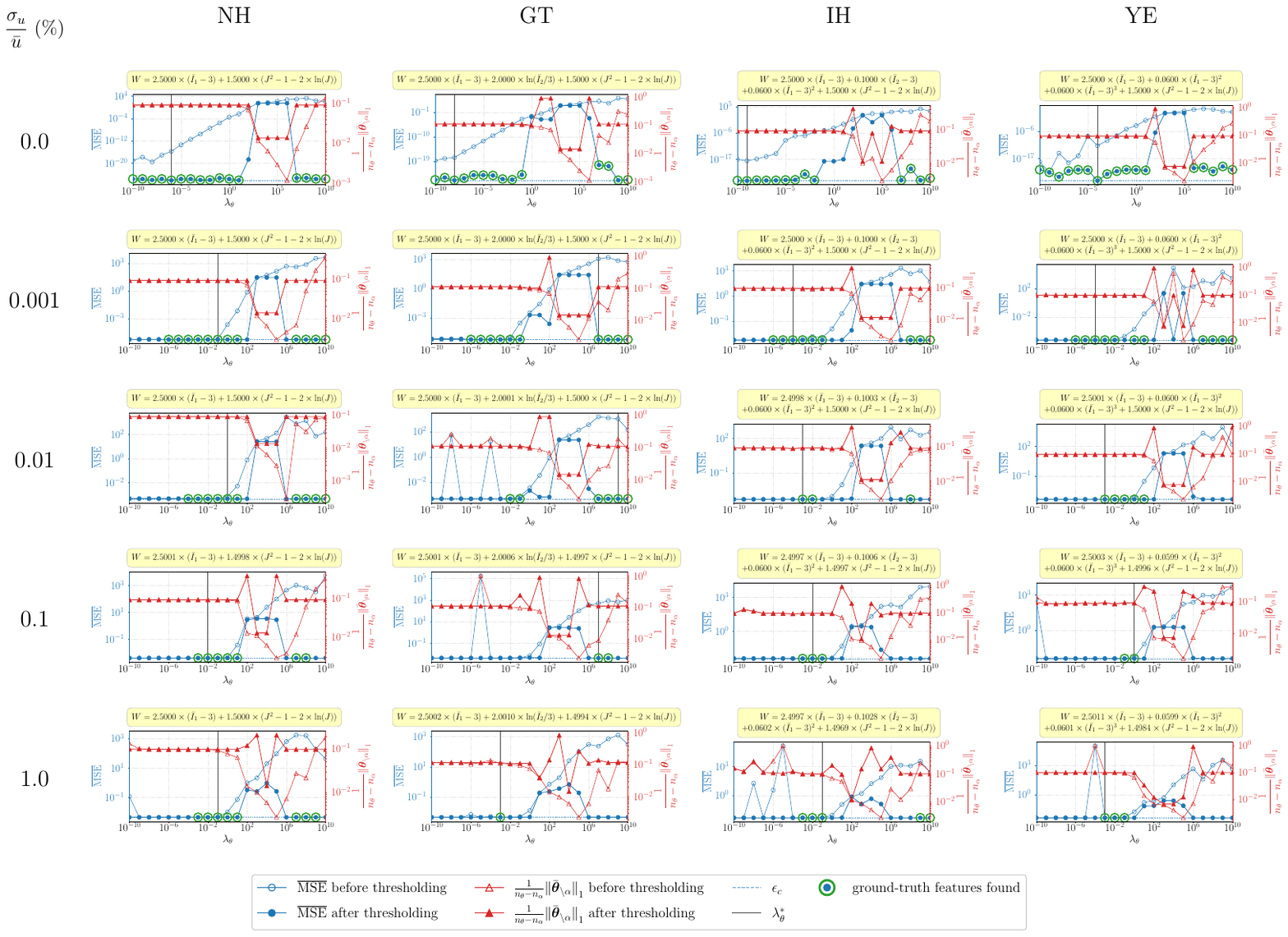}
    \caption[]{Material models discovered from synthetic data for the ground-truth models NH, GT, IH and YE (columns) at the noise levels $\sigma_u/\bar{u}$ (rows).
    Each panel shows, over the escalation levels of the regularization parameter $\lambda_\theta$, the data mismatch $\overline{\mathrm{MSE}} = C_{uR}$ in \cref{eq_cost_function_a} (blue, left axis) and the normalized $\ell_1$ norm of the feature weights $\frac{1}{n_\theta - n_\alpha}{\left\|\bar{\ten{\theta}}_{\setminus\alpha}\right\|}_1$ (red, right axis), before (open markers) and after (filled markers) thresholding.
    The dashed line marks the cost tolerance $\epsilon_{c}$ and the vertical line the selected regularization parameter $\lambda_\theta^*$ of \cref{alg_optimisation}, while the green circles mark the escalation levels at which the ground-truth features are found.
    The box above each panel reports the strain energy density discovered at $\lambda_\theta^*$.}
    \label{fig_synthetic_discovered_models}
\end{sidewaysfigure}

\begin{sidewaysfigure}
    \ContinuedFloat
    \captionsetup{labelformat=continued}
    \centering
    \includegraphics[page=2, trim=35 13 29 17, clip, width=\textheight, height=0.86\textwidth, keepaspectratio]{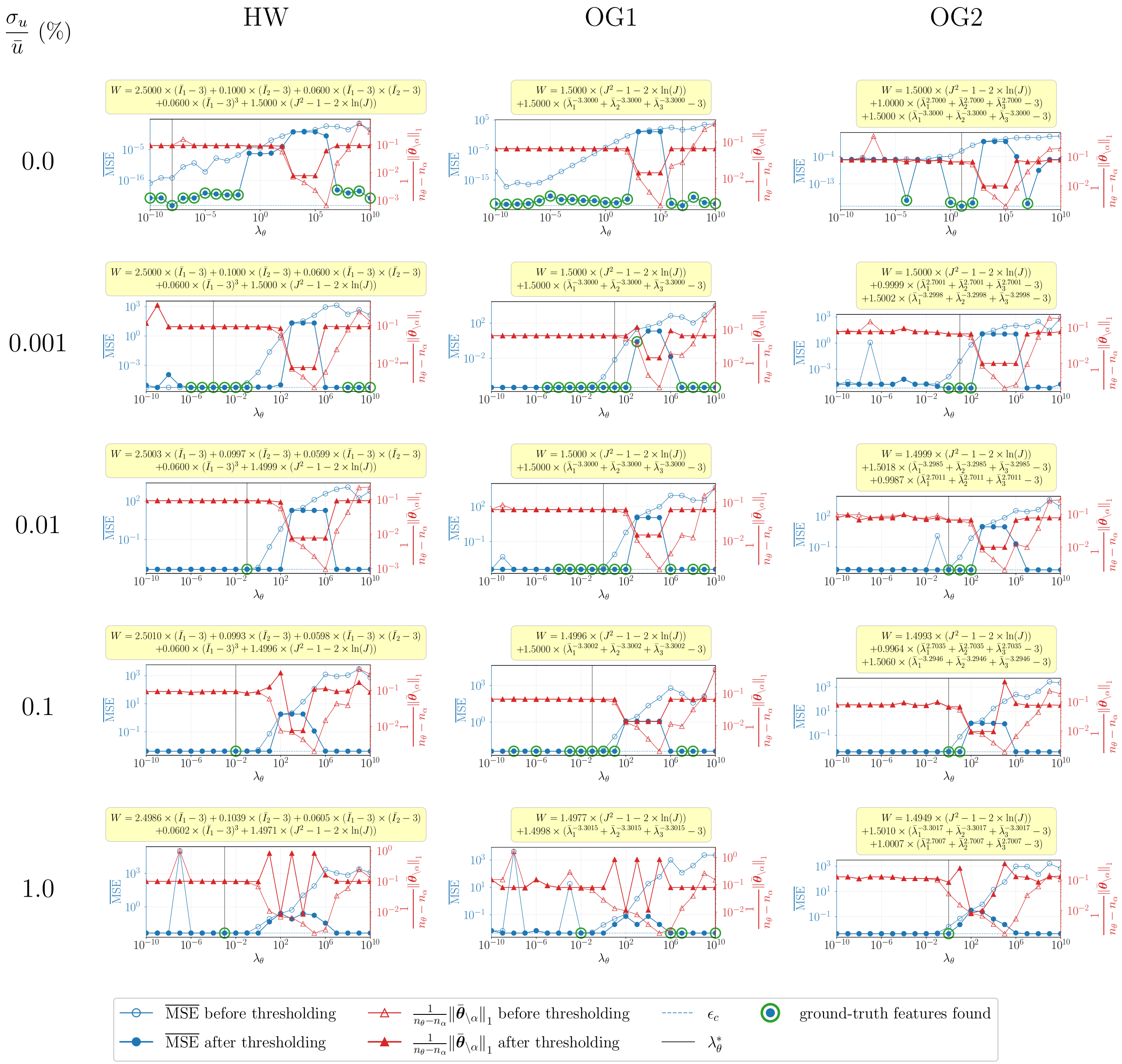}
    \caption[]{Material models discovered from synthetic data for the ground-truth models HW, OG1 and OG2 (columns) at the noise levels $\sigma_u/\bar{u}$ (rows), with the panels as described in the first part of the figure.}
    \label{fig_synthetic_discovered_models_continued}
\end{sidewaysfigure}

\section{\texorpdfstring{Details of the comparison with EGM-EUCLID}{Details of the comparison with EGM-EUCLID}}\label{section_app_egm_euclid}

\setcounter{figure}{0} \renewcommand{\thefigure}{\Alph{section}.\arabic{figure}}
\setcounter{table}{0} \renewcommand{\thetable}{\Alph{section}.\arabic{table}}
\setcounter{subsection}{0} \renewcommand{\thesubsection}{\Alph{section}.\arabic{subsection}}

This appendix details the comparison with EGM-EUCLID in \cref{section_synthetic_egm_euclid}, namely our implementation with its deviations from the article and code of \citet{Abbasi2026,Abbasi2026code}, the invariant-based equivalents by which the discovered models are judged, and the missed models.

\subsection{Implementation}\label{section_app_egm_euclid_implementation}

We use the implementation of \citet{Abbasi2026code}, combined with the linear system of the original code of \citet{Flaschel2021code} for compressible materials under plane strain.
At each load step, the deformation gradient follows from the noisy nodal displacements, used without denoising, by differentiation of the shape functions.
As the stress is linear in the material parameters, the weak form of the balance of linear momentum then yields the internal forces at the free degrees of freedom, which must vanish, and the resultant internal force at each grip, which must equal the measured reaction force.
Stacked over the $n_t$ load steps, with the rows of the reaction forces weighted by the square root of a balance factor $\lambda_r$, these conditions form an overdetermined linear system $\ten{A}\ten{\theta} = \ten{b}$.
For a sweep of the regularization parameter $\lambda_p$, EGM-EUCLID minimizes $\left\|\ten{A}\ten{\theta} - \ten{b}\right\|_2^2 + \lambda_p \left\|\ten{\theta}\right\|_1$ subject to $\ten{\theta} \geq \ten{0}$, i.e., it solves a nonnegative Lasso problem.
It then chooses one of these solutions with the selection rule of FEMU-EUCLID (\cref{section_model_selection}), i.e., among the solutions whose mean squared residual per load step satisfies $\mathrm{MSE} \leq (1 + \eta_\mathrm{EGM})\,\mathrm{MSE}_{\min}$, the one with the fewest nonzero parameters and then the lowest $\mathrm{MSE}$.
It refits the chosen solution on its nonzero features without regularization, again with $\ten{\theta} \geq \ten{0}$, and sets the parameters below a threshold $\theta_\mathrm{th}$ to zero.
As its regression is linear in $\ten{\theta}$, its library combines the ten invariant-based features of \cref{eq_Q_I} with Ogden features $\bar{\lambda}_1^{\alpha} + \bar{\lambda}_2^{\alpha} + \bar{\lambda}_3^{\alpha} - 3$ whose exponents $\alpha$ are drawn from a set $\mathcal{A}_\mathrm{EGM}$ of candidate values.

This implementation, with the settings of \cref{tab_parameters_egm}, deviates from EGM-EUCLID employed in the article and code of \citet{Abbasi2026,Abbasi2026code} in the following minor respects.

\begin{enumerate}[label=(\roman*), leftmargin=*, itemsep=2pt]
    \item \emph{Data.} Synthetic data of compressible materials under plane strain, with Gaussian noise on the displacements, replace the DIC data of incompressible rubber under plane stress to which EGM-EUCLID was applied.
    \item \emph{Invariant-based features.} The library contains the ten invariant-based features of FEMU-EUCLID instead of the $21$ of EGM-EUCLID, so that both methods search the same model space and their differences stem from the method rather than from the library.
    \item \emph{Ogden exponents.} The candidate exponents of $\mathcal{A}_\mathrm{EGM}$ span the range $[-\bar{\theta}_\mathrm{max}, \bar{\theta}_\mathrm{max}]$ to which FEMU-EUCLID bounds its Ogden exponents (\cref{eq_cost_function_b}), instead of the $500$ values over $[-50, 50]$ of EGM-EUCLID.
    The spacing of the candidate exponents is set to $0.1$ to cover the ground-truth exponents.
    Exponents up to $\pm 50$, moreover, would add columns growing like $\lambda^{50}$ to the matrix $\ten{A}$, whose condition number already reaches about $10^{21}$.
    \item \emph{Lasso solver.} Coordinate descent~\citep{Pedregosa2011} replaces the fixed-point iteration of the EGM-EUCLID code.
    It solves the same Lasso problem with a standard solver.
    At $\lambda_p = 0$, where coordinate descent does not converge, nonnegative least squares solves the problem.
    \item \emph{Regularization parameters.} The values of $\lambda_p$ are spaced uniformly on a logarithmic scale below $\lambda_{p,\max}$, the smallest $\lambda_p$ at which $\ten{\theta} = \ten{0}$, and complemented by $\lambda_p = 0$, instead of the fixed values $10^1, 10^2, \dots, 10^{12}$ of EGM-EUCLID.
    Increasing a single parameter $\theta_j$ from $\ten{\theta} = \ten{0}$ initially changes the convex Lasso objective at the rate $\lambda_p - 2\left(\ten{A}^T\ten{b}\right)_j$, so that $\ten{\theta} = \ten{0}$ is optimal if and only if $\lambda_p \geq \lambda_{p,\max} = 2\max_j \left(\ten{A}^T\ten{b}\right)_j$.
    As $\lambda_{p,\max}$ varies across the datasets, from about $10^{10}$ to $3 \times 10^{10}$ up to $\sigma_u/\bar{u} = 0.1\%$ and from $2 \times 10^{8}$ to $2 \times 10^{28}$ at $1\%$, a sweep relative to it covers the same range for every dataset.
    Without noise, moreover, only $\lambda_p = 0$ fits within the tolerance of the selection rule, since the best fit is then exact and every $\lambda_p > 0$ yields a mean squared residual more than $2 \times 10^{6}$ times larger.
    \item \emph{Selection of $\lambda_p$.} Among the Lasso solutions, EGM-EUCLID keeps those whose mean squared residual per load step satisfies $\mathrm{MSE} < \mathrm{MSE}_{\min} + \gamma \left(\mathrm{MSE}_{\max} - \mathrm{MSE}_{\min}\right)$, with $\gamma = 5 \times 10^{-4}$, and chooses the one with the smallest $\left\|\ten{\theta}\right\|_1$.
    We apply instead the selection rule of FEMU-EUCLID stated above.
    As $\mathrm{MSE}_{\max}$ is the mean squared residual of $\ten{\theta} = \ten{0}$, i.e., a measure of the data themselves, the tolerance $\gamma \left(\mathrm{MSE}_{\max} - \mathrm{MSE}_{\min}\right)$ is a fraction of the data rather than of the best fit.
    Without noise, the best fit is exact, with $\mathrm{MSE}_{\min} \approx 10^{-15}$, whereas this tolerance amounts to, e.g., about $4 \times 10^{3}$ for NH.
    It thus admits strongly regularized solutions, and the smallest $\left\|\ten{\theta}\right\|_1$ selects the most regularized of them, in which the Lasso has replaced the true features with others.
    With the rule of EGM-EUCLID and $\gamma = 5 \times 10^{-4}$, only $5$ of the $35$ models are correct, without noise only OG1 and OG2.
    The other noise-free ground truths would require $\gamma$ between $3 \times 10^{-10}$ (IH) and $10^{-5}$ (NH).
    The tolerance of FEMU-EUCLID, instead, is relative to the best fit, so that without noise it admits only fits as good as the exact one.
    The tolerance $\eta_\mathrm{EGM}$ is larger than the $\eta$ of FEMU-EUCLID, because the selection rule is applied here to the Lasso solutions before the refit.
    The $\ell_1$ term shrinks their nonzero parameters toward zero and thus raises their mean squared residual, even when they contain exactly the true features.
    FEMU-EUCLID, in contrast, compares candidates calibrated without regularization (\cref{section_model_selection}).
    With $\eta_\mathrm{EGM} = \eta$, the rule would choose $\lambda_p = 0$ in $25$ of the $35$ datasets, including $18$ of the $21$ with $\sigma_u/\bar{u}$ from $0.001\%$ to $0.1\%$, and would thus end with dense models of up to eight terms.
    With $\eta_\mathrm{EGM}$ of \cref{tab_parameters_egm}, $\lambda_p = 0$ is chosen in $19$ of the $35$ datasets, and $12$ models are correct or contain the true features through their invariant-based equivalent (\cref{section_app_egm_euclid_equivalent}), against $9$ with $\eta_\mathrm{EGM} = \eta$.
    This value of $\eta_\mathrm{EGM}$ lies in the middle of the widest range that gives this count, from $0.05$ to $0.24$.
    \item \emph{Threshold.} The threshold $\theta_\mathrm{th}$ (\cref{tab_parameters_egm}) exceeds the $10^{-6}$ of EGM-EUCLID, with which the noise-free YE model keeps five Ogden features with parameters of $10^{-6}$ to $3 \times 10^{-5}$ after the single refit.
    The larger threshold removes them, which makes this model correct and changes no other outcome.
\end{enumerate}

\noindent
Everything else follows \citet{Abbasi2026,Abbasi2026code}, namely the Lasso with $\ten{\theta} \geq \ten{0}$, the single refit of the chosen solution on its nonzero features before the thresholding, and the balance factor $\lambda_r$, which is set to about the ratio of free to boundary nodes, here $570$ free nodes to $28$ grip nodes.

\subsection{Invariant-based equivalents}\label{section_app_egm_euclid_equivalent}

A model that EGM-EUCLID discovers for an invariant-based ground truth, i.e., for NH, GT, IH, YE or HW in \cref{section_synthetic_egm_euclid}, may contain Ogden features and still be correct.
As the isochoric principal stretches satisfy $\bar{\lambda}_1\bar{\lambda}_2\bar{\lambda}_3 = 1$, the isochoric invariants read
\begin{equation}\label{eq_app_isochoric_invariants_stretches}
    \bar{I}_1 = \bar{\lambda}_1^2 + \bar{\lambda}_2^2 + \bar{\lambda}_3^2 \, , \qquad
    \bar{I}_2 = \bar{\lambda}_1^2\bar{\lambda}_2^2 + \bar{\lambda}_2^2\bar{\lambda}_3^2 + \bar{\lambda}_3^2\bar{\lambda}_1^2 = \bar{\lambda}_1^{-2} + \bar{\lambda}_2^{-2} + \bar{\lambda}_3^{-2} \, ,
\end{equation}
\noindent
so that three of the Ogden features are invariant-based.
Those with the exponents $2$ and $-2$ equal $(\bar{I}_1 - 3)$ and $(\bar{I}_2 - 3)$, respectively, and the one with the exponent $4$ reads
\begin{equation}\label{eq_app_ogden_invariant_identities}
    \bar{\lambda}_1^4 + \bar{\lambda}_2^4 + \bar{\lambda}_3^4 - 3 = \bar{I}_1^2 - 2\bar{I}_2 - 3 = (\bar{I}_1 - 3)^2 + 6\,(\bar{I}_1 - 3) - 2\,(\bar{I}_2 - 3) \, ,
\end{equation}
\noindent
since $\bar{I}_1^2 = \bar{\lambda}_1^4 + \bar{\lambda}_2^4 + \bar{\lambda}_3^4 + 2\bar{I}_2$.
The corresponding columns of the matrix $\ten{A}$ are thus linearly dependent, so that $\ten{A}$ is rank-deficient and the fit is not unique.
Round-off then decides between, e.g., $(\bar{I}_1 - 3)$ and the Ogden feature with the exponent $2$, as for the noise-free IH and HW models in \cref{tab_synthetic_discovered_models}.
This does not measurably affect the conditioning of $\ten{A}$, whose condition number of about $10^{21}$ up to $\sigma_u/\bar{u} = 0.1\%$, with or without these columns, stems from the near-dependence of Ogden features with adjacent exponents of $\mathcal{A}_\mathrm{EGM}$ and drops to about $10^{6}$ when the library contains only the two true exponents.
Other Ogden features, moreover, can approximate invariant-based ones within the range of deformations of the specimen, without being identical to them.
To determine which invariant-based model a discovered model behaves like, we compute its invariant-based equivalent in four steps.

\begin{enumerate}[label=(\roman*), leftmargin=*, itemsep=2pt]
    \item The stress $\ten{P} = \sum_k \theta_k\,\partial Q_k/\partial \ten{F}$ of the discovered model, with $Q_k$ the features of its library and $\theta_k$ their parameters, is evaluated for its four in-plane components in all elements at the $n_t$ load steps of the noise-free test of the respective ground truth.
    Each element is weighted by the square root of its area, so that the Euclidean norm $\left\|\ten{P}\right\|$ of the values gathered in this way approximates the $L^2$ norm of the stress field over the domain, summed over the load steps.
    \item This stress is fitted with each nonempty subset of the ten invariant-based features of \cref{eq_Q_I} by nonnegative least squares, as in the discovery, and each fit, with stress $\ten{P}_\mathrm{fit}$, gives the relative stress difference $\delta = \left\|\ten{P}_\mathrm{fit} - \ten{P}\right\| / \left\|\ten{P}\right\|$.
    As each feature is either in a subset or not, there are $2^{10}$ subsets, of which $2^{10} - 1 = 1023$ are nonempty.
    Each subset is a candidate invariant-based model, e.g., $(\bar{I}_1 - 3)$ with the volumetric feature for NH, and trying them all ensures that the sparsest one reproducing the stress is found.
    \item The smallest of these differences, but at least $\delta_{\min}$ to absorb round-off, is taken as the reference difference $\delta_\mathrm{ref}$.
    Every subset with $\delta \leq f_\mathrm{eq}\,\delta_\mathrm{ref}$ counts as reproducing the stress (\cref{tab_parameters_egm}).
    Among these subsets, the one with the fewest nonzero parameters, and among several such subsets the one with the smallest difference, is the invariant-based equivalent, i.e., the simplest invariant-based model that reproduces the stress.
    \item A discovered model that is not correct still counts as discovered when its invariant-based equivalent contains exactly the ground-truth features.
\end{enumerate}

For NH at $\sigma_u/\bar{u} = 0.001\%$, for instance, EGM-EUCLID finds $2.4995\,(\bar{\lambda}_1^2 + \bar{\lambda}_2^2 + \bar{\lambda}_3^2 - 3) + 1.5001\,(J^2 - 1 - 2\ln J)$, whose equivalent $2.4995\,(\bar{I}_1 - 3) + 1.5001\,(J^2 - 1 - 2\ln J)$ reproduces its stress up to round-off and has exactly the ground-truth features.
For HW at this noise level, instead, the equivalent lacks the true feature $(\bar{I}_2 - 3)$, so that this model is missed.
For the Ogden ground truths OG1 and OG2, no invariant-based equivalent is computed.
Their discovered models count as correct only when they contain the true number of Ogden features, regardless of their exponents, as for FEMU-EUCLID.

\subsection{Missed models}\label{section_app_egm_euclid_missed}

The models that EGM-EUCLID misses with noise rely on wrong features that carry much of the stress.
Of the $16$ models missed from $\sigma_u/\bar{u} = 0.001\%$ to $0.1\%$, $13$ contain $\ln(\bar{I}_1/3)$ or $\ln(\bar{I}_2/3)$ in place of $(\bar{I}_1 - 3)$ or, for OG1 and OG2, of the Ogden features, whereas $\ln(\bar{I}_2/3)$ is a true feature of GT only.
Their weights lie between $2$ and $16$, apart from the weight $0.14$ of $\ln(\bar{I}_1/3)$ for GT at $0.001\%$.
Near the undeformed state, $\ln(\bar{I}_1/3) \approx (\bar{I}_1 - 3)/3$, so that $\ln(\bar{I}_1/3)$ can stand in for $(\bar{I}_1 - 3)$ with a weight about three times as large, e.g., NH at $0.1\%$ is discovered as $10.0249\,\ln(\bar{I}_1/3) + 1.1725\,(J^2 - 1 - 2\ln J)$.
The other three models contain Ogden features with exponents between $2.4$ and $2.8$ in place of $(\bar{I}_1 - 3)$.
No threshold can remove these wrong features without destroying the fit.
At $\sigma_u/\bar{u} = 1\%$, finally, all the parameters vanish, although $\ten{\theta} = \ten{0}$ predicts no stress at all.
The noise then raises the mean squared residual of the ground-truth parameters to more than $10^{10}$ times that of $\ten{\theta} = \ten{0}$.
Even the best fit lowers the latter by less than $0.3\%$, so that the selection rule picks $\ten{\theta} = \ten{0}$ as the sparsest solution within its tolerance.

\section{\texorpdfstring{Confidence interval for the minimum cost}{Confidence interval for the minimum cost}}\label{section_app_minimum_cost_confidence_interval}

\setcounter{figure}{0} \renewcommand{\thefigure}{\Alph{section}.\arabic{figure}}
\setcounter{table}{0} \renewcommand{\thetable}{\Alph{section}.\arabic{table}}
\setcounter{subsection}{0} \renewcommand{\thesubsection}{\Alph{section}.\arabic{subsection}}

In the synthetic data study of \cref{section_synthetic_data_study}, the artificial noise added to the displacement data is the only source of discrepancy between the measurements and their FE counterparts.
The minimum attainable cost statistics can be estimated a priori and used as a reference against which a candidate solution and the optimization quality are judged.
We derive such an estimate here, a confidence interval for the minimum attainable cost, which is thus tailored to synthetic rather than experimental data.
In case different noise sources in real experimental data (from camera and imaging noise to material inhomogeneities) could be characterized, a similar derivation could be applied to establish a minimum cost confidence interval for experimental data as well.

Two assumptions underlie the derivation.
First, the displacement measurements are corrupted only by the noise $\ten{N}_t$ introduced in \cref{section_synthetic_data}, while the reaction forces are noise-free, i.e., $\sigma_R = 0$.
Second, no further source of error or inhomogeneity affects the synthetic data, so that the FE analysis with the ground-truth material parameters $\ten{\theta}_{\mathrm{gt}}$ reproduces the noise-free data exactly.
At the optimal solution $\bar{\ten{\theta}} = \bar{\ten{\theta}}^*$, the remaining nodal displacement residual is thus the noise realization itself, i.e., $\ten{U}_t^* - \ten{U}_t^\mathrm{exp} = -\ten{N}_t$.
As $\ten{N}_t$ vanishes at $\mathcal{D}_D$, only the free degrees of freedom $\mathcal{D}_f$ contribute to the residual, and $\ten{N}_t^T \ten{M} \ten{N}_t = \sigma_u^2 \, \ten{z}_{f,t}^T \ten{M}_{ff} \, \ten{z}_{f,t}$, with $\ten{z}_{f,t}$ the restriction of $\ten{z}_t$ to $\mathcal{D}_f$.
The subtraction of the sample mean in \cref{section_synthetic_data}, which constrains $\ten{z}_t$ to $\ten{1}^T \ten{z}_t = 0$, with $\ten{1} \in \mathbb{R}^{\lvert\mathcal{D}\rvert}$ the vector of ones, makes $\mathbb{E}\left[\ten{z}_t \ten{z}_t^T\right] = \left(\lvert\mathcal{D}\rvert \, \ten{I} - \ten{1} \ten{1}^T\right) / \left(\lvert\mathcal{D}\rvert - 1\right)$.
Neglecting this $\mathcal{O}\left(1/\lvert\mathcal{D}\rvert\right)$ correction, $\ten{z}_t$ is taken as uniformly distributed on the sphere of radius $\sqrt{\lvert\mathcal{D}\rvert}$, for which $\mathbb{E}\left[\ten{z}_t \ten{z}_t^T\right] = \ten{I}$, whence
\begin{subequations}\label{eq_app_expected_cost_ingredients}
    \begin{align}
        \mathbb{E}\left[C_{u,t}^*\right] &= \dfrac{\lambda_u}{V \bar{u}^2} \mathbb{E}\left[{\left(\ten{U}_t^* - \ten{U}_t^\mathrm{exp}\right)}^T \ten{M} \left(\ten{U}_t^* - \ten{U}_t^\mathrm{exp}\right)\right] \nonumber \\
        &= \dfrac{\lambda_u}{V \bar{u}^2} \mathbb{E}\left[\ten{N}_t^T \ten{M} \ten{N}_t\right] = \dfrac{\lambda_u}{V} {\left(\dfrac{\sigma_u}{\bar{u}}\right)}^2 \mathbb{E}\left[\ten{z}_{f,t}^T \ten{M}_{ff} \, \ten{z}_{f,t}\right] = \dfrac{\lambda_u}{V} {\left(\dfrac{\sigma_u}{\bar{u}}\right)}^2 \mathrm{tr}\left(\ten{M}_{ff}\right) \, , \label{eq_app_expected_cost_ingredients_a} \\
        \mathbb{E}\left[C_{R,t}^*\right] &= \lambda_R {\left(\dfrac{\sigma_R}{\left\|\ten{R}^\mathrm{exp}\right\|_\infty}\right)}^2 = 0 \, , \label{eq_app_expected_cost_ingredients_b}
    \end{align}
\end{subequations}

\noindent
where $\mathbb{E}\left[\cdot\right]$ denotes the expectation operator, and $\ten{M}$ is the FE Gram (mass-like) matrix introduced in \cref{eq_cost_ingredients_a}, and $\ten{M}_{ff}$ is the block of $\ten{M}$ associated with $\mathcal{D}_f$.

We assume a constant noise standard deviation across all the time steps, although with a different noise realization at each of them, and consider the end of the model discovery process, where $\lambda_\theta = 0$ and the cost reduces to the data-mismatch only, $C^* = C_{uR}\left(\bar{\ten{\theta}}^*\right)$.
Recalling \cref{eq_cost_function_a} and neglecting the reaction force contribution according to \cref{eq_app_expected_cost_ingredients_b}, the minimum cost is the average of the $n_t$ contributions in \cref{eq_app_expected_cost_ingredients_a}, which are independent random variables, as the noise draws of different time steps are independent.
Therefore, the statistics of the minimum cost read
\begin{subequations}\label{eq_app_cost_statistics}
    \begin{align}
        \mathbb{E}\left[C^*\right] &= \mathbb{E}\left[\overline{\mathrm{MSE}}^*\right] \approx \dfrac{\lambda_u}{V} {\left(\dfrac{\sigma_u}{\bar{u}}\right)}^2 \mathrm{tr}\left(\ten{M}_{ff}\right) + \epsilon_m \, , \label{eq_app_cost_statistics_a} \\
        \mathrm{Var}\left(C^*\right) &= \mathbb{E}\left[{C^*}^2\right] - {\left(\mathbb{E}\left[C^*\right]\right)}^2 \approx \dfrac{2\lvert\mathcal{D}\rvert}{\lvert\mathcal{D}\rvert+2} \dfrac{\lambda_u^2}{n_t V^2} {\left(\dfrac{\sigma_u}{\bar{u}}\right)}^4 \left[\mathrm{tr}\left(\ten{M}_{ff}^2\right) - \dfrac{\mathrm{tr}\left(\ten{M}_{ff}\right)^2}{\lvert\mathcal{D}\rvert}\right] \, , \label{eq_app_cost_statistics_b} \\
        \mathrm{Std}\left(C^*\right) &= \sqrt{\mathrm{Var}\left(C^*\right)} \, , \label{eq_app_cost_statistics_c}
    \end{align}
\end{subequations}

\noindent
where $\epsilon_m$ is an upper bound for the round-off contribution, the only one in the noiseless scenario $\sigma_u = 0$, in which \cref{eq_app_cost_statistics_b} gives $\mathrm{Var}(C^*) = 0$.
The variance in \cref{eq_app_cost_statistics_b} follows from that of a quadratic form in a vector uniformly distributed on the sphere of radius $\sqrt{\lvert\mathcal{D}\rvert}$ \citep{fang1990symmetric}.
This variance is smaller than for Gaussian noise, for which the prefactor $2\lvert\mathcal{D}\rvert/(\lvert\mathcal{D}\rvert+2)$ and the bracketed term in \cref{eq_app_cost_statistics_b} would read $2$ and $\mathrm{tr}\left(\ten{M}_{ff}^2\right)$, respectively, since fixing the norm of $\ten{z}_t$ removes the fluctuation of the overall noise magnitude.

A confidence interval (CI) for the minimum cost is finally defined as
\begin{equation}\label{eq_app_confidence_interval}
    \mathrm{CI}_{c^*} = \mathbb{E}\left[C^*\right] \pm k \, \mathrm{Std}\left(C^*\right) \, ,
\end{equation}

\noindent
where the coverage factor $k$ in \cref{tab_parameters} sets the confidence level, given that $C^*$, the average of $n_t$ independent contributions, is approximately normally distributed.
A candidate solution whose cost falls below the upper bound of $\mathrm{CI}_{c^*}$ has thus reached the noise floor of the data, i.e., it fits the noisy measurements as well as the ground-truth model does.
The minimizer of the noisy cost fits part of the noise and attains a slightly lower cost, by a relative amount of the order of $n_\theta/(n_t \lvert\mathcal{D}_f\rvert)$, which is negligible against the width of the interval.

\section{\texorpdfstring{Search budget and library size}{Search budget and library size}}\label{section_app_library_scaling}

\setcounter{figure}{0} \renewcommand{\thefigure}{\Alph{section}.\arabic{figure}}
\setcounter{table}{0} \renewcommand{\thetable}{\Alph{section}.\arabic{table}}
\setcounter{subsection}{0} \renewcommand{\thesubsection}{\Alph{section}.\arabic{subsection}}

The search budget of \cref{tab_parameters} consists of the number of Basin-Hopping cycles $\texttt{niter}$ and the number of random seeds $\mathrm{num\_rand\_seeds}$ per escalation level.
It was set for the library of \cref{eq_Q_I,eq_W_lambda} with $n_\theta = 14$ material parameters.
To assess how the required budget depends on the library size, we repeated the discovery from the synthetic data of \cref{section_synthetic_data_study} with four libraries, all of which contain the two Ogden features of \cref{eq_W_lambda}.
One of them is the library of \cref{eq_Q_I} with $n_\theta = 14$.
Compared with it, the library with $n_\theta = 11$ lacks the features $(\bar{I}_2 - 3)^2$, $(\bar{I}_2 - 3)^3$ and $\ln(\bar{I}_1/3)$.
The library with $n_\theta = 16$ adds the cubic features $(\bar{I}_1 - 3)^2(\bar{I}_2 - 3)$ and $(\bar{I}_1 - 3)(\bar{I}_2 - 3)^2$.
The library with $n_\theta = 21$ further adds the five quartic features $(\bar{I}_1 - 3)^i(\bar{I}_2 - 3)^{4-i}$, $i = 0, \dots, 4$.
For each of the seven ground-truth models, we used the data at two noise levels, $\sigma_u/\bar{u} = 0.01\,\%$ and $1\,\%$, i.e., $14$ datasets.
For each dataset and library, the discovery was run with $\texttt{niter} = 15$, $30$, $60$ and $120$, each with $128$ random seeds per escalation level.
The runs with different random seeds are independent of each other, so that adding seeds extends the search without changing the existing runs.
The outcome with $k$ seeds is therefore obtained by applying the selection of \cref{alg_optimisation} to the runs with seeds $0$ to $k - 1$.

\begin{figure}[!tb]
    \centering
    \includegraphics[width=\textwidth]{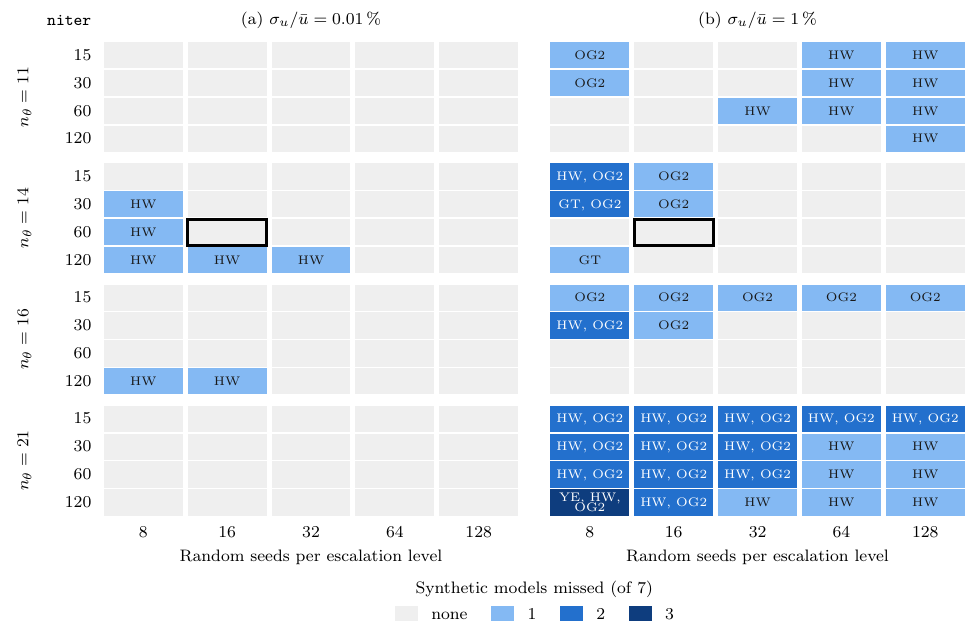}
    \caption{Synthetic ground-truth models missed by FEMU-EUCLID for the four library sizes $n_\theta$ (blocks of rows), the numbers of Basin-Hopping cycles $\texttt{niter}$ (rows) and the numbers $k$ of random seeds per escalation level (columns), at (a) $\sigma_u/\bar{u} = 0.01\,\%$ and (b) $\sigma_u/\bar{u} = 1\,\%$.
    The outcome with $k$ seeds is that of seeds $0$ to $k - 1$.
    Each cell names the missed models, and the darker it is, the more models are missed.
    Light gray cells mean that all seven models are recovered.
    The framed cell is the setting of \cref{tab_parameters}.}
    \label{fig_app_library_scaling}
\end{figure}

\cref{fig_app_library_scaling} shows the ground-truth models from \cref{tab_ground_truth_energy_densities} missed with $k = 8$ to $128$ seeds.
The library size affects the discovery through the competitors of the ground truth, i.e., other feature combinations that fit the data about as well.
The more competitors a library holds, the fewer runs end at the ground truth.

\begin{figure}[!tb]
    \centering
    \includegraphics[width=\textwidth]{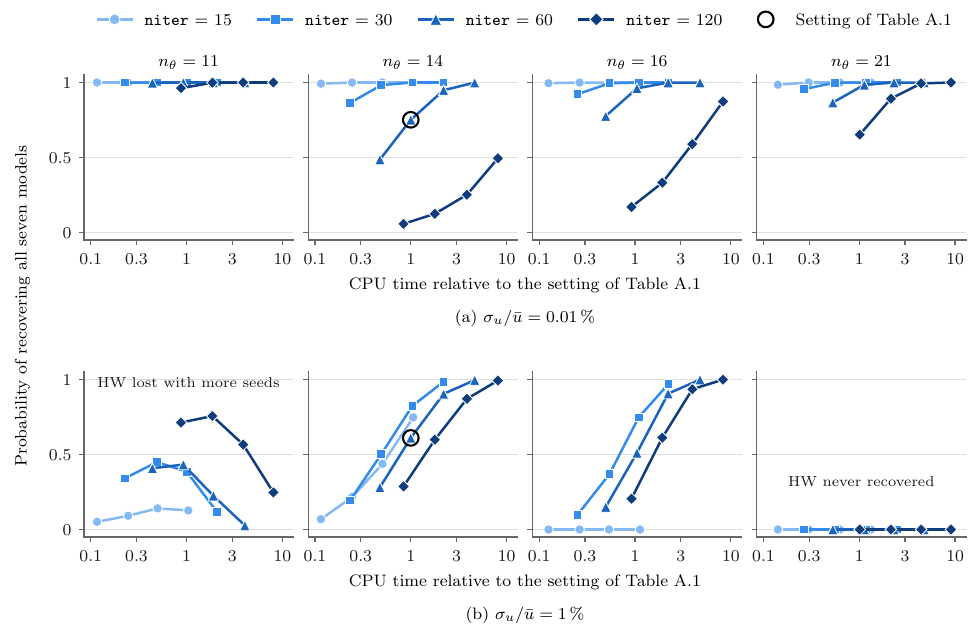}
    \caption{Probability that $k$ random seeds recover all seven synthetic ground-truth models, against the CPU time of the complete discovery, for the four library sizes $n_\theta$ (columns) at (a) $\sigma_u/\bar{u} = 0.01\,\%$ and (b) $\sigma_u/\bar{u} = 1\,\%$.
    Each line is one value of $\texttt{niter}$, with $k = 8$, $16$, $32$ and $64$ seeds from left to right.
    The CPU time is the number of cores times the wall-clock time of the complete discovery with all escalation levels in parallel, averaged over the $14$ synthetic datasets.
    It is given relative to the $1{,}788$ core-h of the setting of \cref{tab_parameters} (circled).}
    \label{fig_app_library_scaling_cost}
\end{figure}

At $\sigma_u/\bar{u} = 0.01\,\%$, every library recovers all seven ground-truth models with $64$ seeds or more, and the libraries with $n_\theta = 11$ and $21$ need only $8$ seeds.
At this noise level, every competitor has more parameters than the ground truth, so that the selection of \cref{alg_optimisation} discards it as soon as one run reaches the ground truth.
The library size then only changes the number of seeds needed.
For HW, for instance, the ground-truth features extended by $(\bar{I}_2 - 3)^2$ form a competitor from $n_\theta = 14$ on, while this spurious feature does not exist in the smallest library with $n_\theta = 11$.
More Basin-Hopping cycles, however, are not always better, as HW then needs more seeds with $n_\theta = 14$ and $16$.
The discussion of \cref{fig_app_library_scaling_cost} below explains why.

At $\sigma_u/\bar{u} = 1\,\%$, the noise blurs the differences between the models, so that competitors with as few parameters as the ground truth fit about as well.
A larger library holds more of these competitors, and its runs spread among them.
The budget is set by OG2, whose two Ogden features require many Basin-Hopping cycles.
With $n_\theta = 14$ and $16$, OG2 needs $32$ seeds at $\texttt{niter} = 30$ and $8$ seeds from $\texttt{niter} = 60$ on, whereas with $n_\theta = 21$ it needs $64$ seeds at $\texttt{niter} = 30$ and $60$.
HW is missed by both the largest and the smallest library.
With $n_\theta = 21$, none of the $10{,}752$ runs for HW ($21$ escalation levels, $128$ seeds and four values of $\texttt{niter}$) ends at the ground truth.
With $n_\theta = 11$, HW is missed once enough seeds are used, because a competitor with as many parameters fits the noisy data slightly better, by $3.3 \times 10^{-6}$ in relative terms.
This competitor is made of $(\bar{I}_1 - 3)(\bar{I}_2 - 3)$, $(\bar{I}_1 - 3)^3$, the volumetric feature and one Ogden term.
It is reached almost exclusively by runs of the smallest library, and the more seeds are used, the more likely one of them reaches it.

The setting of \cref{tab_parameters}, i.e., $n_\theta = 14$ with $\texttt{niter} = 60$ and $16$ seeds, recovers all seven models at both noise levels, as does the library with $n_\theta = 16$ with the same budget.
For the DIC data of \cref{section_experimental_data_study}, each library lacks the volumetric feature (\cref{section_incompressible_materials}).
The library used there chooses the features of \cref{eq_W_experimental_femu_euclid} with every budget.
The largest library chooses them only with $128$ seeds at $\texttt{niter} = 60$ and $120$, and otherwise models of similar cost with mixed terms, such as $(I_1 - 3)^3(I_2 - 3)$.

Whereas \cref{fig_app_library_scaling} shows the outcome with seeds $0$ to $k - 1$ only, \cref{fig_app_library_scaling_cost} shows the probability that $k$ random seeds recover all seven models.
It is estimated from $10{,}000$ random draws of $k$ distinct seeds out of the $128$.
For each draw, the selection of \cref{alg_optimisation} is applied to the runs with these seeds for all seven models, and the probability is the share of draws that recover all of them.
With $k = 128$, every draw would consist of all $128$ seeds and simply repeat the outcome with $128$ seeds in \cref{fig_app_library_scaling}, so that \cref{fig_app_library_scaling_cost} shows $k = 8$ to $64$ only.
The probability is plotted against the CPU time of a complete discovery, relative to that of the setting of \cref{tab_parameters}, which we call the reference setting.
The CPU time is roughly proportional to $\texttt{niter} \times k$.
At equal CPU time, trading cycles for seeds down to $\texttt{niter} = 30$ raises the probability and shortens the wall-clock time.
For instance, $\texttt{niter} = 30$ with $32$ seeds costs $1.04$ times the CPU time of the reference setting and takes about half its wall-clock time.
At $\sigma_u/\bar{u} = 0.01\,\%$, this budget recovers all seven models with a probability of $1.00$.
The reference setting recovers them all with seeds $0$ to $15$ in \cref{fig_app_library_scaling}, and with a probability of $0.75$ for other groups of $16$ random seeds.
With $\texttt{niter} = 15$ and $8$ seeds, every library recovers all seven models with a probability of at least $0.98$ already at about an eighth of the reference CPU time.

At $\sigma_u/\bar{u} = 0.01\,\%$, the probability grows with the library size from $n_\theta = 14$ on, although a larger library holds more competitors.
It is limited by HW, whose runs end at the ground truth essentially only at the escalation level $\lambda_\theta = 10^{-1}$, because at weaker levels they end in larger models with spurious terms, such as $(\bar{I}_2 - 3)^2$.
The smallest library with $n_\theta = 11$ lacks this term and finds HW at the weaker levels as well, so that HW does not limit it.
At $\lambda_\theta = 10^{-1}$, HW has a competitor with an Ogden term, which describes the data with smaller feature weights, i.e., with a smaller $\ell_1$ norm.
In the first stage, this competitor therefore attains a lower regularized cost $C$ in \cref{eq_cost_function_a} than the ground truth, although it fits the data worse after thresholding and calibration.
Since Basin-Hopping returns the local minimum with the lowest regularized cost it has visited, a run that has found the ground truth loses it as soon as it reaches this competitor.
The more Basin-Hopping cycles, the likelier is this loss.
In a larger library, the random steps of Basin-Hopping spread over more features, so that a run reaches any particular model less often.
Fewer runs thus find the ground truth in the first cycles, but fewer of them also lose it later.
With more Basin-Hopping cycles, the second effect prevails, and the probability grows with the library size.

At $\sigma_u/\bar{u} = 1\,\%$, the probability is $0.61$ for the reference setting, and the same trade of cycles for seeds raises it to $0.82$.
With $n_\theta = 14$ and $16$, about twice the reference CPU time, e.g., with $\texttt{niter} = 30$ and $64$ seeds, raises it to at least $0.97$.
The libraries with $n_\theta = 11$ and $21$ never recover all seven models reliably, because they miss HW.
With $n_\theta = 11$, trading cycles for seeds even lowers the probability, as more seeds make it likelier that a run reaches the competitor of HW.

\section{\texorpdfstring{Evaluation of the discovered model on further specimens}{Evaluation of the discovered model on further specimens}}\label{section_app_experimental_evaluation}

\setcounter{figure}{0} \renewcommand{\thefigure}{\Alph{section}.\arabic{figure}}
\setcounter{table}{0} \renewcommand{\thetable}{\Alph{section}.\arabic{table}}
\setcounter{subsection}{0} \renewcommand{\thesubsection}{\Alph{section}.\arabic{subsection}}

\cref{fig_app_experimental_evaluation} shows the evaluation of the models discovered from the joint TTf and UT data by FEMU-EUCLID and by EGM-EUCLID on the six further specimens of the experimental campaign of~\citet{Abbasi2026}, which were not used for the discovery, in the format of \cref{fig_experimental_evaluation}.
The corresponding errors are listed in \cref{tab_experimental_evaluation} and discussed in \cref{section_experimental_evaluation}.
EGM-EUCLID underestimates the reaction forces of all six specimens, by $2$ to $23\%$.
FEMU-EUCLID reproduces those of TTa to TTc to within $9\%$, overestimates that of TTd by up to $13\%$ and underestimates that of TTe by up to $14\%$.
For PS, both models first underestimate the reaction force, FEMU-EUCLID by up to $13\%$ and EGM-EUCLID by up to $23\%$.
At larger stretches, FEMU-EUCLID overestimates it by up to $7\%$, while EGM-EUCLID still underestimates it, by $5$ to $11\%$.
The displacement residuals of both models concentrate around the holes and at the free edges, where those of FEMU-EUCLID exceed those of EGM-EUCLID at the last load steps for TTa, TTb, TTc and TTe.
For PS, they are largest at the lateral edges of the ROI, which are free in the FE model but lie inside the wider specimen in the experiment.

\begin{figure}[p]
    \centering
    \begin{subfigure}{\textwidth}
        \centering
        \includegraphics[trim=12.5 27.5 10.5 25, clip, width=\textwidth]{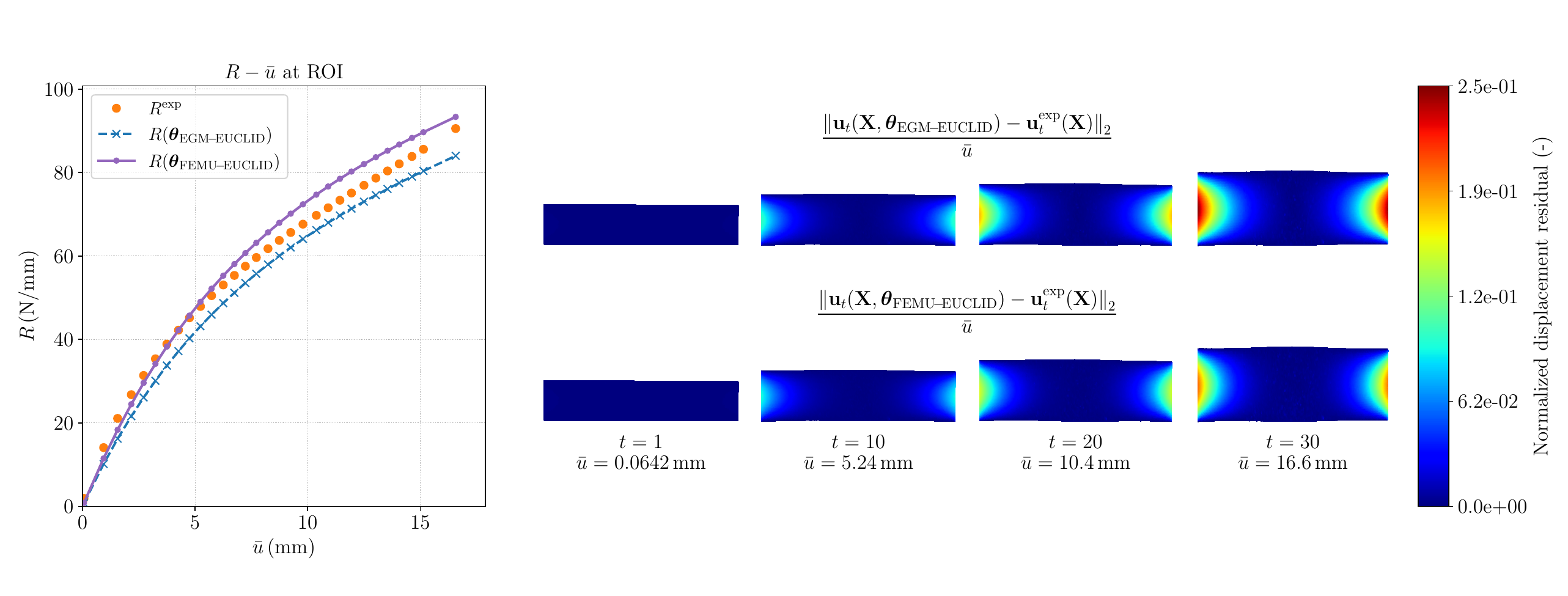}
        \caption{PS}\label{fig_app_experimental_evaluation_a}
    \end{subfigure}
    \begin{subfigure}{\textwidth}
        \centering
        \includegraphics[trim=12.5 27.5 10.5 25, clip, width=\textwidth]{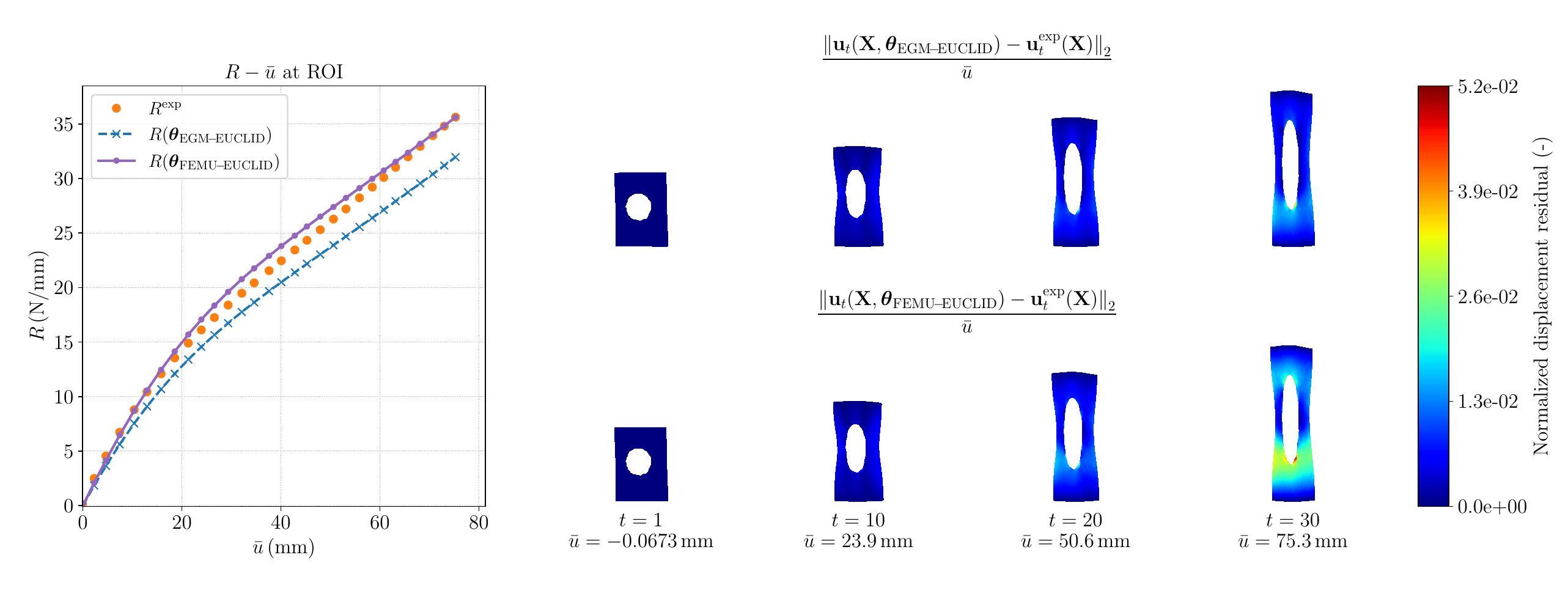}
        \caption{TTa}\label{fig_app_experimental_evaluation_b}
    \end{subfigure}
    \begin{subfigure}{\textwidth}
        \centering
        \includegraphics[trim=12.5 27.5 10.5 25, clip, width=\textwidth]{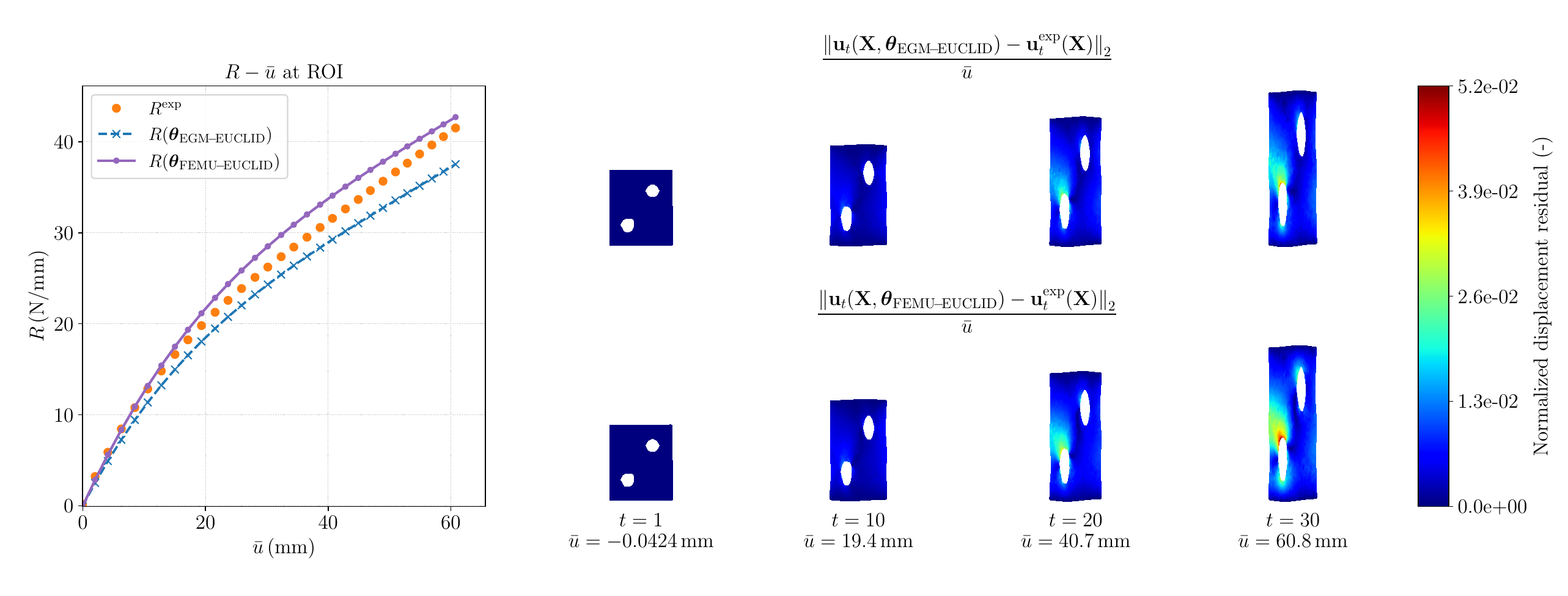}
        \caption{TTb}\label{fig_app_experimental_evaluation_c}
    \end{subfigure}
    \caption[]{Evaluation of the models discovered from the joint experimental TTf and UT data by EGM-EUCLID~\citep{Abbasi2026} and by FEMU-EUCLID on the further specimens (a) PS, (b) TTa and (c) TTb, with the panels as described in \cref{fig_experimental_evaluation}.}
    \label{fig_app_experimental_evaluation}
\end{figure}

\begin{figure}[p]
    \ContinuedFloat
    \captionsetup{labelformat=continued}
    \centering
    \begin{subfigure}{\textwidth}
        \centering
        \includegraphics[trim=12.5 27.5 10.5 25, clip, width=\textwidth]{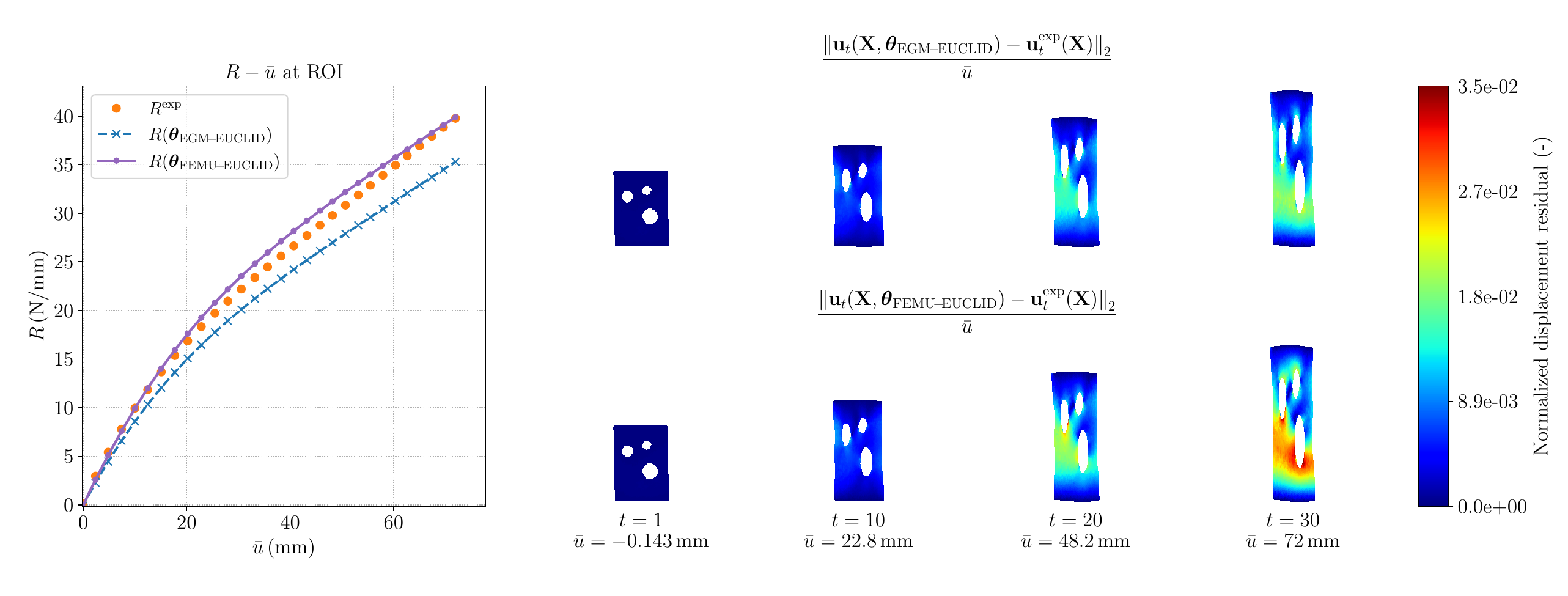}
        \caption{TTc}\label{fig_app_experimental_evaluation_d}
    \end{subfigure}
    \begin{subfigure}{\textwidth}
        \centering
        \includegraphics[trim=12.5 27.5 10.5 25, clip, width=\textwidth]{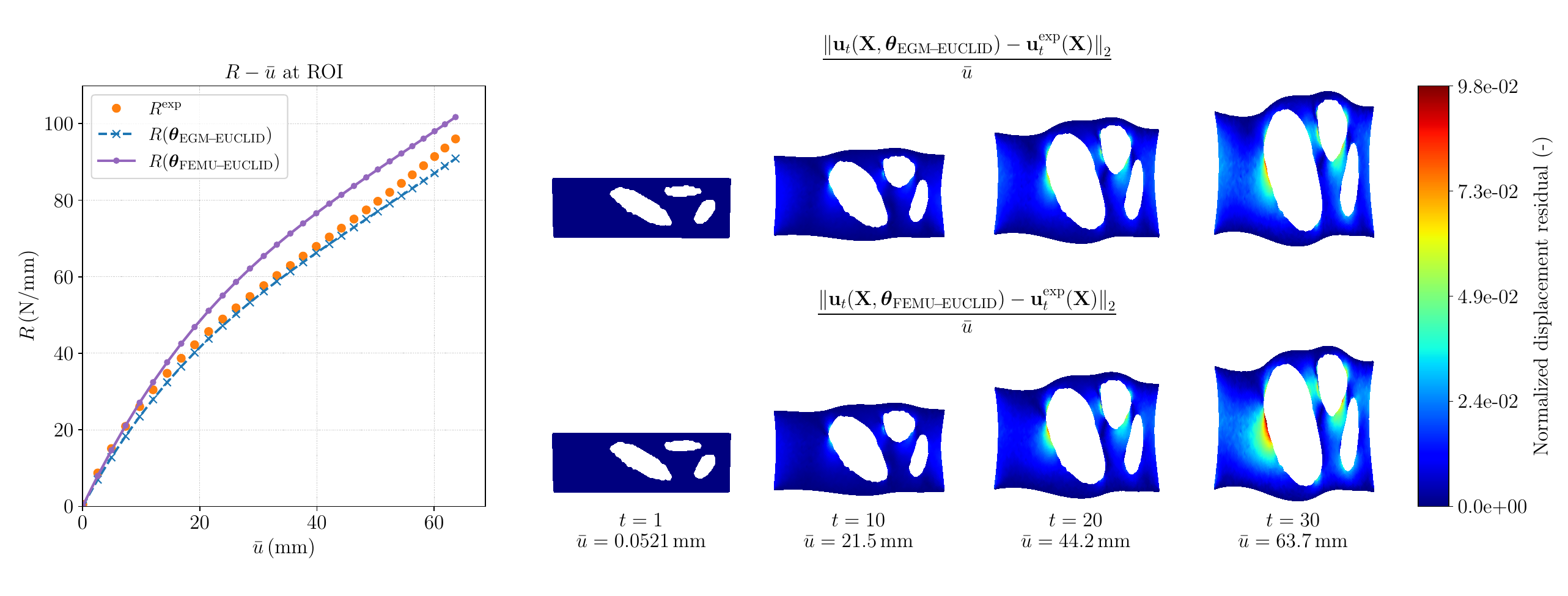}
        \caption{TTd}\label{fig_app_experimental_evaluation_e}
    \end{subfigure}
    \begin{subfigure}{\textwidth}
        \centering
        \includegraphics[trim=12.5 27.5 10.5 25, clip, width=\textwidth]{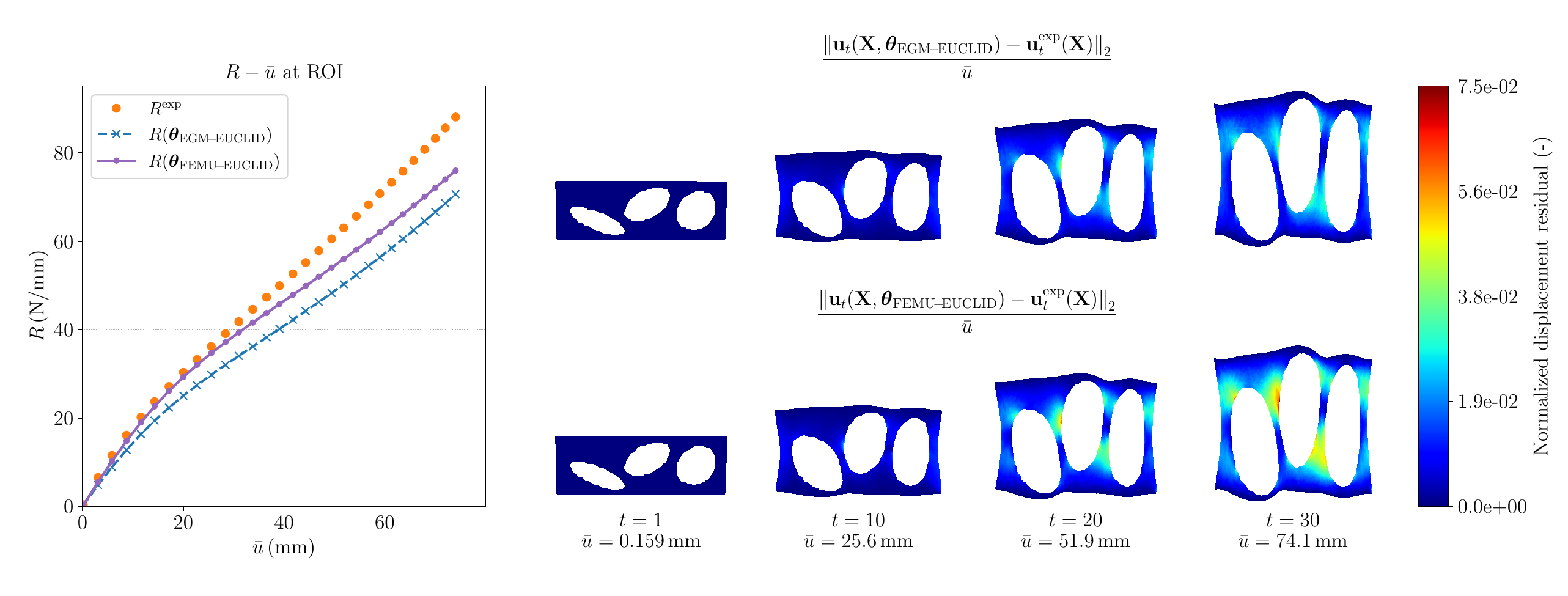}
        \caption{TTe}\label{fig_app_experimental_evaluation_f}
    \end{subfigure}
    \caption[]{Evaluation of the models discovered from the joint experimental TTf and UT data on the further specimens (d) TTc, (e) TTd and (f) TTe, with the panels as described in \cref{fig_experimental_evaluation}.}
    \label{fig_app_experimental_evaluation_continued}
\end{figure}

\bibliographystyle{elsarticle-harv}
\bibliography{references}

\end{document}